\documentclass{aa}  

\usepackage{graphicx}
\usepackage{txfonts}
\usepackage{xcolor}
\usepackage{placeins}
\usepackage{booktabs}
\usepackage[colorlinks=true, linkcolor=blue, citecolor=blue, urlcolor=blue]{hyperref}
\newcommand{\gaia}{\textit{Gaia}}

\newcommand{\sos}{SOS}
\providecommand{\grp}{\ensuremath{G_\mathrm{RP}}}
\providecommand{\gbp}{\ensuremath{G_\mathrm{BP}}}

\begin{document}

   \title{\textit{Gaia} Data Release 4}

   \subtitle{Specific processing and validation of all-sky RR Lyrae and Cepheid stars - The Cepheid sample}

   \author{V. Ripepi \inst{1}
          \and
          R. Molinaro \inst{1}
            \and
          G. Clementini \inst{2}
          \and 
          S. Leccia \inst{1}
          \and 
          M. Marconi\inst{1}
          \and
          A. Garofalo\inst{2}
          \and
          L. Moln\'ar \inst{3,4}
          \and
          I. Musella\inst{1}
         \and
          E. Plachy \inst{3}
           \and
          P. Sartoretti\inst{5}
          \and
          L. Szabados\inst{3}
          \and
          E. Trentin\inst{1}
          \and
          M. Audard\inst{6}
          \and 
          C.\ Chaudet\inst{7}
          \and
          N. Chornay\inst{7}
          \and
          B. Holl\inst{6}
            \and
          G. Jevardat de Fombelle\inst{7}
          \and
          N. Mowlavi\inst{6}
         \and  
          K. Nienartowicz\inst{7,8}
         \and
          L. Rimoldini\inst{7}
          \and 
          P.\ Garc\'ia-Lario\inst{9}
          \and 
          P.\ Gavras\inst{10}
          \and
          D.~W. Evans\inst{11} 
          \and 
          M.\ Riello\inst{11}
          \and
          L. Eyer\inst{6}
          }

\institute{ 
INAF-Osservatorio Astronomico di Capodimonte, Salita Moiariello 16, 80131, Naples, Italy\\  \email{vincenzo.ripepi@inaf.it}
\and
INAF-Osservatorio di Astrofisica e Scienza dello Spazio, Via Gobetti 93/3, I-40129 Bologna, Italy 
\and
HUN-REN CSFK Konkoly Observatory, Konkoly Thege Mikl\'os \'ut 15-17, 1121 Budapest, Hungary
\and
ELTE E\"otv\"os Lor\'and University, Institute of Physics, 1117, P\'azm\'any P\'eter s\'et\'any 1/A, Budapest, Hungary
\and
UNIDIA, Observatoire de Paris, Universit\'{e} PSL, CNRS, 5 place Jules Janssen, 92190 Meudon, France
\and
Department of Astronomy, University of Geneva, Chemin Pegasi 51, 1290 Versoix, Switzerland
\and
Department of Astronomy, University of Geneva, Ch. d'Ecogia 16, 1290 Versoix, Switzerland
\and
Sednai S\`arl, 4 Rue de Marbiers, 1204, Geneva, Switzerland      
\and
European Space Agency (ESA),
European Space Astronomy Centre (ESAC),
Camino bajo del Castillo, s/n,
Urbanizaci\'on Villafranca del Castillo,
E-28692 Villanueva de la Ca\~nada, Madrid, Spain
\and
Starion for European Space Agency (ESA),
Camino bajo del Castillo, s/n,
Urbanizaci\'on Villafranca del Castillo,
Villanueva de la Ca\~nada, E-28692 Madrid, Spain
\and
Institute of Astronomy, University of Cambridge, Madingley Road, Cambridge CB3 0HA, UK
}

   \date{Received September 15, 1996; accepted March 16, 1997}

  \abstract
   {As pulsating stars, Cepheids are essential to various fields of astrophysics. Classical Cepheids, in particular, serve as primary benchmarks for calibrating the extragalactic distance scale and act as effective tracers of stellar populations in studies of Galactic structure. The \gaia\ Fourth Data Release (DR4) provides enhanced data for these variables based on the first 66 months of the mission's operations.}
   {The main purpose of this paper is to present the \gaia\ DR4 catalogue of Cepheids of all types, produced using the specific object study (\sos)\ \texttt{Cep\&RRL} pipeline.}
   {We describe the methods used to remove spurious detections from the sample, validate the pipeline results, and re-classify sources that were initially assigned incorrect types by the automated processing.}
   {The \gaia\ DR4 catalogue includes multi-band time-series photometry and \sos\ pipeline characterisation for a total of 19\,339 Cepheids (30 objects excluded as non-Cepheids). The sample is distributed across several major systems, including 4965 stars in the Large Magellanic Cloud (LMC), 4817 in the Small Magellanic Cloud (SMC), 685 in Messier 31 (M31), 362 in Messier 33 (M33), and 59 in NGC\,6822. An additional 8421 objects are located in the All Sky region, which covers the Milky Way field, various open and globular clusters, and several external galaxies, from small satellites of the Galaxy up to distant objects in the Local Volume. Within the full sample, 1102 sources were previously known as variables but have been reclassified here. Furthermore, 1174 stars appear to have no prior record of variability and are presented as new Cepheid discoveries made by \gaia.}
  {}

   \maketitle
%
%________________________________________________________________

\section{Introduction}

Variable stars broadly categorised as Cepheids fall into three distinct sub-classes: classical Cepheids (DCEPs, prototyped by $\delta$ Cephei), Type II Cepheids (T2CEPs), and anomalous Cepheids (ACEPs).
The primary importance of DCEPs lies in their period–luminosity (PL) and period–Wesenheit\footnote{The Wesenheit magnitudes are reddening-free by construction, as far as the reddening law is known \citep[][]{Madore1982}} (PW) relations. 
These relations are the cornerstones of the extragalactic distance ladder 
\citep[e.g.][]{Leavitt1912, Riess2021}. Beyond their use as distance indicators, DCEPs are vital for studying stellar evolution and Galactic structure. Because their pulsation periods are directly linked to intrinsic physical parameters—such as mass, luminosity (which is related to mass according to stellar evolution predictions), and effective temperature—they serve as an independent benchmark for testing stellar evolution models. Due to their relatively young ages ($\sim$50–500 Myr), DCEPs are primarily found in the thin disc of the Milky Way. 
By applying precise distances derived from their PL and PW relations, these stars can be used to model the Galactic disc and map the spiral arms where star formation is most prevalent \citep[e.g.][and references therein]{Skowron2019, Poggio2021,GaiaDrimmel2023}. Furthermore, when spectroscopic chemical abundances are available, DCEPs act as effective tracers of the Milky Way's metallicity gradient \citep[e.g.][and references therein]{Genovali2014, Ripepi2022a,daSilva2023,Trentin2024b,Trentin2026}. 

While DCEPs are massive ($M\sim$3--11 $M_{\odot}$) and young, T2CEPs are generally lower-mass, evolved stars of intermediate-to-old ages. Based on their periods and evolutionary states, T2CEPs are subdivided into three subclasses: BL Herculis stars (BLHER; periods of approximately 1--4 days), W Virginis stars (WVIR; periods of approximately 4--24 days), and RV Tauri stars (RVTAU; periods of approximately 20--150 days). BLHER and WVIR variables are more luminous and slightly less massive ($M\sim$0.55--0.7 $M_{\odot}$) than RR Lyrae stars \citep{Caputo1998, Sandage2006}. They are older than 10 Gyr, generally metal-poor, and distributed across all major Galactic components, including the disc, bulge, and halo. Although RVTAU stars are traditionally included as a subclass of T2CEPs \citep{Feast2008}, they represent a late evolutionary phase—post-asymptotic giant branch (post-AGB) objects transitioning towards the planetary nebula stage—for both low- and intermediate-mass stars. Consequently, any evolutionary link between RVTAU stars and the lower-mass WVIR variables should be approached with caution. T2CEPs, particularly the BLHER and WVIR subclasses, obey tight PL and PW relations (especially in the near-infrared, NIR), making them excellent distance indicators \citep{Matsunaga2011, Ripepi2015, Sicignano2024, Marconi2025, Das2026}.

The ACEPs have periods between 0.4 and 2.5 day. They are notably brighter than RR Lyrae stars, with absolute magnitudes that are 0.3--2.0 mag brighter  \citep{Caputo2004}. ACEPs are thought to be in the central helium-burning stage of evolution. They typically have masses between 1.3 and 2.1 $M_{\odot}$ and very low metallicities ($Z < 0.0004$, or [Fe/H] $< -1.6$ dex; \citealt{Marconi2004}). Like RR Lyrae stars, ACEPs can pulsate in the fundamental or first overtone modes. In both cases, they exhibit well-defined PL and PW relations, which are particularly evident in samples from the Large Magellanic Cloud \citep[LMC;][]{Ripepi2014, Sos2015, Sicignano2025}. They are also known to exhibit peculiar chemical patterns in their atmospheres \citep[][]{Ripepi2024}. 

Significant progress in studying variable sources has been achieved through the \gaia\ mission \citep{Gaia2016Prusti} through its successive data releases \citep[DR1, DR2, EDR3, and DR3;][]{Gaia2016Brown, Gaia2018, Gaia2021, Riello2021,GaiaVallenari}. The multi-epoch nature of \gaia\ observations provides a robust framework for identifying and classifying diverse classes of variable stars across the entire Hertzsprung-Russell diagram \citep[HRD; see][Chornay et al., in prep.]{Eyer2019,Eyer2023,Rimoldini2023}. In \gaia\ DR1, $G$-band time-series photometry and parameters derived from light curves were released for a limited sample near the LMC, consisting of 599 Cepheids and 2595 RR Lyrae stars \citep[]{Clementini2016}. By 2018, \gaia\ DR2 expanded this significantly, providing data for over 550\,000 variable objects \citep{Holl2018}, including approximately 9500 Cepheids and 140\,000 RR Lyrae stars \citep[]{Clementini2019}. In December 2020, \gaia\ Early Data Release 3 \citep[EDR3;][]{Gaia2021} provided mean photometry, parallaxes, and proper motions, but omitted time-series data. Subsequently, these epoch data were available in \gaia\ Data Release 3 \citep[DR3;][]{GaiaVallenari}, which provided time-series data for multi-band photometry and radial velocities (RVs) for nearly 12 million variable sources \citep{Rimoldini2023}, including about 15\,000 Cepheids \citep[][]{Ripepi2023} and 270\,000 RR Lyrae variables \citep[][]{Clementini2023}.   

The specific objects study (SOS) pipeline for Cepheids and RR Lyrae stars (\texttt{Cep\&RRL}) was developed to validate and characterise these variables as observed by \gaia. The pipeline is described in detail in previous papers. The general properties of the complete variable object sample in \gaia\ DR4 are discussed in Eyer et al., in prep., which also outlines the preliminary variability analysis steps taken before the \sos\ processing stage \citep[see also][]{Holl2018, Eyer2023}. 

The scope of the present paper is to detail the properties and characteristic parameters of the Cepheids included in the DR4 {\tt vari\_cepheid} catalogue. Specifically, our objectives are to:

\begin{enumerate}
\item[(i)] 
illustrate the modifications made to the \sos\ pipeline for processing the DR4 photometric and RV time series provided by the general classification pipelines 
(Chornay et al., in prep.);
\item[(ii)] 
discuss the procedures used to clean the Cepheid sample released in \gaia\ DR4;
\item[(iii)] 
present the collective properties of the DR4 Cepheids;
\item[(iv)] 
describe the validation methods used to estimate the sample's completeness and contamination.
\end{enumerate}

%A companion paper (Clementini et al., in prep.) details the \sos\ pipeline and its results regarding RR Lyrae variables. 

\section{Changes in the pipeline since DR3}
\label{sect:changes}

In this section we describe the main changes in the Cepheid trunk of the \sos\ \texttt{Cep\&RRL} pipeline. The variations common to both Cepheid and RRL trunks will be described in the companion paper (Clementini et al., in prep.).  

\subsection{Subregions in the sky}

For the processing of the DR3 data, the \sos\ pipeline subdivided the sky into five regions: four around the LMC, Small Magellanic Cloud (SMC), M31 and M33, respectively. A fifth one, called All Sky, included all the remaining stars, which mainly belonged to the Milky Way (MW). This subdivision allowed us to take advantage of the different observational properties of Cepheids and RR Lyrae stars in the quoted galaxies and the MW. Indeed, in each external galaxy, our pulsators can be considered all more or less at the same distance from us, so that we can simply use their apparent magnitudes to define their position in and around the reference PL or PW relations. On the contrary, in the MW we need absolute magnitudes calculated from \gaia\ parallaxes to place these stars on the PL and PW diagrams. These differences, in turn, required different steps in the \sos\ pipeline.

In DR4 we added a new subregion around the Local Group (LG) dwarf galaxy NGC\,6822, which hosts a sizeable sample of DCEPs within each of \gaia\ photometric limiting magnitude \citep[][]{Antonello2002,Piet2004_NGC6822}. 
The coordinates of the five subregions are listed in Table~\ref{tab:subregions}. As in \citet{Ripepi2023}, the All Sky region includes everything outside the quoted subregions. The vast majority of the stars contained in All Sky belong to the MW, with a non-negligible fraction of objects
belonging to dwarf galaxies in the LG, as well as to more distant galaxies.

\begin{table}
\caption{Sky subregions considered by the \sos\ pipeline: a sixth subregion, called All Sky, comprises all the sky except for the five subregions listed in the table.}             
\label{tab:subregions}  
\centering 
\setlength{\tabcolsep}{3pt}
\footnotesize
\begin{tabular}{c c c c c} 
\hline\hline               
galaxy & RA$_{min}$ & RA$_{max}$ & Dec$_{min}$ & Dec$_{max}$ \\    
       &    J(2000)       &   J(2000)        &     J(2000)      & J(2000)        \\
            &   (deg)           &     (deg)        &     (deg)        &    (deg)       \\
\hline                        
LMC &   67.50 & 97.50 & $-75.000$ &$-62.000$ \\
SMC &   0.00   &  30.00 & $-76.000$ &$-70.000$   \\
M31 &   8.75 & 12.75 & 39.667 & 42.833 \\
M33 &   22.90 & 24.00 & 30.000 & 31.300 \\
NGC\,6822 & 295.875 & 296.5625 & $-$15.0361 & $-$14.5389\\
\hline                      
\end{tabular}
\end{table}

\subsection{Interstellar absorption from period-colour relations}

A new product for DR4 is the $G$-band extinction map. Accounting for extinction is especially critical in the Milky Way, where absorption along the Galactic disc can reach several magnitudes. By contrast, extinction in the LMC and SMC is generally low and can be measured more precisely using methods other than the DCEP period–colour (PC) relation—such as the Red Clump technique \citep[see][and references therein]{Skowron2021}. Indeed, the PC relation is one of the projections of the DCEP period-luminosity-colour relation \citep[][]{Madore1991} and therefore has an uncertainty due to the range in magnitude at fixed period and colour, as well as to the effect of metallicity, as the border of the instability strip and the PC relation itself depend on this quantity \citep[see e.g.][]{Bono1999,Tammann2003}. Previous studies based on the LMC and SMC reported dispersions for the PCs of the order of 0.07-0.08 mag in the $(V-I)$ colour \citep[][]{Sandage2004,Sandage2009}. We aim to calibrate the PC relation in the $Gaia$ colours ($G_{\rm BP}-G_{\rm RP}$) for the Galactic DCEPs. To this goal, we adopted the independent and homogeneous reddening estimates for DCEPs in the MW compiled by \citet{Groenewegen2018}. We cross-matched this list with the list of known DCEPs with DR4 photometry, finding 439 objects in common.  We verified the quality of the DR4 photometry for these objects using different quality flags calculated by the pipeline (see below).  
In principle, all stars have usable magnitudes; however, we rejected five objects because their mean $G_{\rm BP}$ or $G_{\rm RP}$ magnitude errors exceeded 0.05 mag. Note that 90\% of the adopted DCEPs have such errors $<$0.01 mag. We then rejected an additional ten stars classified as ACEPs or T2CEPs in \citet{Ripepi2023} and an additional twelve objects which have an uncertainty on $E(B-V)>0.15$ mag in \citet{Groenewegen2018}. We were therefore left with 412 objects with which to carry out the PC relation fitting.
We converted the periods of 1O and 1O/2O DCEPs to their equivalent fundamental-mode periods using the relation of \citep{Feast1997}. For F/1O DCEPs, we used the observed fundamental-mode period.

To pass from the $E(B-V)$ tabulated by \citet{Groenewegen2018} to the needed $E(G_{\rm BP}-G_{\rm RP})$ we adopted the conversion by \citet{Casagrande2018}, i.e. $E(G_{\rm BP}-G_{\rm RP})=1.34 \times E(B-V)$. 
We fitted the PC relation adopting the {\tt ltsfit} package \citep[][]{Cappellari2013}, which allows us to carry out a robust outlier removal. By adopting a sigma-clipping threshold of 2.5, we finally obtained the following relation, based on 376 stars:

\begin{equation}
     (G_{\rm BP}-G_{\rm RP})_0^{MW} =  (0.881\pm0.003)+(0.318\pm0.009)(\log P -1.0)\\
    \label{eq:PC_MW}
,\end{equation}

\noindent
with a dispersion of $\sigma$=0.063 mag. Figure~\ref{fig:reddening} illustrates the fitting procedure, showing a tight relation between colour and period with minimal dispersion.

To estimate the absorption in the $Gaia$ G band, which is the published quantity, we adopted the value from \citet{Ripepi2019}: $A_G=2.00\times E(G_{\rm BP}-G_{\rm RP})$. 
Since the tabulated parameter is $A_G$, readers can convert to $E(B-V)$ using the relation: $E(B-V)=0.373 \times A_G$.

\subsection{Binarity analysis}

In DR4, the \sos\ pipeline for Cepheids has been upgraded to include a dedicated module designed to systematically search for and characterise binary systems using RV time series.
The identification of binarity and the characterisation of the corresponding orbits are performed through a multi-step approach described below, for all Cepheid sources whose RV time series contain more than 30 data points.

\subsubsection{Trend analysis}
An initial, computationally efficient hint regarding the presence of a companion is obtained by analysing the behaviour of the RV residuals around the Fourier model constructed by fitting the RV time series using a truncated Fourier series.
By systematically studying the residuals of the Fourier fit ($\text{RV}_{\text{resid}}$) for a sample of both well-known binary and known single sources, we noted that binary systems systematically exhibit a trend when plotted as a function of the observation time (barycentric Julian day, BJD). This trend, which arises from the underlying orbital motion of the system, becomes increasingly evident and linear for longer orbital periods, where the \gaia\ observational baseline covers only a fraction of the orbit.  To mathematically characterise this signature and  flag potentially binary candidates, we modelled the residuals around the Fourier fit, using a simple linear regression  as a function of the observing time:  
\begin{equation}
    \rm RV_{resid} = \alpha + \beta \cdot Gaia_{time}
\end{equation}
We then adopt the signal-to-noise ratio S/N= $\frac{|\beta|}{\sigma_\beta}$) of the derived slope as our diagnostic parameter to identify the presence of a trend. If this ratio is greater than a configured threshold value, the source is assigned a binarity flag equal to true \texttt{binarity\_flag} column in the \texttt{vari\_cepheid} table. To calibrate the optimal threshold limit for the S/N, capable of separating binaries from single stars, we analysed the distributions of the S/N values obtained for our control samples, consisting of 65 DCEPs with verified binary detection reported in the literature \citep[][requiring $\rm N_{pt}$>15]{Kervella2019}  and a reference sample of 58 single Cepheids.  

\begin{figure}[h]
    \centering
    \includegraphics[width=9cm]{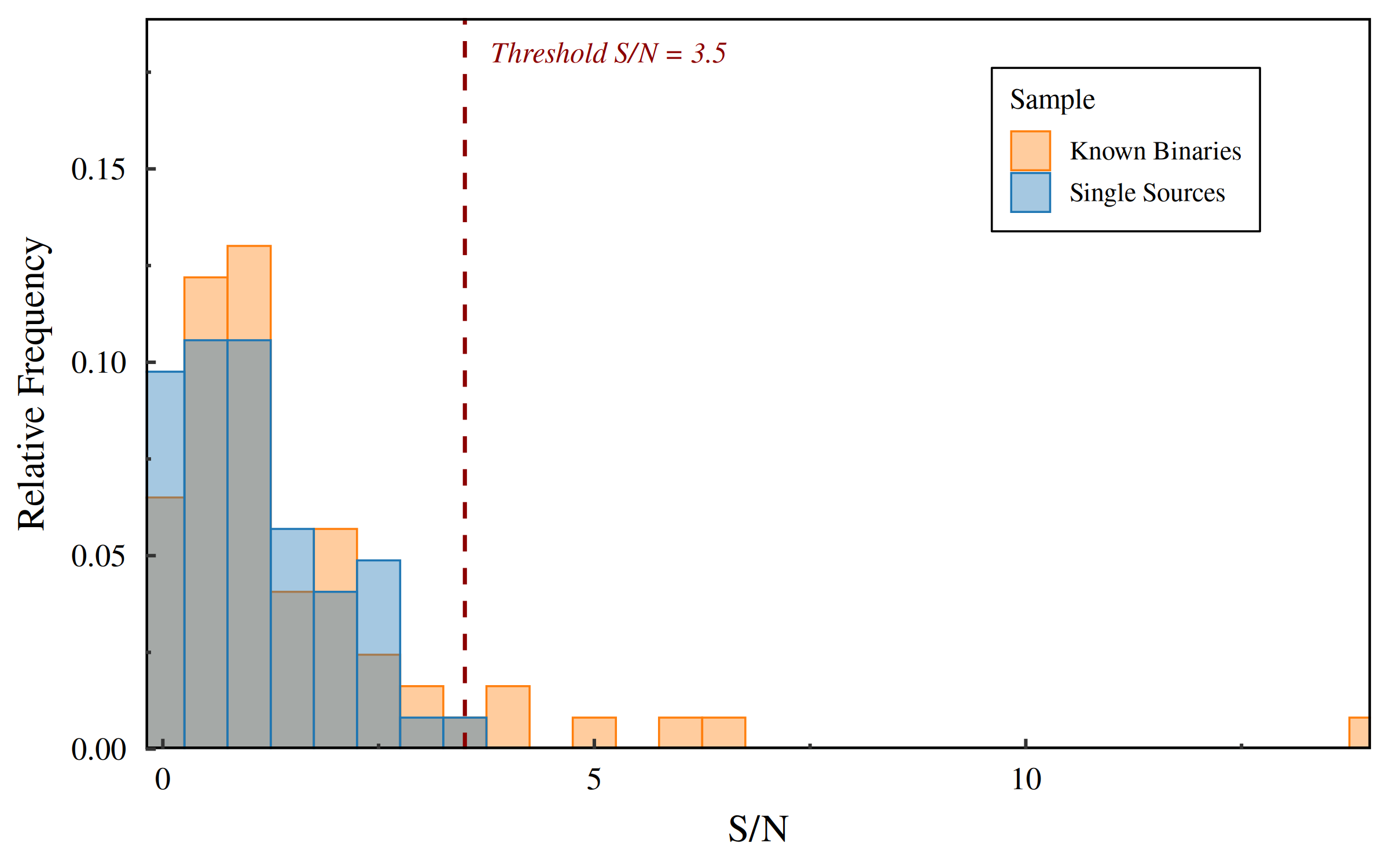}
    \caption{Relative frequency distribution of the slope S/N  derived from the linear regression of the RV residuals around the pulsation Fourier RV model. The blue and orange histograms represent the relative frequencies for the control sample of single sources ($N=58$) and the sample of known binary Cepheids ($N=65$) with more than 15 RV epochs, respectively. The vertical dashed red  line marks the adopted empirical threshold at S/N=3.5.}
    \label{fig:binarity_trend_rv2}
\end{figure}
As shown in Fig.~\ref{fig:binarity_trend_rv2}, the single sources (blue histogram) are strongly clustered at very low significance, with almost all sources showing S/N$<$ 3.5. In contrast, the known binary Cepheids (orange histogram) display a much wider distribution that extends towards highly significant values.  Based on this clear separation, we adopted a threshold of S/N=3.5 to assign the binarity flag. 

An illustrative example of this linear trend detection is shown in Fig.~\ref{fig:Trend_3027132193353526656} for the source \gaia\ DR4 3027132193353526656. While the top panel depicts the phase-folded RV time series fitted with the pulsation Fourier model, the bottom panel highlights a distinct, long-term linear trend in the residuals with a highly significant slope (S/N= 21.4), well above our selection threshold.

\subsubsection{Fit of the orbit and pulsation}
The \sos\ pipeline also performs the simultaneous fit of pulsation and orbital parameters for all Cepheid sources whose RV time series contain more than 30 data points. For these sources, the  RV time series is fitted with a global function that accounts for both the stellar pulsation and the orbital motion simultaneously \citep{Gallenne_2018ApJ...867..121G}:
\begin{equation}
   V(t_{j}) = V_{\gamma} + \sum_{i=1}^{n} A_{i} \cos(2i\pi\phi_{j} + \Phi_{i}) + K \left[ \cos(\omega + v(t_j)) + e \cos \omega \right]
    \label{eq:full_orbit_pulsation}
,\end{equation}
where $\rm V_{\gamma}$ is the systemic velocity of the barycentre, and the second term is a truncated Fourier series modelling the stellar pulsation at the corresponding pulsational phase, $\rm \phi_j$. The third term describes the RV perturbation induced by the orbit, where K is the semi-amplitude of the RV curve, e is the orbital eccentricity, $\omega$ is the argument of periastron, and $\rm v(t_j)$ is the true anomaly at the observation time, $\rm t_j$.

The true anomaly $\rm v(t)$ is computed numerically from the eccentric anomaly $\rm E(t)$ through the standard relation
\begin{equation}
   \tan \left(\frac{v(t)}{2}\right) = \sqrt{\frac{1+e}{1-e}} \tan\left(\frac{E(t)}{2}\right)
,\end{equation}
where $  E(t)$ is implicitly defined at each epoch by solving Kepler's equation:
\begin{equation}
     E(t) - e \sin E(t) = \frac{2\pi(t - T_{p})}{P_{\mathrm{orb}}}
,\end{equation}
with $  P_{\mathrm{orb}}$ denoting the orbital period and $  T_p$ the time of periastron passage.

To bypass the numerical instability of fitting Eq.~\ref{eq:full_orbit_pulsation} directly, we used a linearised formulation of the combined model \citep{Gallenne_2018ApJ...867..121G}:
\begin{equation}
      V(t_{j}) = V_{0} + \sum_{i=1}^{n} A_{i} \cos(2i\pi\phi_{j} + \Phi_{i}) + C_1 \cos v(t_{j}) + C_2 \sin v(t_{j})
    \label{eq:linearized_orbit}
,\end{equation}
where $  V_{0}$ absorbs the constant offset terms:
\begin{equation}
     V_{0} = V_{\gamma} + K e \cos \omega
.\end{equation}
The physically relevant orbital parameters K and $\omega$ are subsequently reconstructed from the fitted linear coefficients $  C_1$ and $  C_2$ as follows:
\begin{equation}
     K = \sqrt{C_{1}^{2} + C_{2}^{2}}
\end{equation}
\begin{equation}
     \tan \omega = \frac{-C_{2}}{C_{1}}
,\end{equation}
where the quadrant of the angle $\omega$ is selected to ensure that $\sin\omega$ shares the same sign as the numerator $  -C_{2}$.

\begin{figure}[h]
    \centering
    \includegraphics[trim=6cm 4.8cm 6.0cm 4cm, clip, width=\textwidth]{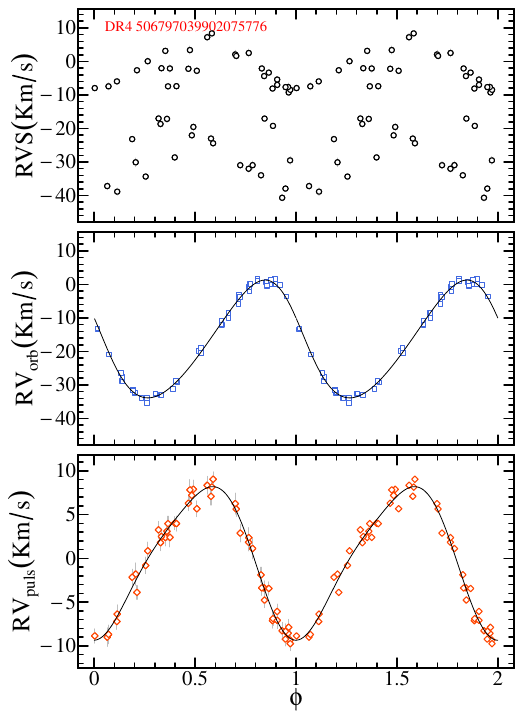}
    \caption{Disentangling orbital motion and pulsation for the source \gaia\ DR4 506797039902075776. 
    \textit{Top:} Raw RV observations folded with the pulsation period. 
    \textit{Middle:} Isolated orbital velocity component ($\text{RV}_{\text{orb}}$) folded on the orbital period with the best-fit Keplerian model (black curve). 
    \textit{Bottom:} Disentangled pulsation velocity curve ($\text{RV}_{\text{puls}}$) after subtracting the orbital contribution, overplotted with the pulsation Fourier model.}
    \label{fig:orbit_solutions}
\end{figure}

An example of the simultaneous fitting process is illustrated in Fig.~\ref{fig:orbit_solutions} for the source \gaia\ DR4\,506797039902075776. The top panel shows the original RV observations phase-folded with the pulsation period, where the high dispersion is due to the unmodelled orbital motion. The middle panel presents the pure orbital velocity component ($\text{RV}_{\text{orb}}$) folded on the orbital period, while the bottom panel highlights the disentangled pulsational component ($\text{RV}_{\text{puls}}$) after subtracting the orbital term, showing a clean pulsation RV curve.  

Although the orbital fit is attempted for all sources satisfying the $  N_{\mathrm{pt}} > 30$ requirement, we implement a highly conservative selection of the obtained results. In particular, an orbital solution is validated and exported by the pipeline as a successful detection only if its parameters satisfy all of the following empirical limits:
\begin{itemize}
    \item Orbital period range: $  200.0 \le P_{\mathrm{orb}} \le 2000.0$~day.
    \item Eccentricity range: $  0.015 \le e \le 0.85$.
    \item RV semi-amplitude range: $  10.0 \le K \le 20.0$~km~s$^{-1}$.
    \item Significance of the semi-amplitude: $  S/N_{K} = \frac{K}{\sigma_{K}} \ge 3$.
\end{itemize}
These boundary limits were established by testing our orbital modelling code on a control sample of well-known binary systems with literature-established orbits \citep[see][]{Szabados2003_XXX}. 

To assess the uncertainties on the derived orbital parameters, we performed a standard non-parametric bootstrap resampling scheme. For each target, we generated $100$ synthetic RV time series by resampling the observed epoch data with replacement. The full orbital fitting pipeline was applied to each bootstrapped dataset, and the parameter uncertainties were derived using the robust standard deviation, defined as $\sigma_{\text{robust}} = 1.4826 \times \text{MAD}$ (Median Absolute Deviation)

\subsection{Metallicity}
To estimate the iron abundance ([Fe/H]) of DCEPs from the \gaia\ DR4 photometry, we calibrated new empirical multivariate relations using light-curve Fourier parameters. This methodology builds upon the framework described by \citet{Molinaro2026}, which was originally developed for fundamental-mode pulsators using \gaia\ DR3 data. We refer the reader to that work where a comprehensive and exhaustive description of the procedure adopted to derive this relation is provided, including the choice of the specific polynomial terms and the feature selection process. For the DR4 release, we updated the calibration for DCEP\_F and successfully established a new relation for DCEP\_1O by adopting the same dataset as in \citet{Molinaro2026}.

For DCEP\_F, the photometric metallicity $\rm [Fe/H]_F$ is derived using a polynomial combination of amplitude ratios, individual amplitudes, and peak-to-peak G-band amplitude up to the fourth order, expressed in symbolic form as
\begin{equation}
\begin{aligned}
\rm [\text{Fe/H}]_F = \, & \beta_0 + \beta_1 (R_{31}^{G})^4 + \beta_2 (R_{31}^{G})^2 + \beta_3 (A_{1}^{G})^4 + \beta_4 (A_{1}^{G})^2 + \\
& \beta_5 (A_{1}^{RP}) + \beta_6 (A_{1}^{RP})^2 + \beta_7 (A_{1}^{RP})^4 + \\
& \beta_8 (R_{21}^{RP}) + \beta_9 (R_{21}^{RP})^2 + \beta_{10} (A_{2}^{RP}) + \beta_{11} (A_{2}^{RP})^2 + \\
& \beta_{12} (A_{3}^{RP}) + \beta_{13} (A_{3}^{RP})^2 + \beta_{14} (A_{3}^{RP})^4 + \\
& \beta_{15} (amp^{G}) + \beta_{16} (amp^{G})^2 + \beta_{17} (amp^{G})^4
\end{aligned}
\label{eq:feh_fund}
,\end{equation}
where $A_i^X$ and $R_{i1}^X$ (with $R_{i1}^X = A_i^X / A_1^X$) represent the Fourier amplitudes and amplitude ratios in the generic band $X$ ($G$ or $RP$), respectively, and $amp^G$ is the peak-to-peak G-band amplitude.

For the DCEP\_1O, we derived a linear relation linking the metallicity $\rm [Fe/H]_{1O}$ to a combination of light-curve amplitudes, phase differences, and the phase rise time:
\begin{equation}
\rm [\text{Fe/H}]_{1O} = \gamma_0 + \gamma_1 (amp^{G}) + \gamma_2 (A_{1}^{G}) + \gamma_3 (\phi_{21}^{G}) + \gamma_4 (\phi_{21}^{RP}) + \gamma_5 (\phi_{\text{rise}})
\label{eq:feh_fo}
,\end{equation}
where $\phi_{21}^X = \phi_2^X - 2\phi_1^X$ is the second-order Fourier phase difference, and $\phi_{\text{rise}}$ represents the rise time (in phase) of the light curve (see Sect.~\ref{sect:riseTime}). 

The best-fit parameters $\rm \beta_i$ and $\rm \gamma_i$ for both relations are summarised in Table~\ref{tab:coefficients}. The uncertainties on the $\beta$s and $\gamma$s coefficients reported in the table, were estimated through a bootstrap resampling approach. Specifically, we performed 1000 independent bootstrap simulations, consisting of resampling with replacement the calibration dataset used for the fit. The coefficients were re-estimated for each experiment, and the final error on each parameter was obtained by calculating the MAD of the resulting distributions. The covariance between the coefficients was not considered in this analysis.
Finally we want to stress that to ensure numerical stability and prevent round-off errors when implemented in computational pipelines, the coefficients and their errors are reported with extended precision.

\subsection{New period-luminosity relations}

Table~\ref{tab:pw_relations_dr4} lists the best-fit coefficients for the new DR4-based PW relations derived for a calibration sample of Galactic DCEPs with known classifications from the literature, mainly relying on our previous DR3 work \citep[][]{Ripepi2023}. To construct the sample, sources were first selected by applying an astrometric quality cut of $\texttt{RUWE} < 1.4$. Parallaxes were subsequently corrected for the new DR4 zero-point bias based on a preliminary recipe by Lindegren et al. in prep. and calculated in the context of the DPCG (Data Processing Centre of Geneva; see Eyer et al., in prep.). The functional form fitted to the data is identical to that adopted in \gaia\ DR3 \citep{Ripepi2023}. The pivot period $\log P_{\mathrm{pivot}}$ for each class was set to the mean period of the corresponding sample (see Table~\ref{tab:pw_relations_dr4}). We note that minor variations in the chosen pivot values do not significantly affect the fitting results. A weighted linear fit was performed for each pulsation class, combined with an iterative outlier-rejection procedure. Specifically, sources deviating by more than 4 times the double-MAD of the residuals were removed. 
An exception was made for ACEPs: due to their smaller sample size and parameter degeneracies, their slopes ($\beta$) were fixed to the values derived for the LMC \citep{Ripepi2023}.

Comparing the newly derived \textit{Gaia}~DR4 PW relations with those from DR3, the slopes are generally consistent within $1$--$3\sigma$ (e.g. agreeing within $0.05\sigma$ for T2CEPs and $1.2\sigma$ for first-overtone DCEPs). The zero points exhibit a systematic shift of $\sim 0.10$--$0.23\,\text{mag}$ towards brighter values across all classes. This offset is primarily attributable to the correction of the \textit{Gaia} parallax zero-point bias applied in DR4 (which was omitted in DR3). Crucially, because any application of these DR4 PW relations will likewise utilise zero-point-corrected DR4 parallaxes for target objects, this shift is fully self-consistent and does not introduce a net systematic offset compared to DR3.  
Additional improvements stem from the substantially expanded sample sizes (e.g. increasing from $N=4$ to $N>120$ for ACEPs) and the higher astrometric precision provided by the longer \textit{Gaia}~DR4 baseline.
The use of the new relation in the \sos\ pipeline is identical to the DR3 procedure \citep[][]{Ripepi2023}; therefore, we do not repeat it here.

\begin{table}
\caption{Parameters of the period-Wesenheit relations adopted for Cepheid classification in \gaia\ DR4.}
\label{tab:pw_relations_dr4}
\centering
\footnotesize\setlength{\tabcolsep}{3pt}
\begin{tabular}{lcccccc}
\hline\hline
\noalign{\smallskip}
Class & rms & Slope ($\beta$) & ZP & $\log P_{\mathrm{pivot}}$ & $N_{\mathrm{data}}$ \\ 
 & (mag) & & (mag) & &  \\
\noalign{\smallskip}
\hline
\noalign{\smallskip}
ACEP\_1O & 0.162 & $-3.500 \text{ (fix)}$ & $-1.617 \pm 0.054$ & $-0.145$ & 121  \\ 
ACEP\_F  & 0.090 & $-3.080 \text{ (fix)}$ & $-1.535 \pm 0.047$ & $0.095$ & 129  \\ 
DCEP\_1O & 0.019 & $-3.678 \pm 0.035$   & $-3.110 \pm 0.018$ & $0.247$ & 1050 & \\
DCEP\_F  & 0.014 & $-3.621 \pm 0.052$   & $-2.514 \pm 0.042$ & $0.789$ & 1892 \\ 
T2CEP & 0.041 & $-2.537 \pm 0.025$   & $-1.132 \pm 0.027$ & $0.854$ & 1530 \\ 
\noalign{\smallskip}
\hline
\end{tabular}
\end{table}

\subsection{Period--luminosity and period--Wesenheit relations for LMC and SMC 2O}
To extend the capabilities of the \sos\ pipeline for \gaia\ DR4, we updated the classification algorithm to include second-overtone DCEPs (DCEP\_2O). To train and calibrate the classification modules, we leveraged the optical classification provided by the OGLE survey for 2O pulsators, deriving updated PL and PW relations in the \gaia\ photometric passbands ($G$, $G_{\rm BP}$, $G_{\rm RP}$). To maximise the sample size used for deriving these relations, we complemented the single-mode DCEP\_2O pulsators with multi-mode DCEPs from OGLE in which the 2O mode is dominant. For the LMC, our selection yielded 335 candidate sources with complete three-band \gaia\ mean photometry. Similarly, for the SMC, we selected a sample of 322 sources. Conversely, for the Milky Way, we were unable to derive a reliable calibration relation due to the very limited number of confirmed DCEP\_2O pulsators currently known in the Galaxy. The coefficients of the resulting PL and PW relations are listed in Table~\ref{tab:pw_pl_2o_dr4}.

\subsection{Quality flags}
\label{sect:qualityFlags}

In DR4 we introduced two metrics to evaluate the reliability of the light (or RV) curves and, in turn, of the derived quantities. The first metric is the 'uniformity index' ($UI$), which measures the sampling of the light curve. We compute this using the formulation established by \citet{madore2005nonuniform}:

\begin{equation}UI = \frac{N}{(N-1)} \Bigl[1 - \sum^N_{l=1} (\phi_{l+1}-\phi_l)^2 \Bigr],\end{equation}

\noindent
where $\phi$ represents the phase and $N$ indicates the total number of observations. Acting as a normalised variance, $UI$ reaches unity when the phase coverage is completely uniform and non-redundant. Typically, light (or RV) curves are considered well-sampled if $UI > 0.95$. The $UI$ was calculated for the four photometric bands and the RV data under the following names: \texttt{uniformity\_index\_g, uniformity\_index\_bp, uniformity\_index\_rp, uniformity\_index\_grvs, uniformity\_index\_rvs}.  

The second metric is the light curve quality flag, which we compute by dividing the standard deviation of the raw time series by the RMS of the fitting residuals. This value acts as an empirical S/N. Values of this ratio larger than 3 generally identify high-quality light curves with minimal scatter. Similar to the previous parameters, the naming of the parameters for the photometric and RV data is: \texttt{lc\_quality\_flag\_g, lc\_quality\_flag\_bp, lc\_quality\_flag\_rp, lc\_quality\_flag\_grvs, rv\_quality\_flag}.

\begin{table}
\centering
\caption{Best-fit coefficients of the PW and PL (in the $G$ band) relations derived for DCEPs pulsating in the second overtone (DCEP 2O) in the SMC and LMC.}
\label{tab:pw_pl_2o_dr4}
\smallskip
\footnotesize\setlength{\tabcolsep}{3pt}
\begin{tabular}{l c c c c c}
\hline
\hline
Galaxy & Relation & Slope ($\beta$) & ZP & rms & $N_{\text{pts}}$ \\
       &          &  (mag/dex)       & (mag) & (mag) & \\
\hline
SMC & PW & $-3.605 \pm 0.127$ & $15.705 \pm 0.029$ & 0.171 & 322 \\
    & $PLG$ & $-3.530 \pm 0.188$ & $16.784 \pm 0.048$ & 0.251 & 322 \\
\hline
LMC & PW & $-3.487 \pm 0.043$ & $15.158 \pm 0.010$ & 0.101 & 335 \\
    & $PLG$ & $-3.435 \pm 0.071$ & $16.419 \pm 0.019$ & 0.182 & 335 \\
\hline
\end{tabular}
\end{table}

\subsection{Consolidated sources}
\label{sect:consolidated}

A new feature of DR4 is the inclusion in the main source catalogue of the so-called 'consolidated' sources (see Gaia Collaboration, Brown et al., in prep., for full details). This means that if a specific pipeline provides a better value for a given quantity, such as average magnitude, then that value is 'consolidated' in the main source (with the respective error) instead of the value provided by the standard photometric pipeline. In the case of Cepheids (and pulsating stars, in general), this procedure is reasonable because the arithmetic average in magnitude is not representative of the 'static' magnitude the stars would have if they were not pulsating \citep[e.g.][]{Caputo1999_colours}. The specific procedure we apply in the \sos\ package provides superior average magnitudes compared with the normal arithmetic average \citep[see][]{Clementini2016}. Similar considerations apply to the RV curves. 
However, to guarantee the reliability of the consolidated sources, stringent quality control constraints are applied to the photometric and RV parameters. These validation rules evaluate measurements across four primary datasets: $G$, $G_{\rm BP}$, and $G_{\rm RP}$ band photometry, and RV. We recall that the $G_{RVS}$ photometry is not consolidated. 
As implemented in the validation framework, each source must satisfy the respective conditions detailed in Table~\ref{tab:consolidation_constraints}.

If an object lacks valid measurements or fails any single criterion within a dataset's rule set, it is marked as ineligible for that specific band or instrument. These independent dataset checks ultimately define the composite flags \texttt{eligibility\_flag\_phot\_all}, \texttt{eligibility\_flag\_phot}, and \texttt{eligibility\_flag\_rv}. If these Boolean flags are \texttt{True}, then the following quantities are consolidated in the three cases, respectively: the $G$, $G_{\rm BP}$, and $G_{\rm RP}$ bands; the $G$-band only; the RV value. 
In total, we consolidated 12\,092, 3361, and 838 stars in the three cases above, respectively.

\subsection{Model convergence criteria and fallback strategy}

A new feature introduced in DR4 concerns the modelling of the light and RV curves. In cases where the Fourier model fails to converge, or if the peak-to-peak amplitude exceeds a maximum predefined threshold set in the pipeline configuration (2.2 mag for photometric light curves and $100~\text{km}\,\text{s}^{-1}$ for RV curves), the model is rejected. Under these conditions, the pipeline outputs only the basic statistics of the data: the mean value (calculated in intensity for the photometric bands) and the standard deviation. 
To identify sources where Fourier modelling encountered issues, it is sufficient to select objects whose \texttt{peak\_to\_peak\_x} is \texttt{NULL} but \texttt{int\_average\_x} is not \texttt{NULL}, with \texttt{x = g, bp, rp, grvs}. Similarly, for RV, \texttt{peak\_to\_peak\_rv} is \texttt{NULL} but \texttt{average\_rv} is not \texttt{NULL}. This is because peak-to-peak amplitudes are calculated only in the presence of a Fourier model of the light curve. 
In all these cases, the mean intensity magnitudes have been obtained by computing the intensity average of the observed measures, while the average RV has been obtained by computing the mean of the measured radial velocities.

\subsection{Rise time parameter derivation}
\label{sect:riseTime}

Using the $G$-band Fourier model, we also derived the light curve rise time parameter \texttt{phi\_rise}, defined as the phase difference between the light minimum and the subsequent light maximum, following the definition introduced by \citet{schmidt1991AJ....102.1766S}. This parameter is useful to distinguish highly skewed light curves (\texttt{phi\_rise}$\sim 0.1-0.2$) from more sinusoidal ones (\texttt{phi\_rise}$>0.2$).

\section{Application of the \sos\ \texttt{Cep\&RRL} pipeline to the DR4 data}

The \gaia\ DR4 data analysed by the SOS pipeline consist of $G$ and integrated \gbp, \grp, and $G_{RVS}$ time-series photometry as well as RV time series. 
The RVS pipeline and its products, including the epoch $G_{RVS}$ photometry, are described and validated in Sartoretti et al., in prep., while the properties and validation of the epoch RVs are presented in Blomme et al., in prep. Both the epoch RVs and the epoch $G_{RVS}$ magnitudes are published in the \texttt{rvs\_epoch\_parameters\_single} and \texttt{rvs\_epoch\_parameters\_double} tables. Epoch RVs are extracted only for sources with \texttt{external\_apparent\_grvs} $\leq$ 14 mag\footnote{This magnitude is computed from the $G$ and $G_{\rm RP}$ bands through the transformation of \citet{Sartoretti2023}, which restricts the RV time-series sample to the brightest Cepheids.}. The general treatment of the light and RV time series and the processing steps that come before the \sos\ pipeline are outlined by Eyer et al., in prep. and references therein.
In particular, the \sos\ pipeline processed candidate Cepheids (and RR Lyrae stars)\footnote{The treatment of the RR Lyrae stars is discussed in the companion paper Clementini et al., in prep.} identified in the context of the supervised classification of the general variability pipeline, which is discussed in detail in Chornay et al., in prep. To maximise the number of Cepheids known from the literature that are recovered by the supervised classification, we adopted a low probability level of 0.3. 
As for the literature, we based the reference sample mainly on the accurate catalogues of Cepheids of all types, primarily from our \gaia\ DR3 results \citep[\texttt{vari\_cepheid} table][]{Ripepi2023} and complemented by the OGLE survey\footnote{OGLE Collection of Variable Stars; https://ogledb.astrouw.edu.pl/~ogle/OCVS/} \citep[Optical Gravitational Lensing Experiment,][]{Udalski2018}, covering part of the MW disc, the Bulge and the MCs. Further DCEPs were taken from \citet{Piet2021}, \citet{Clement2001} for T2CEPs in Globular Clusters, and \citet{Gavras2023}. 
In total, we collected about 19K literature Cepheids. 

Only sources with at least 12 observational data points in the $G$ band are processed through the analysis pipeline. For the remaining photometric bands ($G_{\rm BP}$ and $G_{\rm RP}$), the Fourier modelling is performed only if the time series contains a minimum of 12 observations in the given band. 
In this context, it is important to note that the pipeline uses a different procedure in the All Sky region compared to the other ones. 
Indeed, in the All Sky sample, where the majority of the targets belong to the MW, we do not know a priori the reddening, which would be an essential ingredient, together with the parallax, to calculate the de-reddened absolute $G$ mag or the ABL quantity \citep[Astrometric Based Luminosity; see][for its definition and use in the pipeline]{Clementini2019,Ripepi2023}. In turn, these quantities would be essential to calculate the PL relation upon which our pipeline is based to identify the Cepheids of the different types. To overcome this lack of information, we are forced to use the Wesenheit magnitude, whose calculation requires the measurement of the average magnitude in the three \gaia\ bands $G$, \gbp\, and \grp. Therefore, in case one of the last two data is missing (i.e. for very faint objects), the target cannot be processed.  
Conversely, for sources located in the LMC, SMC, M31, M33 and NGC\,6822, the analysis proceeds using only the $G$ band, because in these regions our approach does not require individual absorption corrections, as we can assume a uniform average reddening for all stars within these systems. Similarly, for the RV time series, the Fourier model is constructed only if at least 12 phase points are available.

In total, 18.5 M objects passed through the \texttt{Cep\&RRL} \sos\ pipeline, including both candidate Cepheids and RR Lyrae variables. Among these, about 2.3 M obtained the \texttt{fmembershipscore}=1 in the Cepheid trunk of the pipeline \citep[see][for details]{Clementini2016,Clementini2019,Ripepi2023}. This large number is a direct consequence of the too-low probability adopted for the general classifier. 
To reduce this huge quantity of candidates to more manageable numbers, we investigated the classifier probability for the literature described above and verified that 97\% of the known Cepheids had classifier probability between 0.90 and 1.0, with 93\% having probability larger than 0.99. 
Therefore, we started selecting the objects with probability $>0.99$, progressively descending to 0.90. The candidates were further selected by removing the literature objects described above, and the obvious RR Lyrae variables \citep[i.e. objects having \texttt{fmembershipscore=1} in the RR Lyrae stars trunk of the pipeline; see][]{Clementini2016, Clementini2019}, which are by far the most abundant contaminant at periods $<$1 day.  
Additionally, spurious photometric variability in \gaia\ light curves can often be induced by variations in the satellite scan angle across different transits, particularly in unresolved binaries or partially blended sources where the image profile deviates from a standard single-star model. Such spurious signal was investigated in great detail by \citet{Holl2023}. These authors found that a particularly effective way to detect spurious periodicity is to use the $r_\texttt{ipd}$ parameter (see their Eq. 8 for the exact definition), from the different \gaia\ Image Parameter Determination (IPD) parameters used to identify scan-angle-dependent artefacts. To mitigate contamination from these false variables, we investigated the distribution of the $r_\texttt{ipd}$ parameter across the reference sample of known Cepheids described above. Based on this empirical analysis, we set an upper threshold of $-0.7$. This cut effectively filters out spurious variations caused by scanning geometry while preserving high sample completeness for genuine variables.
This procedure left more than 7000 candidates (in addition to literature objects), which were inspected visually to select the bona fide Cepheid candidates. Details about the adopted methods are in the following section.

% --------------------------------------------------
% Figure 2: Best Loops CMD (6 Panels)
% --------------------------------------------------
\begin{figure}[h]
    \centering
    \includegraphics[width=\columnwidth]{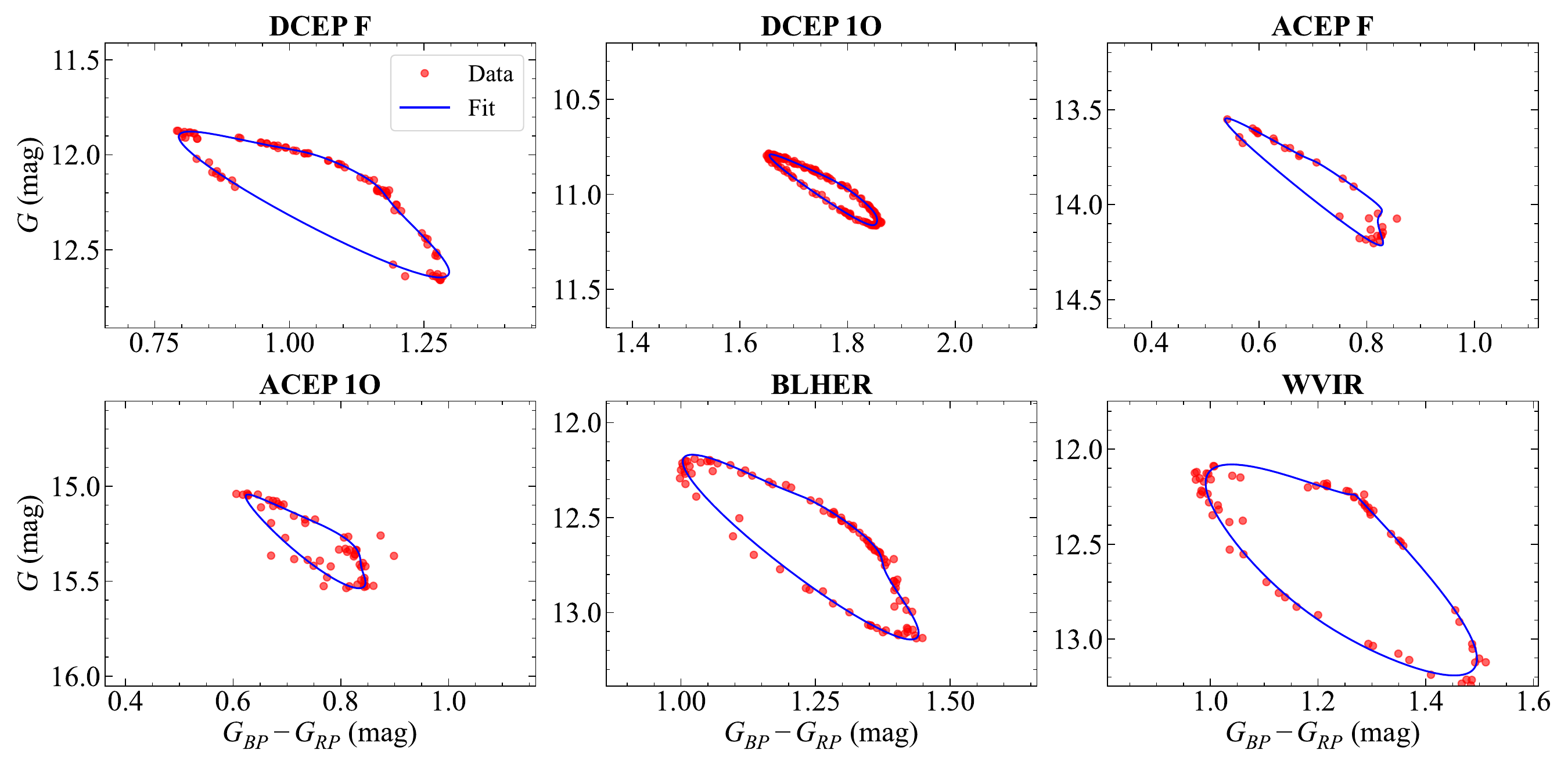}
    \caption{Examples of loops in the $G$ versus ($G_{\rm BP} - G_{\rm RP}$) plane, followed by the labelled variables during their pulsating cycle. Photometric data are shown as red circles, while the smooth, third-order Fourier fits are overlaid as solid blue lines (see text). All panels are plotted with identical magnitude and colour spans.}
    \label{fig:best_loops_cmd}
\end{figure}

% --------------------------------------------------
% Figure 1: Slope vs Area (4 Panels)
% --------------------------------------------------
\begin{figure}[h]
    \centering
    \includegraphics[width=9cm]{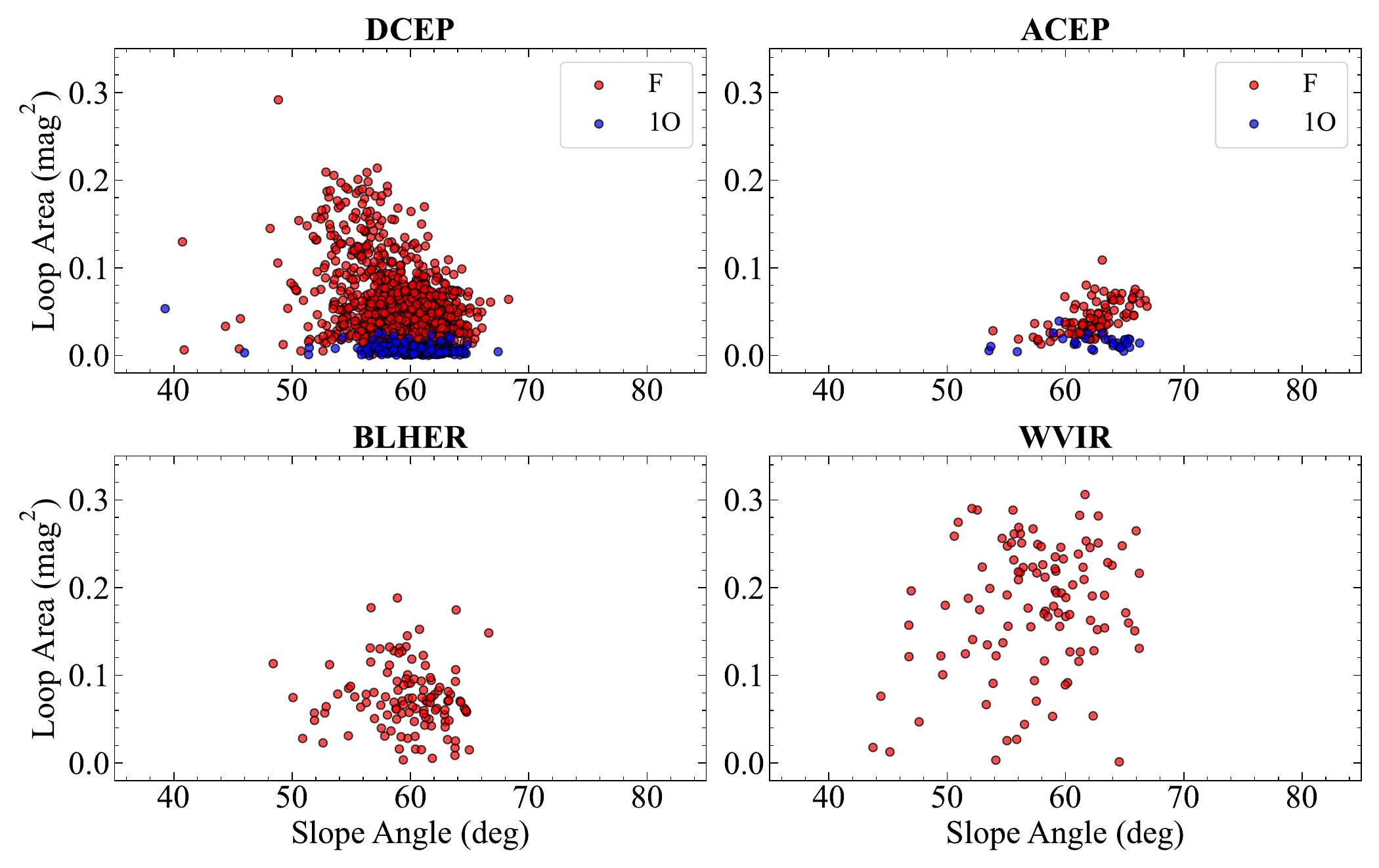}
    \caption{Loop area as a function of the major-axis slope angle for various classes of pulsating stars.}
    \label{fig:slope_vs_area}
\end{figure}

\section{Visual inspection and correction of the \sos\ pipeline classification}
\label{sect:visualInspection}

As outlined in the preceding section, a subset of targets underwent individual scrutiny to confirm their variable classifications. Tailored inspection procedures were implemented for the LMC/SMC, M31/M33, and All Sky (i.e. mainly MW)  sub-samples to account for the distinct characteristics of each dataset. For the MCs, well-established literature catalogues exist from the OGLE survey, and results from \gaia\ DR3 confirmed that the \sos\ pipeline yields highly accurate classifications for Cepheids in these galaxies. Consequently, previously catalogued MC Cepheids were exempt from visual review, upon checking that our periods were consistent within 1\% with the literature values. Therefore, only newly identified candidates were visually evaluated. Similarly, in M31 and M33 we selected the objects whose periods agreed within 1\% with the literature \citep[e.g.][for M31 and M33, respectively]{Kodric2018, Pellerin2011} and validated the new candidates visually. However, due to the low S/N of \gaia\ observations at faint magnitudes, we eventually also checked the literature sample visually, removing from the list a few objects with unreliable light curves. 
In the case of NGC\,6822, we inspected visually all the candidate Cepheids falling in its footprint.

The All Sky sample was more complex, as it is composed of a mix of MW and LG galaxies, and existing literature compilations are prone to contamination from non-Cepheid variables and misclassified sub-types or pulsation modes, as historical classifications often relied on light curve morphology rather than secure distance measurements. For this reason, we visually inspected the complete All Sky candidate list, encompassing both previously catalogued Cepheids and new candidates.

\subsection{Visual inspection of the \gaia\ DR4 light curves}

As in DR3, our visual inspection protocol evaluated several diagnostic properties for each candidate: light curve morphology across all available \gaia\ passbands, placement within period--Fourier parameter spaces ($P-R_{21};\,P-R_{31}; \,P-\phi_{21}; \, P-\phi_{31}$), position in the PL and PW diagrams, and the colour amplitude ratios $AmpG_{\text{BP}}/AmpG_{\text{RP}}$ and $AmpG/AmpG_{\text{RP}}$. For targets with negative parallaxes, the ABL transformation was applied. 
For sources in M31, M33, and NGC\,6822, the evaluation was restricted to $G$-band light curves and PL relation placement; at these faint brightness levels ($G \sim$ 20--21 mag), \gbp\ and \grp\ measurements are frequently missing or severely compromised, rendering PW relations unusable in most cases.

Within the All Sky dataset, distinguishing DCEP\_1O and ACEP\_1O variables from c-type RR Lyrae stars (first overtone) with $P < 0.4$ days and ab-type RR Lyrae stars (fundamental) with $0.85<P<1.0 $ days is extremely difficult, even when light curves are very good, but relative parallax uncertainties exceeded 10\%--20\%. Similarly, separating DCEP\_1O from ACEP\_1O objects near periods of $\sim$0.7--0.8 day proved challenging in a few cases. Disentangling ACEP\_F from RRab Lyrae stars around $P \sim 0.6$ days, as well as from DCEP\_F in the 1.0--1.4 days period window, posed even greater obstacles. These classification ambiguities stem from strong light curve shape similarities, where definitive separation relies on subtle features (such as bumps or humps) that are easily obscured in noisy data. Furthermore, imprecise parallaxes combined with noisy photometry can lead to confusion between WVIR and DCEP\_F variables. In such ambiguous instances, Fourier parameters offer limited diagnostic value, as they are derived directly from the light curve geometry. 
Owing to practical classification challenges, 364 of our targets overlap with the \texttt{vari\_rrlyrae} catalogues (see below).

Eclipsing contact binaries represent a primary source of contamination, as their light curve shapes closely mimic those of DCEP\_1O and, in some cases, WVIR pulsators. To address this issue, all light curves were phase-folded at both the fundamental period identified by the \sos\ pipeline and twice its value ($2P$). This dual-period analysis made it possible to spot slight depth variations between alternating minima characteristic of eclipses. Combining this check with the amplitude ratios $AmpG_{\text{BP}}/AmpG_{\text{RP}}$ and $AmpG/AmpG_{\text{RP}}$ enabled the identification and removal of the vast majority of eclipsing binary contaminants.

To further improve the detection of binaries for DR4, we implemented a further visual aid, consisting of the plot of phase-folded loops in the colour-magnitude diagram (CMD), which provides a powerful and independent diagnostic tool for distinguishing intrinsic pulsating variables from extrinsic variables. Moreover, because the geometric shape of the loop is dictated by the underlying physical mechanisms driving the light variations, different classes of variables occupy distinctly separate regions within the slope-area parameter space (see below).
For genuine radial pulsators, such as DCEPs and T2CEPs, the loop is generated by the complex interplay and phase lag between the expansion of the stellar radius and the changes in effective temperature during the pulsation cycle. This continuous thermodynamic evolution results in a wide, well-defined loop, as shown in Fig.~\ref{fig:best_loops_cmd}. As demonstrated in our analysis, the major axis of these pulsator loops exhibits a characteristic inclination, consistently clustering around a slope angle of $\approx 60^\circ - 65^\circ$ in the $G$ versus ($G_{\rm BP} - G_{\rm RP}$) plane. These loops naturally enclose a substantial area.

In contrast, light variations in eclipsing binary systems are primarily geometric, caused by mutual occultations of the component stars rather than intrinsic thermodynamic changes. Consequently, the observed light variations are largely achromatic. In the CMD plane, this achromaticity restricts the stellar track to a nearly vertical path. When fitted, the slope angles for binary systems are extremely steep, strictly ranging between $80^\circ$ and $90^\circ$. Furthermore, because the systemic colour remains almost entirely constant throughout the orbital phase, the phase-folded data do not open into a wide polygon. This results in a drastically minimised, near-zero loop area.
By systematically leveraging these two quantitative parameters—the loop inclination angle and the enclosed loop area—we can cleanly disentangle true pulsating stars from binary contaminants. 

Beyond the separation of binaries and intrinsic variables, the morphological parameters of the CMD loops may serve as a useful diagnostic for distinguishing between different sub-classes of pulsating stars. Figure~\ref{fig:slope_vs_area} illustrates the distribution of DCEPs, ACEPs, and T2CEPs (BLHERs and WVIRs; RVTAUs were excluded because of the noisy nature of their light curves) in the slope angle versus loop area plane. Only 2082 pulsators with \texttt{lc\_quality\_flag}$>$7 and \texttt{uniformity\_index}$>$0.95 were plotted to preserve statistical significance but avoid confusion due to noisy data.
The differences in loop extension trace the underlying physical amplitudes of the stars' temperature and radius variations. First Overtone pulsators, indicated by the blue points in the DCEP and ACEP panels of Fig.~\ref{fig:slope_vs_area}, are characterised by highly compressed, narrow loops. Because their pulsation amplitudes are inherently smaller than those of Fundamental mode pulsators, their trajectories enclose remarkably little area, frequently approaching zero, while maintaining the characteristic $\approx 65^\circ$ inclination angle. 
Conversely, the DCEP\_Fs and ACEP\_Fs exhibit well-defined, moderately wide elliptical loops that occupy a distinct locus of intermediate areas. 
Notably, the loop area provides a powerful mechanism for disentangling BLHER and especially WVIR from DCEPs. As seen in the phase-folded CMDs (Fig.~\ref{fig:best_loops_cmd}) and quantitatively confirmed in Fig.~\ref{fig:slope_vs_area}, T2CEPs trace significantly more extended trajectories. The WVIR stars, in particular, exhibit large loop areas that can be considerably larger than those of DCEPs. This extended morphology reflects the more extreme temperature excursions and lower envelope masses characteristic of older, lower-metallicity stellar populations.

\subsection{Multi-mode Cepheids}\label{multi}

During visual inspection, several sources tagged as DCEP\_1O by the \sos\ pipeline exhibited greater dispersion than expected for their magnitudes, suggesting potential unmodelled multi-mode pulsation. Indeed, many of these targets may be missed by the automated \sos\ processing due to strict limits on epoch counts and light curve scatter,  which were implemented to minimise spurious detections at the expense of completeness for multi-frequency systems \citep[see][]{Ripepi2023}.

All DCEPs identified as candidate multi-mode variables during visual inspection underwent dedicated frequency analysis using software external to the \sos\ pipeline, which uses a custom Graphical User Interface (GUI) developed in Python. In strict similarity with the \sos\ pipeline, this interactive tool models the primary light curve using a non-linear Fourier series and subsequently evaluates the residuals, utilising a Lomb-Scargle periodogram to search for secondary periodicities. If a secondary frequency is identified, the software performs a simultaneous fitting of both periods. The statistical significance of the secondary mode is rigorously assessed using an F-test (requiring $p < 0.01$) alongside the Akaike Information Criterion (requiring $\Delta \text{AIC} > 10$). Finally, the uncertainties on the derived periods are estimated through a bootstrap resampling procedure consisting of 200 iterations.

This procedure allowed us to identify 451 additional multi-mode DCEPs, which added to those already detected by the \sos\ pipeline, bringing the total to 1095 objects. The characteristics of the new objects, together with those from the \sos\ (to have all the multi-mode DCEPs data in a unique table), are listed in Table~\ref{tab:multimode}. 
The properties of these objects are discussed in Sect.~\ref{sec:multimodeProperties}.

\begin{table*}
\caption{Properties of the multi-mode Cepheids.}
\label{tab:multimode}
\footnotesize\setlength\tabcolsep{3pt}
\centering\begin{tabular}{c c c c c c c c c c c}
\hline\hline
source\_id & RA & Dec & $P_L$ & $\sigma_{P_L}$ & $P_S$ & $\sigma_{P_S}$ & $P_S/P_L$ & Class & Source & Region \\
& (deg) & (deg) & (days) & (days) & (days) & (days) & & & & \\
\hline
429873900755069440 & 1.77320 & 61.95963 & $2.09734$ & $8\times 10^{-5}$ & $1.49986$ & $3\times 10^{-5}$ & 0.7151 & DCEP\_F1O & SOS & All Sky \\
4688577413475226240 & 3.13027 & $-$73.90410 & $1.013601$ & $5\times 10^{-6}$ & $0.8139$ & $2\times 10^{-5}$ & 0.8030 & DCEP\_1O2O & SOS & SMC \\
4688304352339341312 & 3.19200 & $-$74.51202 & $0.763046$ & $5\times 10^{-6}$ & $0.6148$ & $2\times 10^{-5}$ & 0.8057 & DCEP\_1O2O & SOS & SMC \\
429751442647568640 & 3.51417 & 61.85744 & $0.2402253$ & $5\times 10^{-7}$ & $0.1599294$ & $5\times 10^{-7}$ & 0.6657 & DCEP\_1O3O & NEW & All Sky \\
4688579165821858560 & 3.53306 & $-$73.79930 & $1.69238$ & $7\times 10^{-5}$ & $1.2339$ & $3\times 10^{-5}$ & 0.7291 & DCEP\_F1O & SOS & SMC \\
\hline
\end{tabular}
\tablefoot{Columns include the unique \texttt{source\_id}, equatorial coordinates (RA, Dec), the long and short pulsation periods ($P_L$,$P_S$) with their respective uncertainties ($\sigma_{P_L}$,$\sigma_{P_S}$), and their ratio. \texttt{Class} denotes the DCEP multi-mode state: F, 1O, 2O, and 3O stand for fundamental, first, second, and third overtones, respectively (e.g. 1O2O means pulsating simultaneously in the first and second overtones). \texttt{Source} marks the origin of the classification (SOS = pipeline, NEW = this work). \texttt{Region} defines the spatial location. Only the first five lines are shown to guide the reader as regards the table content. The entire version of the table will be published at CDS (Centre de Données astronomiques de Strasbourg, https://cds.u-strasbg.fr/).}
\end{table*}

\subsection{Final classification}

The combined sequence of automated \sos\ processing, visual inspection, and frequency re-analysis yielded an initial catalogue of 19\,339 Cepheids across all sub-types published in the \gaia\ DR4 {\tt vari\_cepheid} table. 
The extremely reduced time available for the validation of this catalogue has made it necessary to subsequently revise the sample and refine the classification in type and modes. The automated \sos\ classification is not perfect \citep[see][]{Ripepi2023}, so we publish here a revised classification introducing a column with flags "OK" and "UNCERTAIN" indicating objects for which we are or are not fully confident about the classification. Specifically, the vast majority of UNCERTAIN objects are certainly pulsating stars, but their specific classification is difficult to ascertain.  
Additionally, our in-depth analysis revealed that 30 objects were non-Cepheid variables, comprising 16 Binaries, 10 RR Lyrae variables and 4 objects with too noisy light curves to allow any classification and that have the classification flag "REJECTED". Therefore, the final total number of verified \gaia\ DR4 Cepheids is 19\,309. 
The updated classifications are presented in Table~\ref{tab:reclassification}.
Overall, the initial \sos\ classification was revised for 1523 stars (1281 and 242 with Classification Flag OK and UNCERTAIN, respectively), representing roughly 8\% of the full sample. In Table~\ref{tab:reclassification}, they are identified in the column "Note" as NEW\_CLASS. For an additional 1019 objects (919 OK and 100 UNCERTAIN, respectively), we changed the mode of pulsation (NEW\_MODE in the Table), while for 69 T2CEPs (68 OK and 1 UNCERTAIN) we changed the type (NEW\_TYPE).

 Accounting for all reclassifications, Table~\ref{tab:classificationSummary} summarises the sample size and spatial distribution of the Cepheid variables processed by the \sos\ pipeline. The vast majority of the sample falls into the highest quality tier (Classification flag = OK), comprising 18\,455 confirmed Cepheids, whereas 854 candidates are flagged as UNCERTAIN. As expected from their active star formation histories, the MCs host massive, robust populations of DCEPs. In contrast, ACEPs and T2CEPs are predominantly found within the Galactic field (All Sky footprint). Furthermore, the UNCERTAIN classifications are heavily concentrated within the All Sky footprint (754 out of 854 objects). This higher rate of uncertainty in the Galactic field is mainly due to the poor parallax precision affecting a sizeable part of the All Sky sample. This impacts the location of the stars in the PW plane, which is our main driver for the classification. 
In addition, more than 30\% of the uncertain objects have periods between 0.6 and 1 day, the interval where confusion between different Cepheid types and RR Lyrae variables is highest. Indeed, we have 364 with double membership, i.e. that are both part of the \texttt{vari\_cepheid} and  \texttt{vari\_rrlyrae} catalogue. The complete list is reported in Table~\ref{tab:doubleMembership}.

\begin{table*}
\footnotesize
\setlength\tabcolsep{3pt}
\caption{Corrected classification for the Cepheids in the \texttt{vari\_cepheid} table in DR4.}
\label{tab:reclassification}
\centering
\begin{tabular}{rllllll}
\hline
  \multicolumn{1}{c}{source\_id} &
  \multicolumn{1}{c}{RA (deg)} &
  \multicolumn{1}{c}{Dec (deg)} &
  \multicolumn{1}{c}{Class} &
  \multicolumn{1}{c}{Classification flag} &
  \multicolumn{1}{c}{Note} &
  \multicolumn{1}{c}{Region} \\
\hline
  429385923752386944 & 0.24679 & 60.95900 & DCEP\_F & OK &  & All Sky\\
  429945884408637696 & 0.44145 & 62.42426 & DCEP\_F & OK &  & All Sky\\
  422769436430210816 & 0.46875 & 58.70913 & WVIR & UNCERTAIN & NEW\_CLASS & All Sky\\
  432188922485600384 & 0.49345 & 65.24589 & DCEP\_F & OK &  & All Sky\\
  430052537038350976 & 0.60588 & 62.84717 & DCEP\_F & OK &  & All Sky\\
\hline\end{tabular}
\tablefoot{The meaning of the columns is the following: \texttt{source\_id} is the \gaia\ DR4 source identification; RA and Dec are the equatorial coordinates at J2017.5; Class is the final classification, corrected if needed. DCEP\_F, DCEP\_1O, DCEP\_2O indicate fundamental, first, and second overtone DCEPs, respectively. Multi-mode DCEPs are identified with the pulsation modes (see Table~\ref{tab:multimode} for a detailed list); ACEP\_F and ACEP\_1O represent fundamental and first overtone ACEPs; BLHER, WVIR, and RVTAU are, as usual, the three types of T2CEPs; BINARY, RRL, and NONE display binary, RR Lyrae, and unclassified stars, respectively. Classification flag is 'OK' or 'UNCERTAIN' for confirmed or uncertain classifications, while 'Reject' is only for the four unclassified objects ('NONE' class). 'Note' is a string that is only written when a star is reclassified with respect to the standard \sos\ pipeline classification: NEW\_CLASS, NEW\_MODE, and NEW\_TYPE indicate changes in the class (e.g. from DCEP to ACEP or T2CEP), in the mode of pulsation (e.g. from DCEP\_F to DCEP\_1O), and in the type among the T2CEPs (e.g. from WVIR to RVTAU). 'Region' reports the region in the sky defined in Table~\ref{tab:subregions}.
Only the first five lines are shown
to guide the reader as regards the table content. The entire version of the
table will be published at CDS (Centre de Données astronomiques de
Strasbourg, https://cds.u-strasbg.fr/).}
\end{table*}

Cross-matching our catalogue with literature sources (discussed further in Sect.~\ref{sec:ogle_comparison}) and the SIMBAD database\footnote{http://simbad.u-strasbg.fr/simbad/} \citep[][]{Wenger2000} using an optimised tolerance of 2.5 arcsec allowed us to classify the sample into previously catalogued Cepheids, known variables previously misclassified as non-Cepheids, and newly discovered objects. Across the entire dataset, after excluding 30 non-Cepheid contaminants (27 in SIMBAD, 3 in non-SIMBAD), 123 sources catalogued in SIMBAD under non-specific variable tags are reclassified as Cepheids (89 with high confidence and 34 flagged as UNCERTAIN), while 979 objects have a different variability type in SIMBAD (640 with high confidence and 339 flagged as UNCERTAIN). On the other hand, a total of $1174$ sources lack any SIMBAD counterpart ($845$ high-confidence and  $329$ flagged as UNCERTAIN). A breakdown of these numbers across the six different regions used in this paper is shown in Table~\ref{tab:comparisonWithSimbad}.

\begin{table}
\caption{Different Cepheid types in $Gaia$ DR4.}
\label{tab:classificationSummary}
\centering
\footnotesize\setlength\tabcolsep{3pt}
\begin{tabular}{l r r r r r r}
\hline\hline
\noalign{\smallskip}
Type & All Sky & LMC & SMC & M31 & M33 & NGC\,6822 \\
\hline
\hline
\noalign{\smallskip}
\multicolumn{7}{c}{Classification flag = OK} \\
\noalign{\smallskip}
\hline
\noalign{\smallskip}
DCEP F          & 2450 & 2465 & 2714 & 597 & 329 & 44 \\
DCEP 1O         & 1356 & 1729 & 1617 & 35 & 8 & 2 \\
DCEP 2O         & 0 & 41 & 96 & 0 & 0 & 0 \\
DCEP MULTI      & 458 & 376 & 260 & 0 & 0 & 0 \\
\hline
\noalign{\smallskip}
DCEP Total      & 4264 & 4611 & 4687 & 632 & 337 & 46 \\
\hline
\noalign{\smallskip}
ACEP F          & 474 & 78 & 48 & 0 & 0 & 0 \\
ACEP 1O         & 360 & 33 & 23 & 0 & 0 & 0 \\
\hline
\noalign{\smallskip}
ACEP Total      & 834 & 111 & 71 & 0 & 0 & 0 \\
\hline
\noalign{\smallskip}
T2CEP BLHER     & 913 & 63 & 17 & 0 & 0 & 0 \\
T2CEP WVIR      & 1150 & 129 & 20 & 0 & 0 & 0 \\
T2CEP RVTAU     & 506 & 42 & 10 & 11 & 0 & 1 \\
\hline
\noalign{\smallskip}
T2CEP Total     & 2569 & 234 & 47 & 11 & 0 & 1 \\
\hline
\hline
\noalign{\smallskip}
Cepheid Total   & 7667 & 4956 & 4805 & 643 & 337 & 47 \\
\hline
\hline
\noalign{\smallskip}
OTHER           & 26 & 0 & 0 & 0 & 0 & 0 \\
\hline
\hline
\noalign{\smallskip}
\multicolumn{7}{c}{Classification flag = UNCERTAIN} \\
\noalign{\smallskip}
\hline
\noalign{\smallskip}
DCEP F          & 104 & 0 & 0 & 18 & 10 & 6 \\
DCEP 1O         & 112 & 0 & 0 & 23 & 15 & 5 \\
DCEP 2O         & 0 & 1 & 5 & 0 & 0 & 0 \\
DCEP MULTI      & 1 & 0 & 0 & 0 & 0 & 0 \\
\hline
\noalign{\smallskip}
DCEP Total      & 217 & 1 & 5 & 41 & 25 & 11 \\
\hline
\noalign{\smallskip}
ACEP F          & 40 & 1 & 0 & 0 & 0 & 0 \\
ACEP 1O         & 254 & 0 & 1 & 0 & 0 & 0 \\
\hline
\noalign{\smallskip}
ACEP Total      & 294 & 1 & 1 & 0 & 0 & 0 \\
\hline
\noalign{\smallskip}
T2CEP BLHER     & 70 & 2 & 0 & 0 & 0 & 0 \\
T2CEP WVIR      & 136 & 2 & 3 & 0 & 0 & 1 \\
T2CEP RVTAU     & 37 & 3 & 3 & 1 & 0 & 0 \\
\hline
\noalign{\smallskip}
T2CEP Total     & 243 & 7 & 6 & 1 & 0 & 1 \\
\hline
\hline
\noalign{\smallskip}
Cepheid Total   & 754 & 9 & 12 & 42 & 25 & 12 \\
\hline
\hline
\noalign{\smallskip}
OTHER           & 0 & 0 & 0 & 0 & 0 & 0 \\
\hline
\noalign{\smallskip}
\end{tabular}
\tablefoot{The table is vertically divided into two sections based on the quality flags 'OK' and `UNCERTAIN'. The number of objects is provided for each of the five spatial footprints, as well as the rest of the sky. The OTHER row contains other variability types encountered in the sample, including binaries and RR Lyrae stars.}
\end{table}

\begin{table*}
\caption{The 364 stars with double membership as Cepheids and RR Lyrae variables.}
\label{tab:doubleMembership}
\centering
\footnotesize\setlength\tabcolsep{3pt}
\begin{tabular}{rllllllll}
\hline
  \multicolumn{1}{c}{source\_id} &
  \multicolumn{1}{c}{RA (deg)} &
  \multicolumn{1}{c}{Dec (deg)} &
  \multicolumn{1}{c}{Cepheid Class} &
  \multicolumn{1}{c}{Classification flag} &
  \multicolumn{1}{c}{Note} &
  \multicolumn{1}{c}{Region} &
  \multicolumn{1}{c}{RR Lyrae stars Class} &
  \multicolumn{1}{c}{Blazhko Flag} \\
\hline
  384178781610162432 & 2.07267 & 41.88309 & ACEP\_1O & OK &  & All Sky & RRab & false\\
  2308982699026678784 & 3.87269 & $-$35.75562 & RRL & OK & NEW\_CLASS & All Sky & RRab & false\\
  4630095936181607808 & 6.44312 & $-$82.35349 & DCEP\_1O2O & OK & NEW\_CLASS & All Sky & RRab & false\\
  4902146616477141120 & 8.65113 & $-$60.84073 & ACEP\_1O & OK & NEW\_MODE & All Sky & RRab & false\\
  4703692983937248384 & 10.22358 & $-$67.60388 & ACEP\_1O & OK &  & All Sky & RRab & false\\
\hline
\end{tabular}
\tablefoot{The first seven columns are the same as in Table~\ref{tab:reclassification}; RR Lyrae star class can be RRab, RRc, and RRd for fundamental, first overtone, and double-mode pulsators, respectively. The Blazhko flag (Boolean) 'True' means that the RR Lyrae star trunk of the \sos\ pipeline detected the Blazhko effect in the specific object. Only the first five lines are shown to guide the reader as regards the table content. The entire version of the table will be published at CDS (Centre de Données astronomiques de Strasbourg, https://cds.u-strasbg.fr/).}

\end{table*}

\begin{table}[h]
\centering
\caption{Comparison of the present dataset of Cepheids with the SIMBAD database.}
\label{tab:comparisonWithSimbad}
\renewcommand{\arraystretch}{1.2}
\footnotesize\setlength\tabcolsep{2pt}
\begin{tabular}{lrrrrrrr}
\toprule
Classification & All Sky & LMC & SMC & M31 & M33 & NGC\,6822 & Total \\
\midrule
\multicolumn{8}{c}{SIMBAD Cross-Matched Sample ($r \le 2.5''$)} \\
\midrule
\texttt{CEP}           & 6277 & 4918 & 4787 & 579 & 283 & 37 & 16\,881 \\
\texttt{CEP\_U}         &   123 &     2 &     6 &   6 &  12 &  3 &     152 \\
\texttt{CEP\_NEW}       &    72 &     1 &     3 &   4 &   4 &  5 &      89 \\
\texttt{CEP\_NEW\_U}     &    24 &     0 &     0 &   6 &   1 &  3 &      34 \\
\texttt{OTHER\_TYPES}   &   606 &    13 &     6 &   8 &   5 &  2 &     640 \\
\texttt{OTHER\_TYPES\_U} &   326 &     4 &     1 &   4 &   3 &  1 &     339 \\
\midrule
\multicolumn{8}{c}{New Cepheids not in SIMBAD} \\
\midrule
\texttt{CEP\_NEW}       &   712 &    24 &     9 &  52 &  45 &  3 &     845 \\
\texttt{CEP\_NEW\_U}     &   281 &     3 &     5 &  26 &   9 &  5 &     329 \\
\bottomrule
\end{tabular}
\tablefoot{Classification categories in the first column are defined as follows: 
\texttt{CEP}: SIMBAD sources catalogued as classical or T2CEPs Cepheids (\texttt{cC*}, \texttt{Ce*}, \texttt{WV*}, \texttt{RV*}) in primary (\texttt{otype}) or secondary (\texttt{other\_types}) types with a secure pipeline classification flag (\texttt{OK});
\texttt{CEP\_U}: Same SIMBAD Cepheid types as \texttt{CEP}, but with an \texttt{UNCERTAIN} Classification Flag;
\texttt{CEP\_NEW}: SIMBAD sources previously catalogued under non-specific variable tags (\texttt{*}, \texttt{V*}, \texttt{Pu*}, \texttt{Cl*}) newly identified as Cepheids (\texttt{OK} flag);
\texttt{CEP\_NEW\_U}: Same generic SIMBAD variable types as \texttt{CEP\_NEW}, but with an \texttt{UNCERTAIN} flag;
\texttt{OTHER\_TYPES}: SIMBAD sources catalogued under non-Cepheid variable types (e.g. RR Lyrae star, Eclipsing Binaries) here classified as Cepheids (\texttt{OK} flag);
\texttt{OTHER\_TYPES\_U}: Same non-Cepheid SIMBAD types as \texttt{OTHER\_TYPES}, with an \texttt{UNCERTAIN} flag.
The 'New Cepheids not in SIMBAD' section lists completely new discoveries that lack any SIMBAD match within $2.5''$, divided into secure (\texttt{CEP\_NEW}) and uncertain (\texttt{CEP\_NEW\_U}) classifications.}
\end{table}

\section{Properties of the Cepheids in the \gaia\ DR4}
\label{sect:properties}

A summary of the parameters provided by the \sos\ pipeline that form the entries of the {\tt vari\_cepheid} table is displayed in Table~\ref{tab:vari-cep}. 
Additional information can be found in the \gaia\ documentation \citep{2026gdr4.reptE..15A}.
In the following, we describe the main properties of the Cepheids in \gaia\ DR4. 
Examples of light and RV curves for Cepheids of different pulsation modes are shown in Fig.~\ref{fig:lightCurves}. 

\subsection{Number of epochs}

In DR3, we were severely limited by the poor number of epochs in certain regions of the sky, such as the Galactic Bulge, M31 and M33, caused by the non-uniform \gaia\ scanning law. This problem is greatly mitigated in DR4 thanks to the almost doubled time span of the observations. Figure~\ref{fig:nEpochs} displays histograms with the number of epochs in $G$ band for each subsample (the number of epochs in \gbp\ and \grp\ provides similar distributions). The average number of epochs for the entire sample is 84 ($\sigma \sim$ 24). This number is largely influenced by the MW, LMC and SMC samples with averages of about 87, 85 and 84, respectively. The more distant galaxies continue to have fewer epochs on average: 50, 57, and 41 for M31, M33 and NGC\,6822, respectively. However, compared to DR3, also in these regions we are now able to determine accurate periods and light curves, at least in the $G$ band.

Concerning the RVs, the average number of useful epochs for the Cepheids is $\sim 28$ (with $\sigma \sim $14). There are about 3448, 316 and 114 Cepheids with RV time series in the MW, LMC and SMC, respectively. These numbers are much larger than in DR3, especially in the MCs. 

\subsection{Spatial distribution}

The location on the sky of diverse types of Cepheids in the All Sky sample is shown in Fig.~\ref{fig:aitoffMapMW}. The spatial distributions on the sky of the different Cepheid types is strictly connected to their progenitor stellar populations: DCEPs are concentrated in the Galactic disc, as expected for a young population. This obviously holds for the Galactic DCEPs. Indeed, in the map, high Galactic latitude objects are visible that belong to external galaxies, as we detail in the following (see Sect.~\ref{sec:CepheidsInExternalSystems}).
ACEPs, which are intermediate-age or old objects, are preferentially located in the Galactic halo. The present sample includes several tens of ACEPs belonging to dwarf spheroidal galaxies (dSph) in the LG. 
T2CEPs are present in almost all Galactic components, namely disc, thick disc, halo, and bulge, where they are more concentrated.    
The spatial distributions of the LMC and SMC Cepheids are shown in Fig.~\ref{fig:aitoffMapMCs}. Also in these galaxies, the DCEPs trace the young populations inhabiting the LMC bar and the spiral arms \citep[see e.g.][and references therein]{Ripepi2022b} as well as the body and the wing of the SMC \citep[see e.g.][and references therein]{Ripepi2017}. The spatial distributions of ACEPs and T2CEPs are sparser and connected with the spheroids describing the intermediate-old populations in both galaxies \citep[see e.g.][]{GaiaLuri2021}. Noticeably, the ACEPs appear to be present at large distances from the MCs' centres. 

Figure~\ref{fig:aitoffMapM31M33} shows the 
spatial distribution of the Cepheids in M31, M33 and NGC\,6822. In this case, we mostly find DCEPs, except for 12 RVTAU (11 OK plus one UNCERTAIN) in M31 and one RVTAU (OK) plus one WVIR (UNCERTAIN) in NGC\,6822. The spatial distribution of the M31 DCEPs closely follows the galaxy's spiral arms, where young stars are expected, while the DCEP distribution in M33 is less ordered because of the different morphology of the galaxy and the different viewing angle from the Sun. Nevertheless, it is possible to clearly see the distribution of DCEPs along the most external western spiral arms. 
In NGC\,6822, the DCEPs are concentrated in the southern part of the galaxy. 

As will be shown in Sect~\ref{sec:CepheidsInExternalSystems}, a number of DCEPs have been found in seven distant galaxies up to about 3.8 Mpc away. Their position inside these objects is shown in Fig.~\ref{fig:map_7_gal}.

\subsection{Period-amplitude relations}
\label{sec:period_amplitude}

The relation between the pulsation period and the photometric amplitude is a fundamental diagnostic tool for pulsating variable stars. It not only aids in classifying different variable types and pulsation modes but also provides insights into the physical structure and atmospheric dynamics of the stars. In this section we present the period-amplitude (PA) relations in the \textit{Gaia} $G$-band for our high-quality sample (uncertain objects are excluded). For the MW sample, we applied a spatial cut of $|b| \le 20^\circ$ to focus on the Galactic disc and exclude external galaxies.

\begin{figure}[htpb]
    \centering
    \includegraphics[width=9cm]{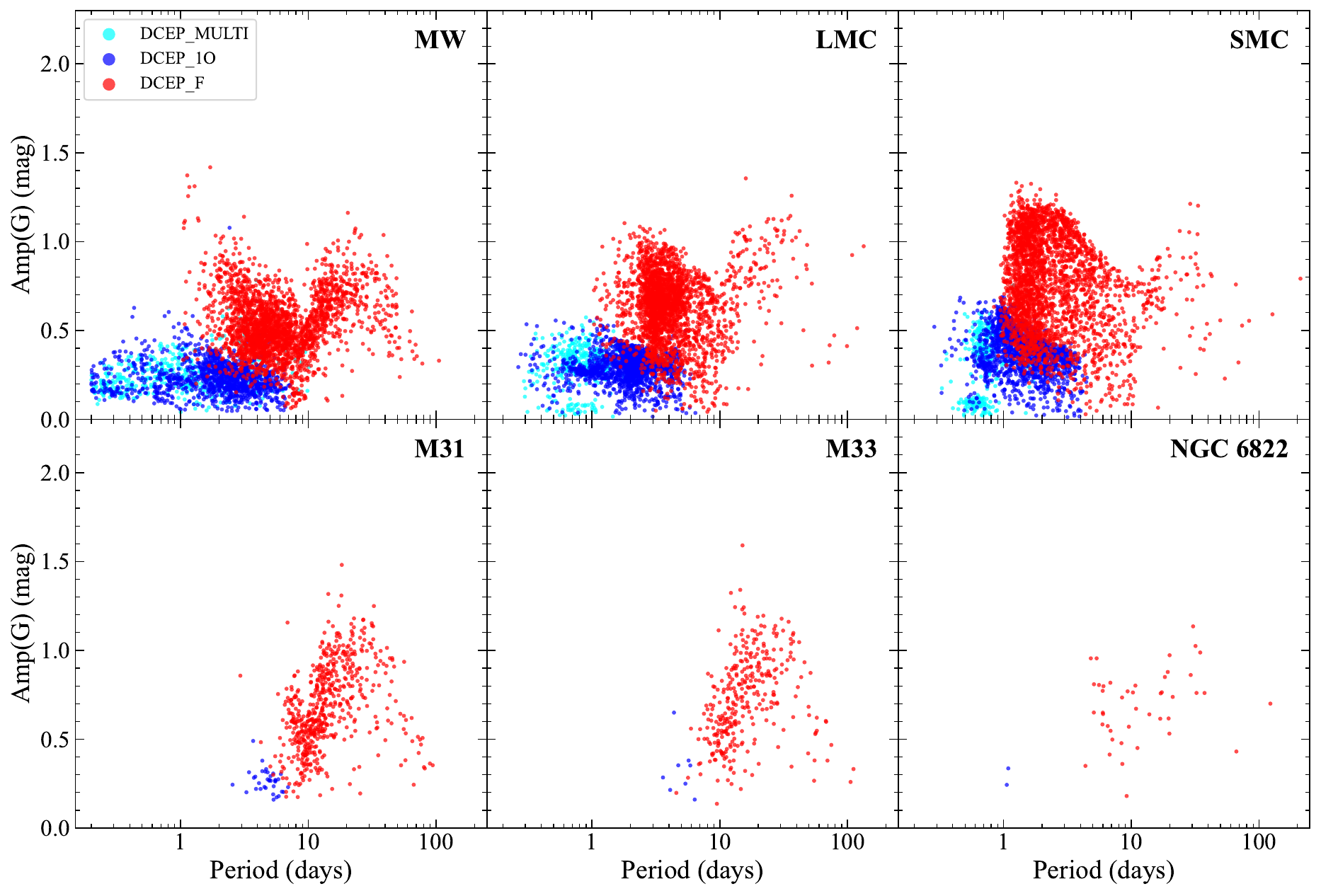}
    \caption{PA relation in the \textit{Gaia} $G$ band for DCEPs across six LG galaxies. The sample is colour-coded by pulsation mode: DCEP\_F in red, DCEP\_1O in blue, and multi-mode DCEP\_MULTI in cyan. We plotted all the multi-mode collectively to avoid confusion. The MW sample is restricted to $|b| \le 20^\circ$. }
    \label{fig:pa_dcep}
\end{figure}

Figure~\ref{fig:pa_dcep} displays the PA relation for DCEPs across six galaxies: MW, LMC, SMC, M31, M33 and NGC\,6822. The diagram reveals a clear separation between the DCEP\_F and DCEP\_1O  pulsators, with the latter systematically restricted to shorter periods and lower amplitudes. Mixed-mode DCEPs are collectively plotted as DCEP\_MULTI for clarity. They generally overlap with the overtone and short-period fundamental pulsators, as expected. In the heavily populated MW, LMC, and SMC panels, the classic Hertzsprung progression is distinctly visible as a sharp dip in the fundamental mode amplitudes near $P \approx 10$ days. Conversely, the panels for the more distant galaxies (M31, M33, NGC\,6822) are strongly dominated by longer-period ($P > 10$ days) and higher-amplitude Cepheids. This truncation at shorter periods is a direct consequence of the \textit{Gaia} magnitude limit, which prevents the detection of the intrinsically fainter, short-period DCEPs at such vast distances.

\begin{figure}[htpb]
    \centering
    \includegraphics[width=\columnwidth]{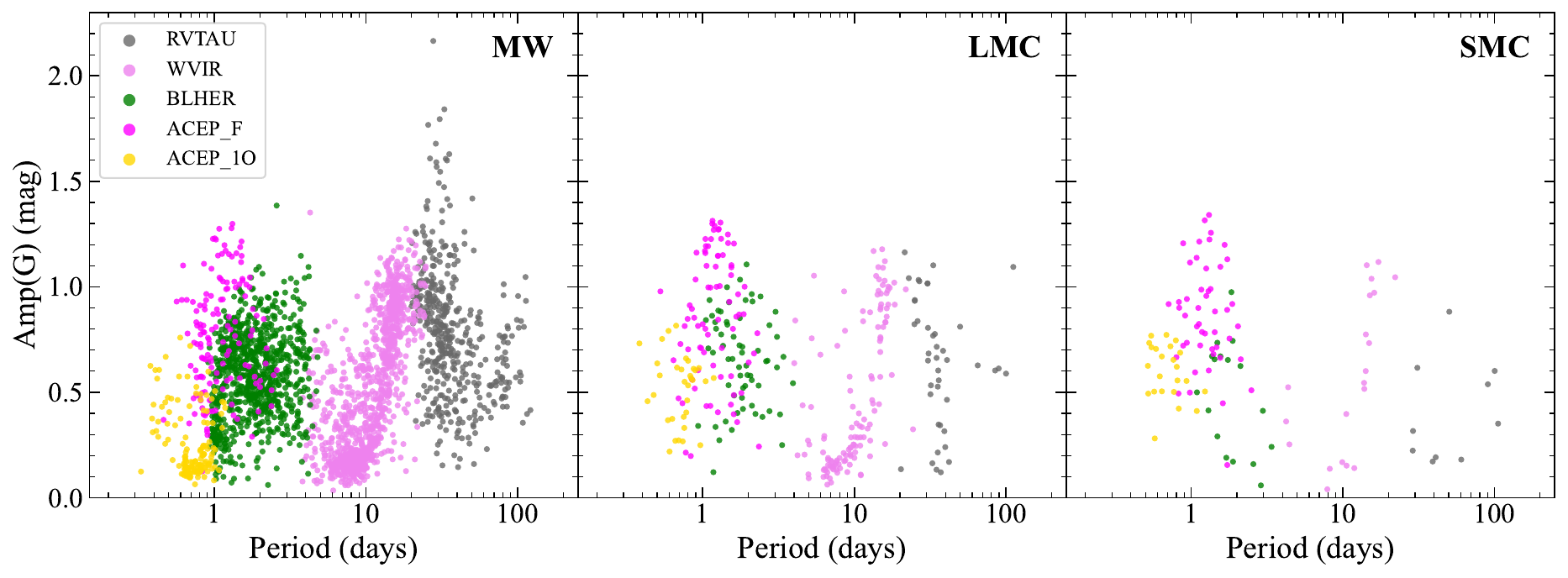}
    \caption{PA relation in the \textit{Gaia} $G$ band for T2CEPs and ACEPs in the MW ($|b| \le 20^\circ$), LMC, and SMC. The T2CEPs are coloured as follows: BLHER in green, WVIR in violet, and RVTAU in dark grey. ACEP\_F are in magenta and ACEP\_1O in gold. 
    }
    \label{fig:pa_t2cep_acep}
\end{figure}

In Fig.~\ref{fig:pa_t2cep_acep}, we investigate the PA relations for T2CEPs and ACEPs. Due to their lower intrinsic luminosities, these objects are primarily observed in the closer MW, LMC, and SMC systems. While ACEPs overlap in period with the BLHER stars, they frequently exhibit higher maximum amplitudes at a given period, reflecting their distinct mass and metallicity properties. The rich populations of these older pulsators in the MCs contrast with the heavily disc-dominated MW sample, highlighting the different star formation histories of these environments.

\subsection{Peak-to-peak amplitude ratios}
\label{sec:amplitude_ratios}

\subsubsection{Photometric peak-to-peak amplitude ratios}
\label{sec:photometric_ratios}

The ratios of photometric amplitudes across different filters provide useful constraints for separating pulsating stars with sinusoidal light curves, such as DCEP\_1O, from contact binaries, the most important contaminants. In addition, since amplitude ratios differ among Cepheid types \citep[see][]{Ripepi2023}, they can also aid classification. To investigate these relationships, we computed the $AmpG_{\rm BP}/AmpG_{\rm RP}$, $AmpG/AmpG_{\rm RP}$, and $AmpG/AmpG_{\rm BP}$ amplitude ratios for all sources possessing high-quality \textit{Gaia} light curves (\texttt{lc\_quality\_flag > 5} across all three bands). 

\begin{figure}[htpb]
    \centering
    \includegraphics[width=\columnwidth]{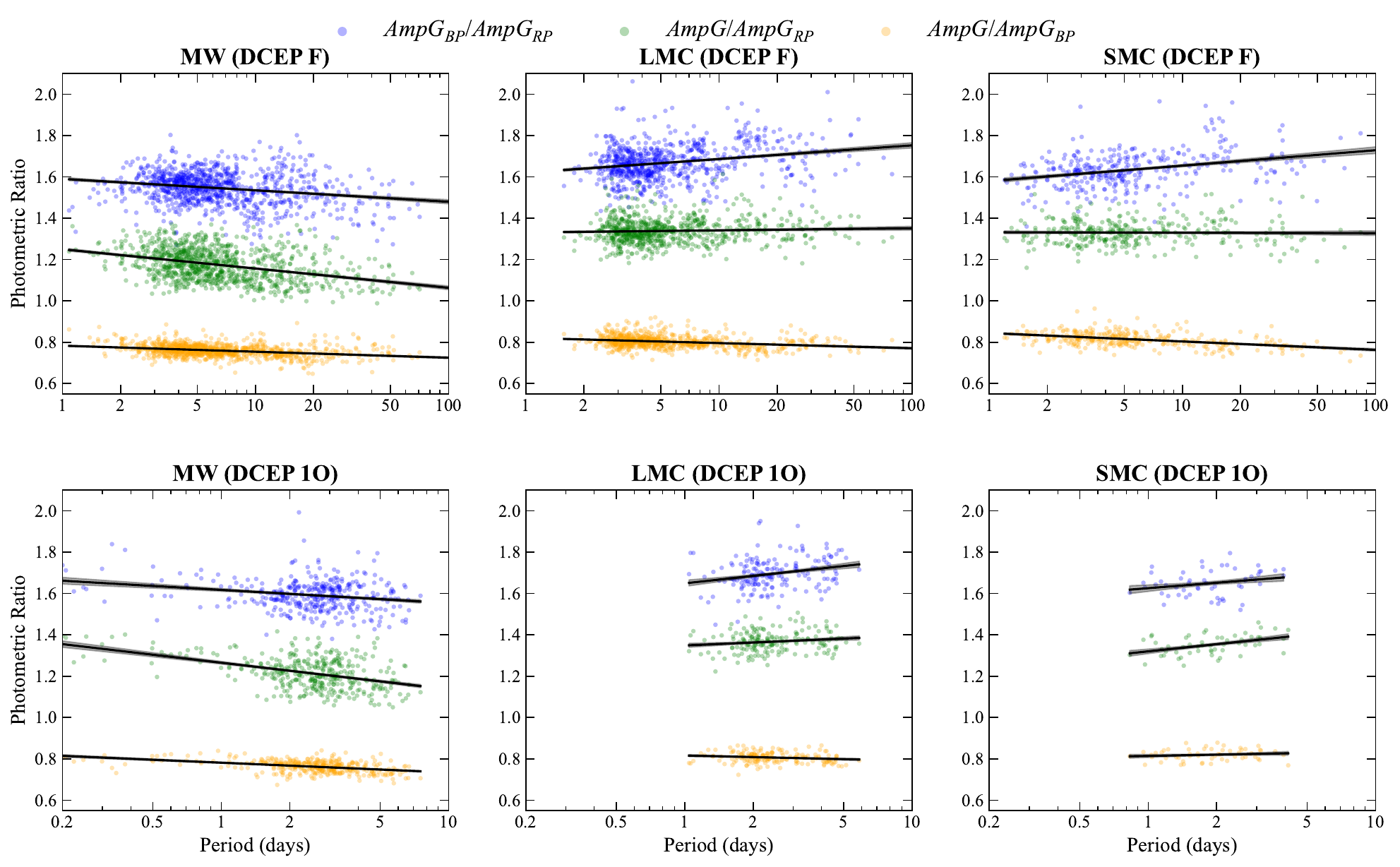}
    \caption{Photometric amplitude ratios as a function of period for fundamental (\textit{top row}) and first-overtone (\textit{bottom row}) DCEPs across the MW, LMC, and SMC. The solid black lines represent the OLS linear regressions, with grey shading indicating the $1\sigma$ confidence intervals of the fit. 
    $AmpG_{\rm BP}/AmpG_{\rm RP}$, $AmpG/AmpG_{\rm RP}$, and $AmpG/AmpG_{\rm BP}$ are shown with blue, green, and orange colours, respectively. }
    \label{fig:photometric_ratios_compact}
\end{figure}

Figure~\ref{fig:photometric_ratios_compact} shows that these ratios have a significant dependence on the period. To model such a dependence, we applied an Ordinary Least Squares (OLS) linear regression of the form $\text{Ratio} = a \log_{10}(P) + b$. This analysis was performed using the \texttt{scipy.stats.linregress} function in Python. To ensure the regressions were not skewed by extreme values or instrumental artefacts, we applied a mild percentile cut, removing the top and bottom $0.5\%$ of outliers within each subgroup before fitting.
The complete fit parameters—including the slope ($a$), intercept ($b$), and the residual standard error ($\sigma_{res}$) indicating the intrinsic dispersion around the fit—are compiled in Table~\ref{tab:amp_fits}.

Figure~\ref{fig:photometric_ratios_compact} also reveals that DCEP\_Fs and DCEP\_1Os show a significant environmental dependence. In the MW, the $AmpG_{\rm BP}/AmpG_{\rm RP}$ ratio displays a highly significant negative trend with increasing period. Conversely, the LMC and SMC populations exhibit pronounced positive trends. Similarly, though slightly less pronounced, metallicity-dependent differences are apparent in the $AmpG/AmpG_{\rm RP}$ and $AmpG/AmpG_{\rm BP}$ ratios. Such inversions strongly suggest that the temperature scaling and the atmospheric response to the underlying structural pulsation are heavily modulated by the host galaxy's metallicity. 

An additional important effect to take into account is the interstellar extinction, which is usually neglected when dealing with peak-to-peak amplitudes. However, across a pulsation cycle, a Cepheid experiences significant effective temperature variations ($\Delta T_{\text{eff}} \sim 1000$K or more), driving a substantial intrinsic colour variation of $\Delta(G_{\text{BP}} - G_{\text{RP}})_0 \approx 0.3\,\text{mag}$ between maximum and minimum light. In broad passbands such as those of \textit{Gaia} ($G$, $G_{\text{BP}}$, and $G_{\text{RP}}$), this cooling at minimum light shifts the effective wavelength $\lambda_{\text{eff}}$ of the passband towards the red. Because interstellar dust opacity decreases monotonically with wavelength, the star suffers lower extinction when it is cool and faint than when it is hot and bright ($A_{\lambda, \text{faint}} < A_{\lambda, \text{bright}}$). This phase-dependent differential extinction selectively brightens the faint phase relative to the bright phase, systematically compressing the observed peak-to-peak amplitudes ($A_{\text{obs}} = A_{\text{int}} + \Delta A_\lambda$, where $\Delta A_\lambda < 0$), as well as peak-to-peak amplitude ratios. 
As shown in Appendix~\ref{sect:impact_extinction_on_amplitudes}, amplitude and amplitude-ratio compression can be significant. Indeed, it can be of the order of $-0.02, -0.014$, and $-0.005$ mag per unit $A_V$ in $AmpG_{\text{BP}}$, $AmpG$, and $AmpG_{\text{RP}}$, respectively. 
This implies that the suppression in the $G$ band amplitude can be $\sim-0.045$ mag in the heavily reddened Galactic disc for $A_V\sim 4$ mag, corresponding approximately to $A_G\sim3.3$ mag ($A_V \approx 1.2 \, A_G$). This occurrence can partially explain the generally larger amplitudes observed in the LMC and SMC compared to the MW sample shown in Fig.~\ref{fig:pa_dcep}. Indeed, both LMC and SMC have a very low foreground extinction.

Regarding amplitude ratios, the attenuations reported in Appendix~\ref{sect:impact_extinction_on_amplitudes} imply that, for $A_V\sim 4$ mag, $AmpG_{\text{BP}}/AmpG_{\text{RP}}$, $AmpG/AmpG_{\text{RP}}$, and $AmpG/AmpG_{\text{BP}}$ would decline by approximately $-0.063$, $-0.040$, and  $-0.007$, respectively. As for the amplitudes, the effect of extinction can explain the slightly larger amplitude ratios, on average, shown by the LMC and SMC Cepheids, compared with the MW sample in Fig.~\ref{fig:photometric_ratios_compact}. However, given that at fixed period the DCEPs in the disc can span a wide range of extinctions, this effect cannot explain the different behaviour with the period of the amplitude ratios in the MCs and MW.
At the same time, such a possible wide range of extinction at fixed period can explain, together with the normal measurement error, the dispersion of the amplitude ratios around the fitting line.

Finally, we note that a closer inspection of DCEP\_F amplitude ratios $AmpG_{\rm BP}/AmpG_{\rm RP}$ and $AmpG/AmpG_{\rm RP}$, especially in the MW and LMC samples, reveals a clear departure from linearity, with a dip around P$\sim$10 days followed by a rise culminating at P$\sim$15--20 days. We interpret this occurrence as a manifestation of the Hertzsprung progression. To our knowledge, it is the first time that such period dependence is reported among amplitude ratios.

\subsubsection{RV amplitude scaling}

An additional amplitude ratio worth investigating is between $AmpG$ and $AmpRV$. Establishing a highly precise and robust $AmpG/Amp{RV}$ ratio has important practical applications. Indeed, obtaining well-sampled, high-resolution RV curves for faint Cepheids is observationally expensive. Consequently, researchers frequently rely on template-fitting techniques applied to sparse RV epochs. By utilising the exquisitely well-sampled \textit{Gaia} $G$-band photometric amplitude ($AmpG$) and multiplying it by the inverse of our established $AmpG/Amp{RV}$ ratio, one can accurately constrain the expected full amplitude ($Amp{RV}$) of the target. This empirically calibrated amplitude is then used to stretch normalised RV templates, allowing for the precise determination of the mean systemic RV ($\gamma$-velocity) and the pulsational velocity expansion curve from as few as one or two spectroscopic observations.

\begin{figure}[htpb]
    \centering
    \includegraphics[width=\columnwidth]{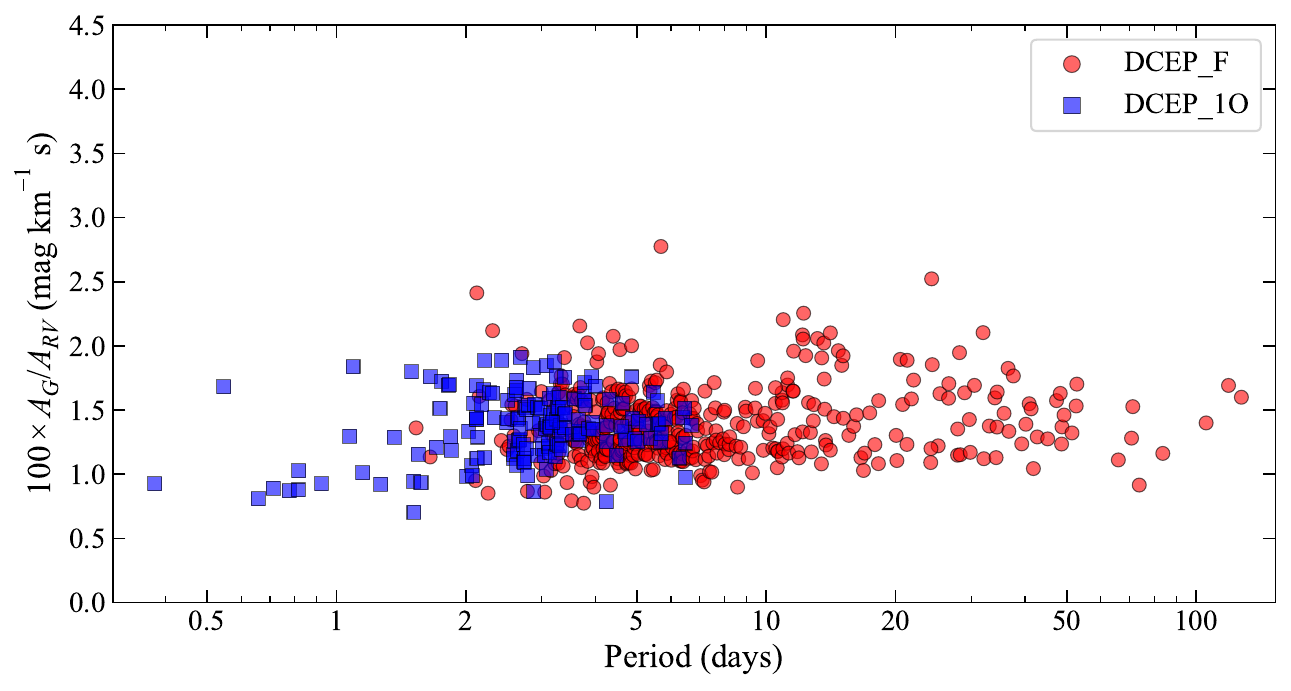}
    \caption{The figure shows $100 \times A_G/A_{RV}$ versus period for fundamental (red circles) and first-overtone (blue squares) DCEPs.}
    \label{fig:kinematic_ratio}
\end{figure}

In this context, we selected our best photometric and RV data by adopting \texttt{lc\_quality\_flag$>$5} for the $AmpG$ and only "consolidated" objects  (\texttt{eligibility\_flag\_rv == True}) for the $AmpRV$. 
Figure~\ref{fig:kinematic_ratio} shows the ratio $100 \times AmpG/Amp{RV}$ as a function of the period for the selected stars (only DCEPs are shown for clarity reasons), where we multiplied the ratio by 100 to have more manageable numbers. The figure shows the remarkably constant ratio across a large period span for both DCEP\_Fs and DCEP\_1Os, although the statistics are insufficient to constrain the ratio at periods shorter than about 1 day. The analysis yields an extremely stable median ratio of $1.35$ mag km$^{-1}$ s for DCEP\_F and $1.38$ mag km$^{-1}$ s for DCEP\_1O, with both populations exhibiting a scaled MAD of roughly $0.25$. The complete results are provided in Table~\ref{tab:kinematic_ratios}. The result for BLHER and WVIR is less constrained owing to the small number of pulsators used in the calculation.

\begin{table}[htpb]
\centering
\caption{Amplitude ratio $100 \times AmpG/Amp{RV}$).}
\label{tab:kinematic_ratios}
\begin{tabular}{l r c c}
\toprule
Class & N & Median & Scaled MAD \\
\midrule
DCEP\_F  & 435 &  1.35  & 0.25 \\
DCEP\_1O & 160 &  1.38  & 0.25 \\
WVIR     &  27 &  2.11  & 0.38 \\
BLHER    &  18 &  1.55  & 0.46 \\
\bottomrule
\end{tabular}
\end{table}

\begin{figure}[htpb]
    \centering
    \includegraphics[width=\columnwidth]{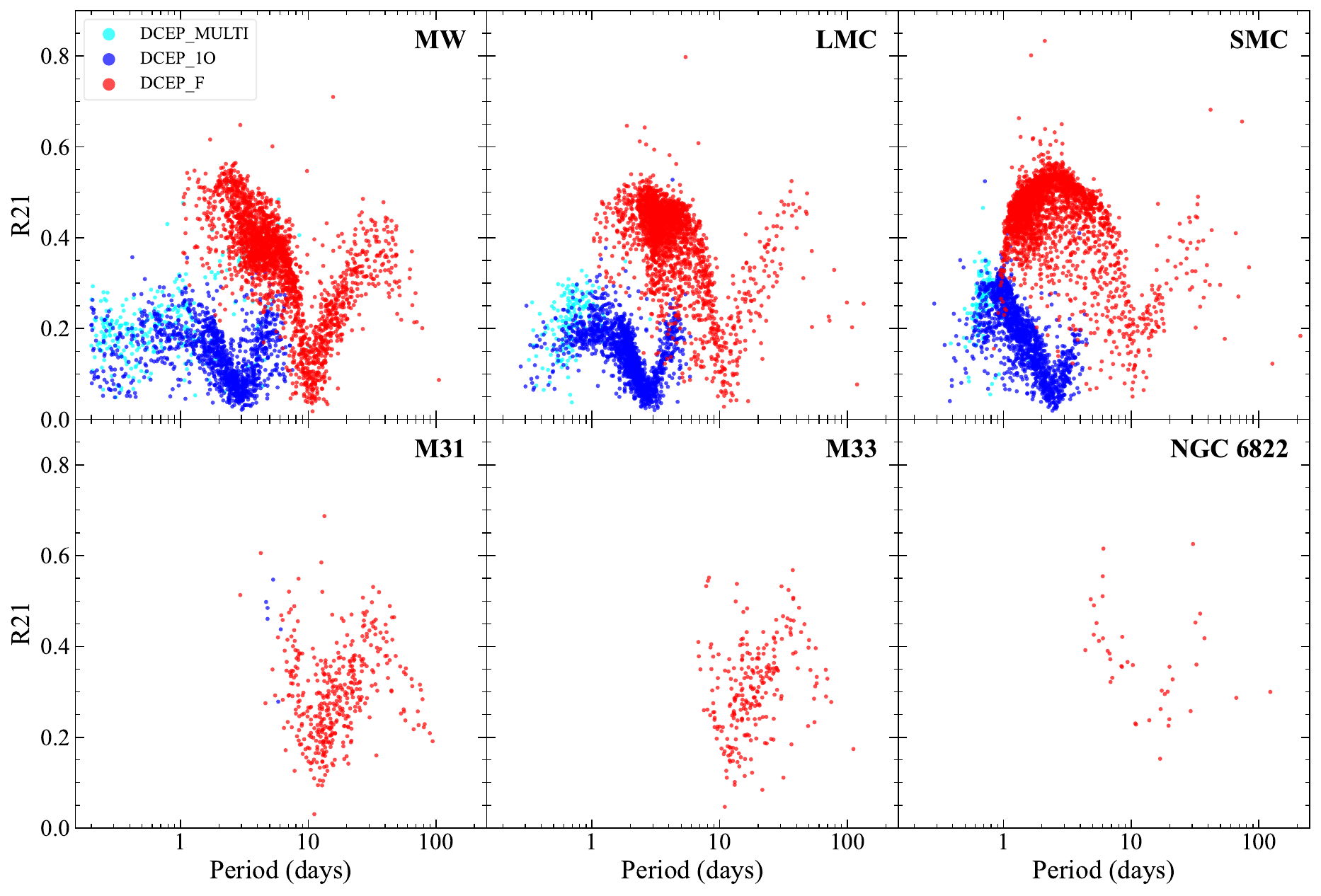}
    \caption{Same as Fig.~\ref{fig:pa_dcep} but for $R_{21}$.}
    \label{fig:fourier_dcep_R21}
\end{figure}

\begin{figure}[htpb]
    \centering
    \includegraphics[width=\columnwidth]{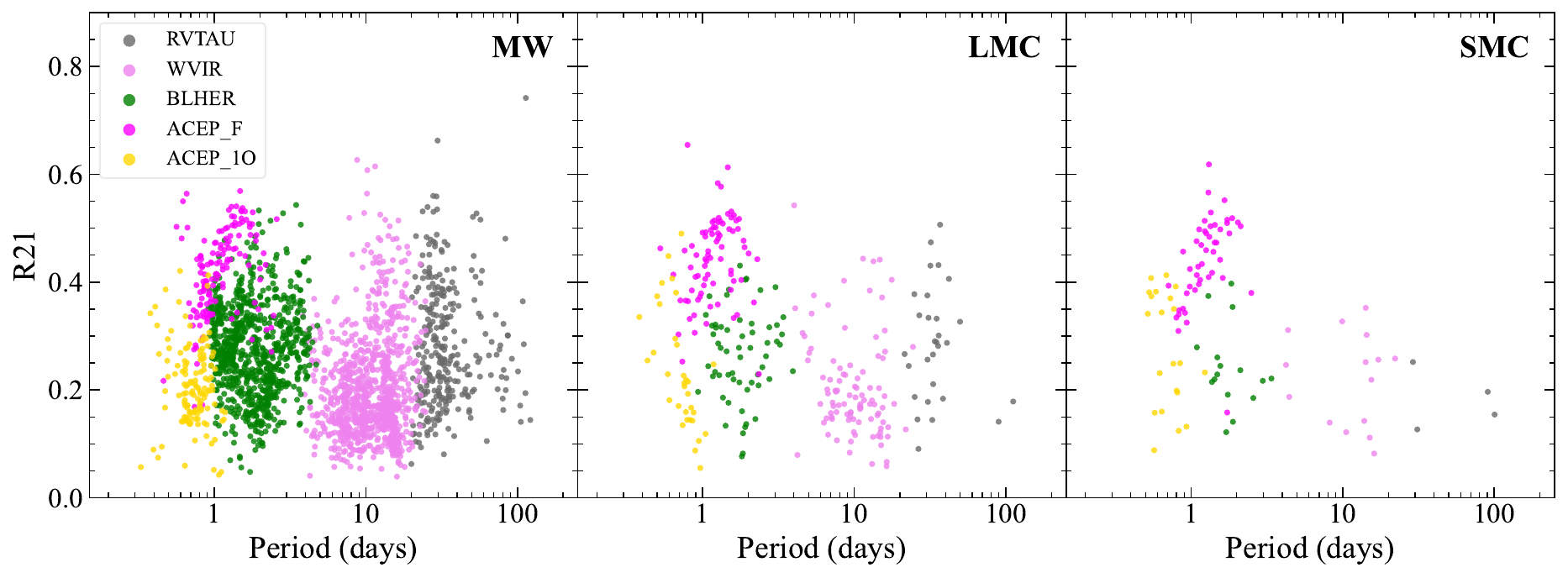}
    \caption{Same as Fig.~\ref{fig:pa_t2cep_acep} but for $R_{21}$.}
    \label{fig:fourier_t2cep_R21}
\end{figure}

\subsection{Fourier decomposition parameters}
\label{sec:fourier_parameters}

To quantify the morphological features of the light curves and to separate the pulsation modes, we analyse the Fourier decomposition parameters \citep[first introduced with this aim by][]{Simon1981}. The light curves are typically modelled as a Fourier series, from which we derive the amplitude ratios $R_{k1} = A_k / A_1$ and the phase differences $\phi_{k1} = \phi_k - k\phi_1$. These parameters provide a highly sensitive, quantitative measure of the light curve's asymmetry and shape, independent of the epoch of observation or the overall scale of the amplitude \citep[see][for their use in classification]{Clementini2016, Ripepi2023}.

Figures~\ref{fig:fourier_dcep_R21} and \ref{fig:fourier_t2cep_R21} show the period-$R21$ in the $G$ band for DCEPs and T2CEPs+ACEPs, respectively. This is the most useful plane for classification purposes. The other period-Fourier parameter planes ($P$ vs. $R_{31}$, $\phi_{21}$, and $\phi_{31}$) are shown in Fig~\ref{fig:fourier_dcep_R31} through \ref{fig:fourier_dcep_phi31}. The structural differences between DCEP\_F and DCEP\_1O pulsators are starkly defined in these planes. Overtone Cepheids generally display lower amplitude ratios ($R_{21}$, $R_{31}$) and occupy a distinct, tightly clustered sequence in the phase difference planes ($\phi_{21}$, $\phi_{31}$). 

The most prominent feature in the DCEP\_F phase planes (particularly $\phi_{21}$) is the classic Hertzsprung progression. In the well-populated MW, LMC, and SMC panels, we observe a sharp discontinuity or `V-shape' transition centred around $P \approx 10$ days. This reflects the resonance between the fundamental mode and the second overtone ($P_2/P_0 \approx 0.5$), which is the preferred scenario causing the secondary bump in the light curve to cross the primary maximum \citep[][]{Marconi2024}. While the MW and MCs beautifully trace this entire progression, the distant galaxies panels (M31, M33, NGC\,6822) only sample the long-period tail ($P > 10$ days) of the progression due to the \textit{Gaia} limiting magnitude. 

The Fourier parameters of T2CEPs and ACEPs also show distinct structural groupings. The ACEP\_F and ACEP\_1O are heavily clustered at $P < 3$ days. In the period-$\phi_{21}$ (Fig.~\ref{fig:fourier_t2cep_phi21}), the ACEP\_F sequence runs nearly parallel to, but generally offset from, the BLHER sequence. The separation between these two classes is even clearer in the period-$\phi_{31}$ plane (Fig.~\ref{fig:fourier_t2cep_phi31}), where the sequence of ACEP\_F departs diagonally from the two main BLHER locations.
These diagrams provide a powerful diagnostic tool to distinguish these two populations that otherwise overlap significantly in period. The RVTAU variables exhibit a large scatter in amplitude ratios due to their characteristic alternating deep and shallow minima, which introduces strong sub-harmonics into their Fourier spectra.

\subsection{Period-luminosity and period-Wesenheit relations}
\label{sec:pl_pw_relations}

\begin{figure}[htpb]
    \centering
    \includegraphics[width=1.0\columnwidth]{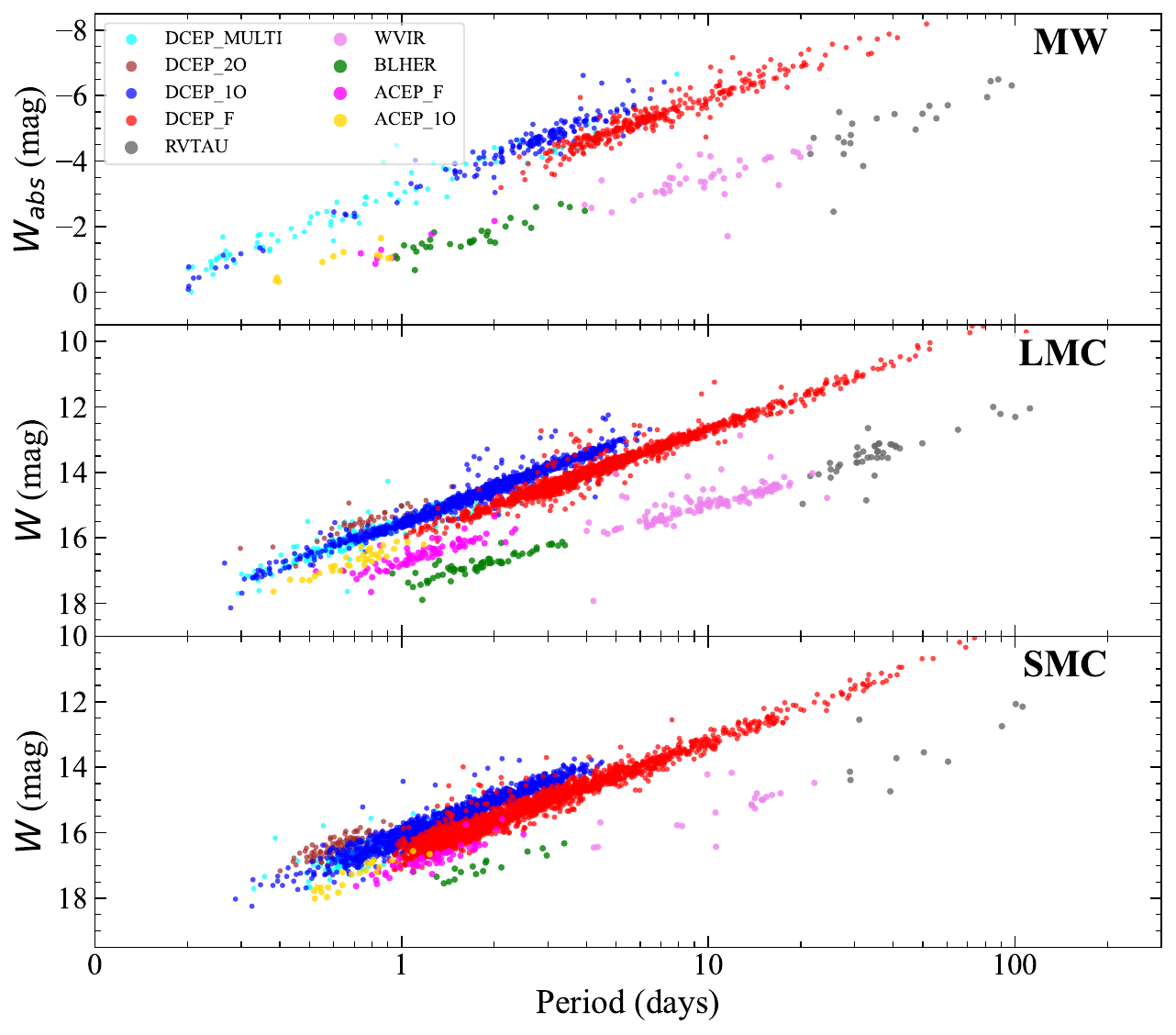}
    \caption{PW relations for variables in the MW (\textit{top}), LMC (\textit{middle}), and SMC (\textit{bottom}). The MW panel displays absolute Wesenheit magnitudes ($W_{abs}$), while the MCs panels display apparent $W$. The different types are identified with different colours labelled in the plot.}
    \label{fig:pw_relations_local}
\end{figure}

Figure~\ref{fig:pw_relations_local} presents the PW relations structured across three vertical panels encompassing the MW, LMC, and SMC. 
To show the quality of the data, for the MW sample, we derived the absolute Wesenheit magnitudes ($W_{abs}$) by adopting pulsators respecting the following astrometric quality cuts: $\varpi / \sigma_\varpi \ge 10$, $\text{RUWE} \le 1.4$, \texttt{astrometric\_gof\_al} $\le 12.5$, \texttt{ipd\_frac\_multi\_peak} $\le 2$, and \texttt{ipd\_gof\_harmonic\_amplitude} $< 0.1$. The resulting absolute MW distribution clearly resolves the PW of the distinct variable classes. In the LMC, the sequences of the different pulsators are very well separated and distinguishable, owing to the approximate equidistance of all the pulsators in this galaxy. On the contrary, in the SMC, the sequences are mixed, due to the extended depth along the line of sight of this galaxy \citep[e.g.][and references therein]{Ripepi2017}.

\begin{figure}[htpb]
    \centering
    \includegraphics[width=1.0\columnwidth]{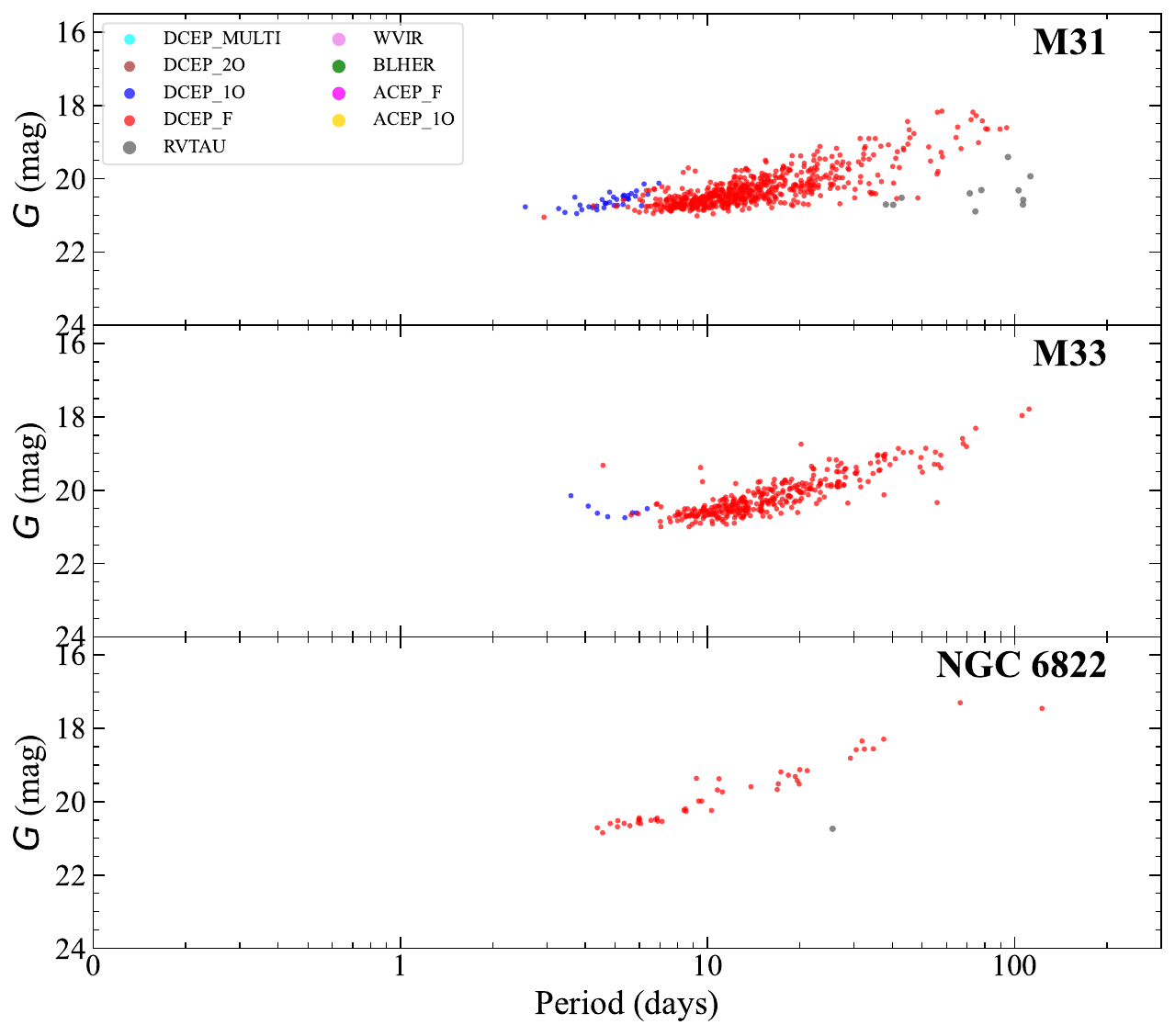}
    \caption{Apparent $G$-band PL relations for the distant LG galaxies M31 (\textit{top}), M33 (\textit{middle}), and NGC\,6822 (\textit{bottom}).}
    \label{fig:pl_relations_external}
\end{figure}

In Fig.~\ref{fig:pl_relations_external}, we examine the PL relations using the apparent $G$-band magnitudes for our three most distant LG galaxies: M31, M33, and NGC\,6822. At these distances, \textit{Gaia}'s magnitude limit imposes a severe observational bias, allowing us to detect only the intrinsically brightest, longest-period DCEP\_Fs, with very sparse populations of DCEP\_1Os and T2CEPs. In addition, at these faint magnitudes the \gbp\ and \grp\ magnitudes are absent or unreliable; that is why we cannot use the Wesenheit magnitudes. 
The PL relations in these external galaxies show a significant dispersion, especially at the faint end, at short periods, where the PL tends to flatten due to reaching the limiting magnitude in \gaia\ photometry.

\subsection{Apparent colour-magnitude diagrams}
\label{sec:cmd}

To examine the photometric properties of the Cepheid samples, we present the purely apparent CMDs utilising the \textit{Gaia} $G$-band magnitudes and $G_{\rm BP}-G_{\rm RP}$ colours. By plotting the raw observables, we can directly visually assess both the intrinsic bounds of the instability strip and the severe impact of the local environment.

\begin{figure}[htpb]
    \centering
    \includegraphics[width=\columnwidth]{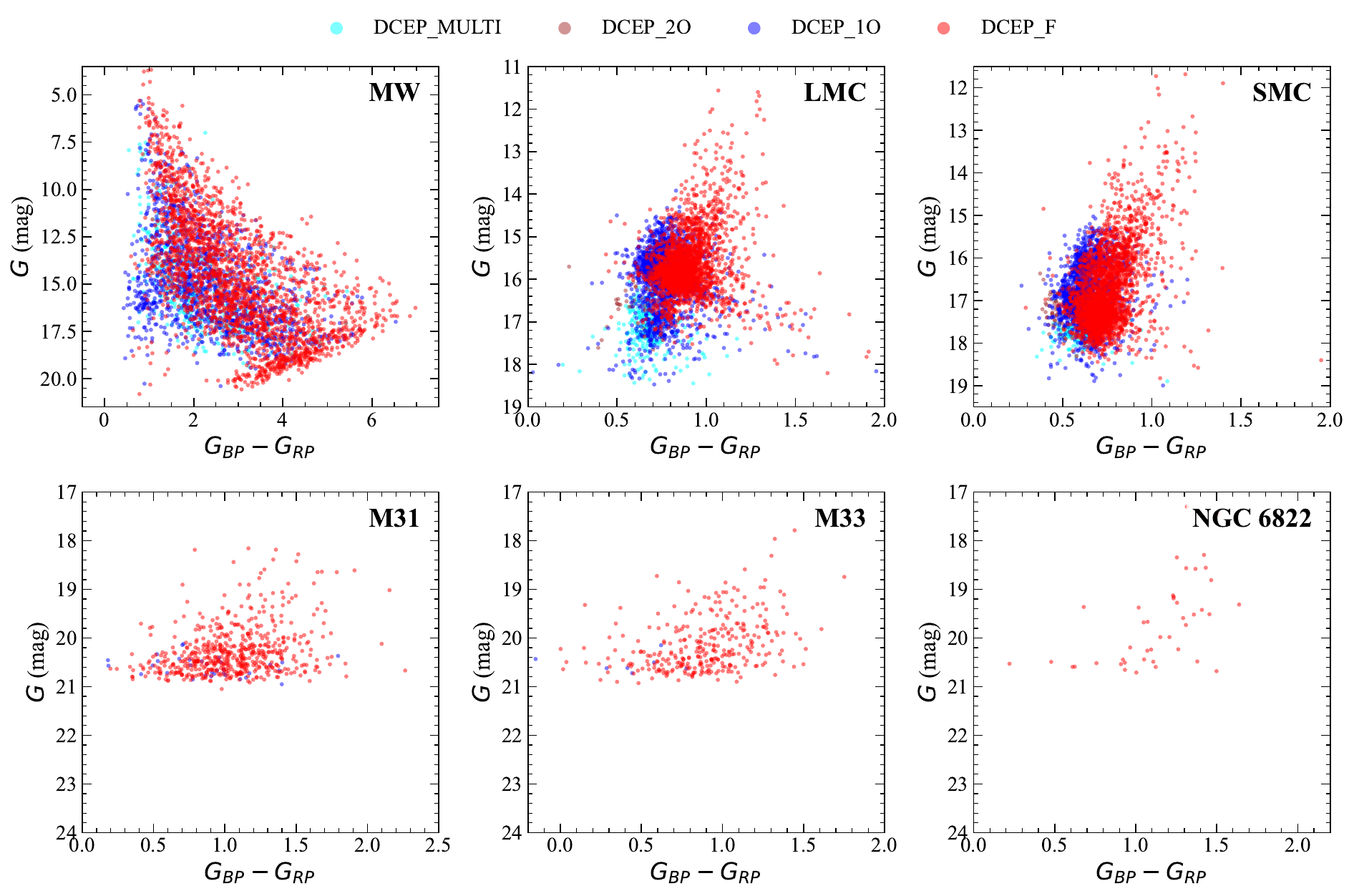}
    \caption{Apparent CMDs for DCEPs. The severe diagonal spreading in the MW panel highlights uncorrected Galactic extinction, whereas the LMC and SMC reveal tightly defined, multi-mode instability strips.}
    \label{fig:cmd_dcep}
\end{figure}

Figure~\ref{fig:cmd_dcep} displays the apparent CMDs for DCEPs across the six regions considered here. The profound effect of interstellar extinction is immediately apparent in the MW panel, where heavy differential reddening across the Galactic disc stretches the DCEPs along a prominent diagonal tail towards significantly fainter and redder values. In stark contrast, the LMC and SMC panels exhibit tightly constrained, classical instability strips. In these low-extinction environments, the temperature and luminosity boundaries of the pulsation modes are distinct, with the DCEP\_1O and DCEP\_2O pulsators lying systematically bluer than the DCEP\_F variables. The panels for M31, M33, and NGC~6822 reflect the observational magnitude limits of \textit{Gaia}, capturing only the brightest envelopes of their respective Cepheid distributions at $G > 18$ mag. Indeed, the large spread in colour is purely due to the large uncertainties.

\begin{figure}[htpb]
    \centering
    \includegraphics[width=\columnwidth]{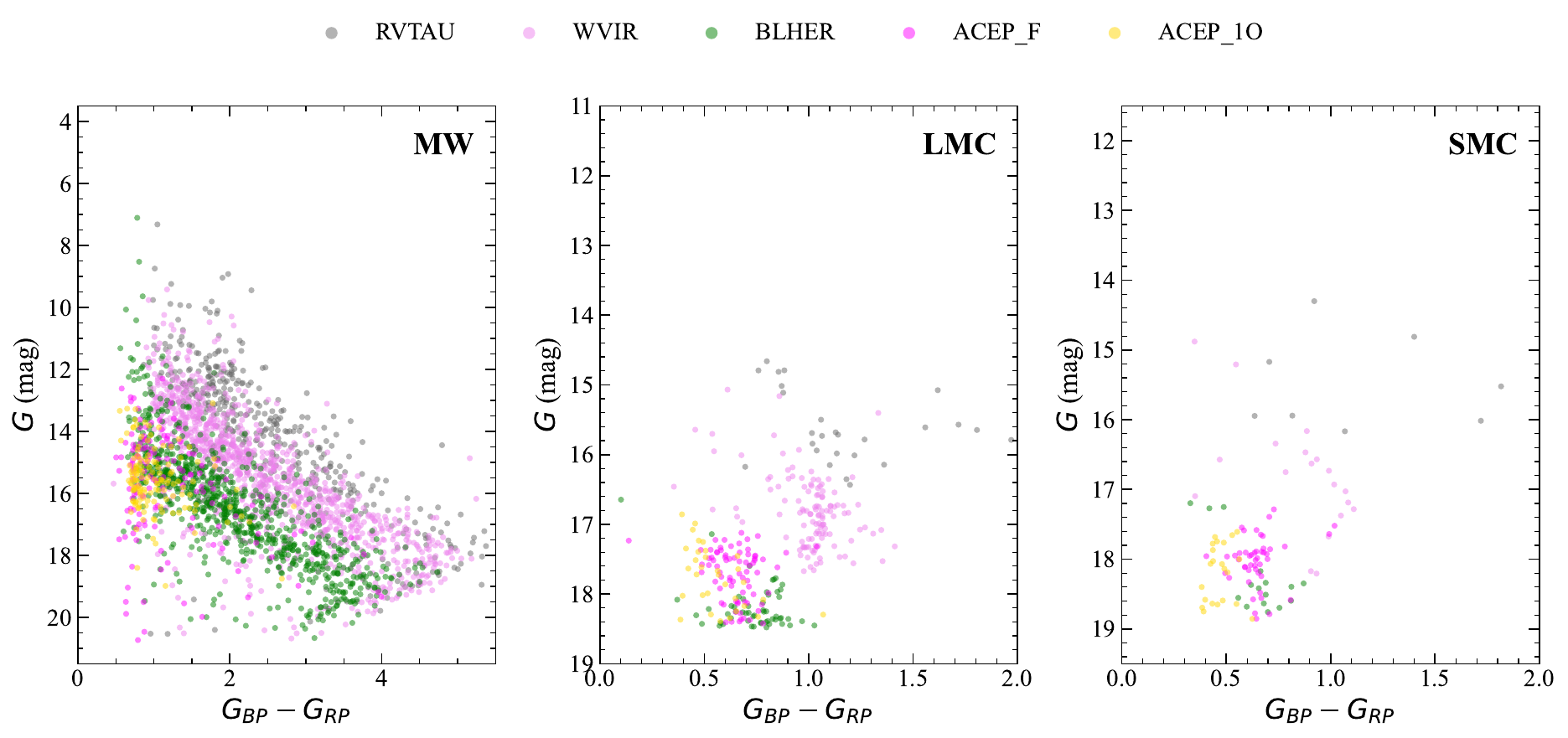}
    \caption{Apparent CMDs ($G$ vs. $G_{\rm BP}-G_{\rm RP}$) for T2CEPs and ACEPs in the MW, LMC, and SMC.}
    \label{fig:cmd_t2cep_acep}
\end{figure}

Figure~\ref{fig:cmd_t2cep_acep} presents the corresponding apparent CMDs for the older T2CEPs and ACEPs in the MW, LMC, and SMC. Similar to the classical pulsators, the MW sample is heavily smeared by disc dust. The MCs provide a much clearer view of the distributions, in which the lower-mass T2CEP sequence and the relatively more massive ACEP sequence occupy distinct yet overlapping sub-regions within the instability strip.

\subsection{Radial velocities}
\label{sec:radial_velocities}

As in DR3, the \sos\ pipeline fitted the RV curves for all the Cepheids for which enough data were available to obtain more reliable average RV values and to measure their peak-to-peak amplitudes, which are not available from other \gaia\ pipelines \citep[see][]{Ripepi2023}.
In DR4 we have many more objects compared with DR3. Within the Galactic footprint, we recover 2134 DCEPs and 812 combined T2CEPs and ACEPs with valid peak-to-peak RV measurements. In contrast, the yield drops significantly in the MCs, where we identify 267 DCEPs in the LMC and 98 DCEPs in the SMC. The T2CEP and ACEP populations in the Clouds are almost absent from the RV sample, with only 1 and 2 objects recovered in the LMC and SMC, respectively.

\subsubsection{Average RVs measured by the \sos\ pipeline}
\label{sec:spatial_kinematics}

To show the correlations between the spatial structure of the different Cepheid populations and their RV properties, Fig.~\ref{fig:aitoff_rv} presents an all-sky Aitoff projection in Galactic coordinates ($l$, $b$), with the markers colour-coded by their average RVs.
The top panel displays the DCEPs, which act as excellent tracers of young stellar populations. The MW DCEPs are tightly confined to the Galactic plane, exhibiting the classic RV signature of Galactic rotation: a smooth gradient alternating between approaching (lighter colours) and receding (darker colours) velocities depending on the line of sight. Against this disc background, the LMC and SMC stand out starkly as distinct, highly localised structures in the southern hemisphere. Their systemic, highly redshifted ensemble velocities (appearing as dark clusters in the inverted colour map) stand in sharp contrast to the local kinematics of the MW disc.

The bottom panel illustrates the distribution of the T2CEPs and ACEPs. Consistent with their nature as older stellar populations, these variables are not restricted to the thin disc but instead form a much broader, more spherically distributed halo and thick-disc component around the MW. Their kinematics also reflect a significantly higher velocity dispersion than that of the DCEPs. Note that T2CEPs and ACEPs in the MCs are almost entirely absent from this panel due to the magnitude limits of the \textit{Gaia} spectroscopic instruments.

\subsubsection{Peak-to-peak RV amplitude}

\begin{figure}[htpb]
    \centering
    \includegraphics[width=\columnwidth]{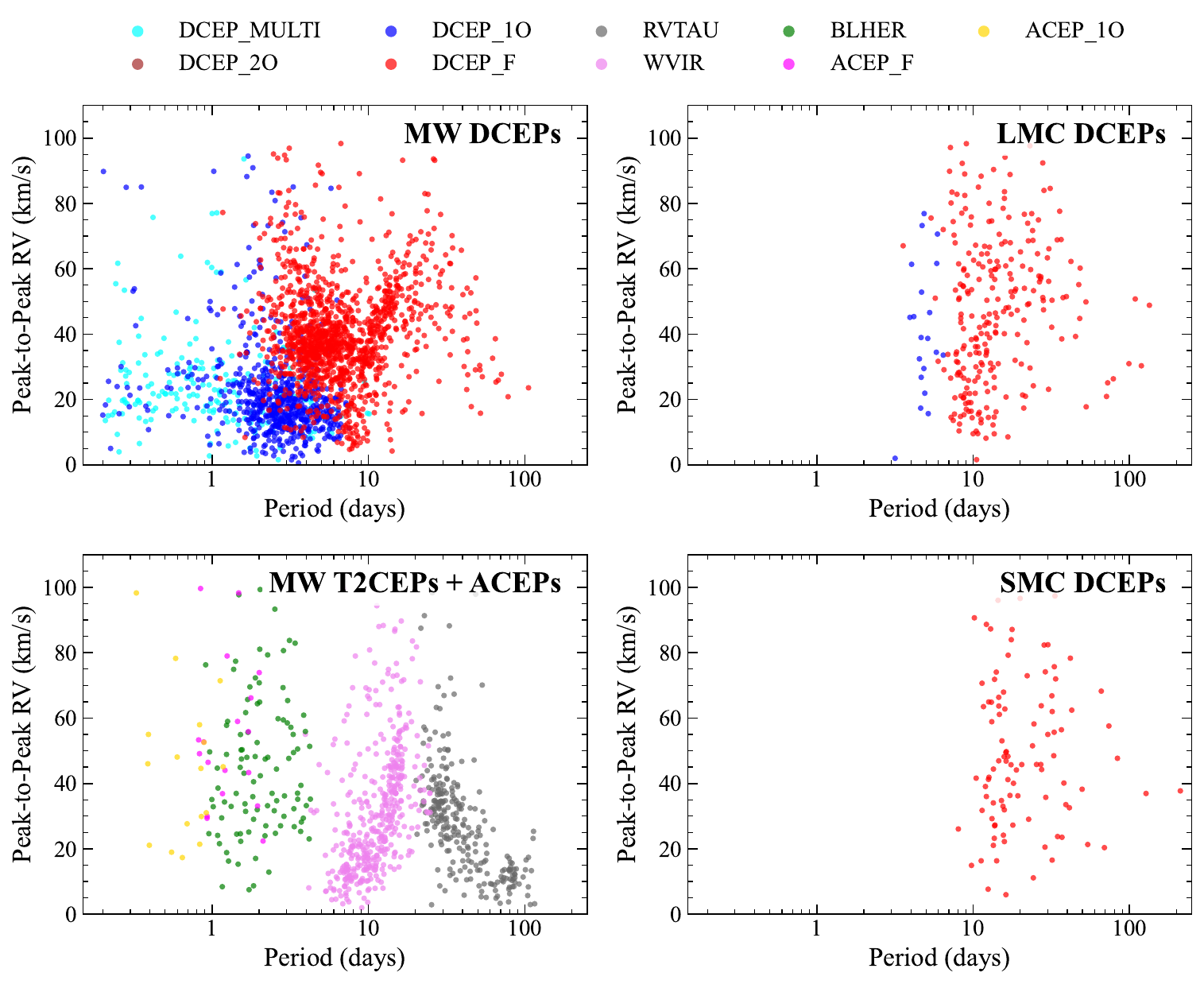}
    \caption{Peak-to-peak RV amplitude versus period for the MW, LMC, and SMC. The DCEPs (top row, bottom-right) show the classic Hertzsprung progression amplitude drop near 10 days. Due to observational limits, T2CEPs and ACEPs with RV data are almost exclusively found in the MW (bottom-left).}
    \label{fig:rv_amp}
\end{figure}

In addition to average values, we also publish peak-to-peak RV amplitudes (\texttt{peak\_to\_peak\_rv}) obtained from the fit of the RV curve \citep[see e.g.][]{Clementini2019, Ripepi2023}.
Figure~\ref{fig:rv_amp} illustrates the relationship between the pulsation period and the peak-to-peak RV amplitude. Due to the intrinsic faintness of the extragalactic targets and the limiting magnitude of the \textit{Gaia} RV, the availability of reliable RV amplitudes is heavily dominated by the MW. 

Figure~\ref{fig:rv_amp} shows that, in all the galaxies, the DCEPs exhibit the characteristic morphology associated with the Hertzsprung progression, with the characteristic sharp dip in RV amplitude near $P \approx 10$ days, which is driven by the resonance between the fundamental mode and the second overtone \citep[][]{Marconi2024}. Note the presence of short-period, high-amplitude DCEP\_1O or DCEP\_MULTI (actually mostly DCEP\_1O2O pulsators), which are not expected, given the small amplitude in the photometry. A quick inspection of the data revealed that these objects are characterised by {\tt rv\_quality\_flag$<$1}, with typical errors on the RV amplitude of about 30 km s$^{-1}$, or even more. Therefore, the scattered location of these objects is due to the poor data.  

The bottom-left panel focuses exclusively on the MW T2CEPs and ACEPs, highlighting the diverse and broadly scattered RV amplitude distributions of these older, lower-mass populations across their respective period regimes. However, the RV amplitudes follow fairly well the same behaviour as the peak-to-peak amplitudes in the $G$-band. Indeed, we see a broad distribution for BLHER, largely overlapping with ACEP\_F, but the rise of amplitude with the period for WVIR and the decrease for RVTAU is clearly visible also in the RV data, marking well the boundary between these two classes.  

\subsection{Multi-mode DCEPs properties}
\label{sec:multimodeProperties}

As mentioned earlier, our finalised sample comprises 1095 multi-mode DCEPs. The most abundant group consists of 767 stars pulsating in the first and second overtones (1O2O), followed by 291 pulsating in the fundamental and first overtone (F1O). We also tentatively classify rarer configurations, including 23 fundamental and second overtone (F2O) pulsators, 9 first and third overtone (1O3O) pulsators, and 5 second and third overtone (2O3O) pulsators. To identify the different pulsation modes, we adopted the period-ratio sequences from \citet{Sos2020}. However, it is important to notice that recent works \citep[e.g.][]{Smolec2023, Plachy2025} suggest that the period ratios associated with F/2O modes actually stem from ratios between standard pulsational periods for DCEP\_1O and additional non-linear modes. These additional modes are typically designated as "X" (1OX) features, as their underlying physical origin remains to be confirmed.

\begin{figure*}
\centering
\sidecaption
\includegraphics[width=12cm]{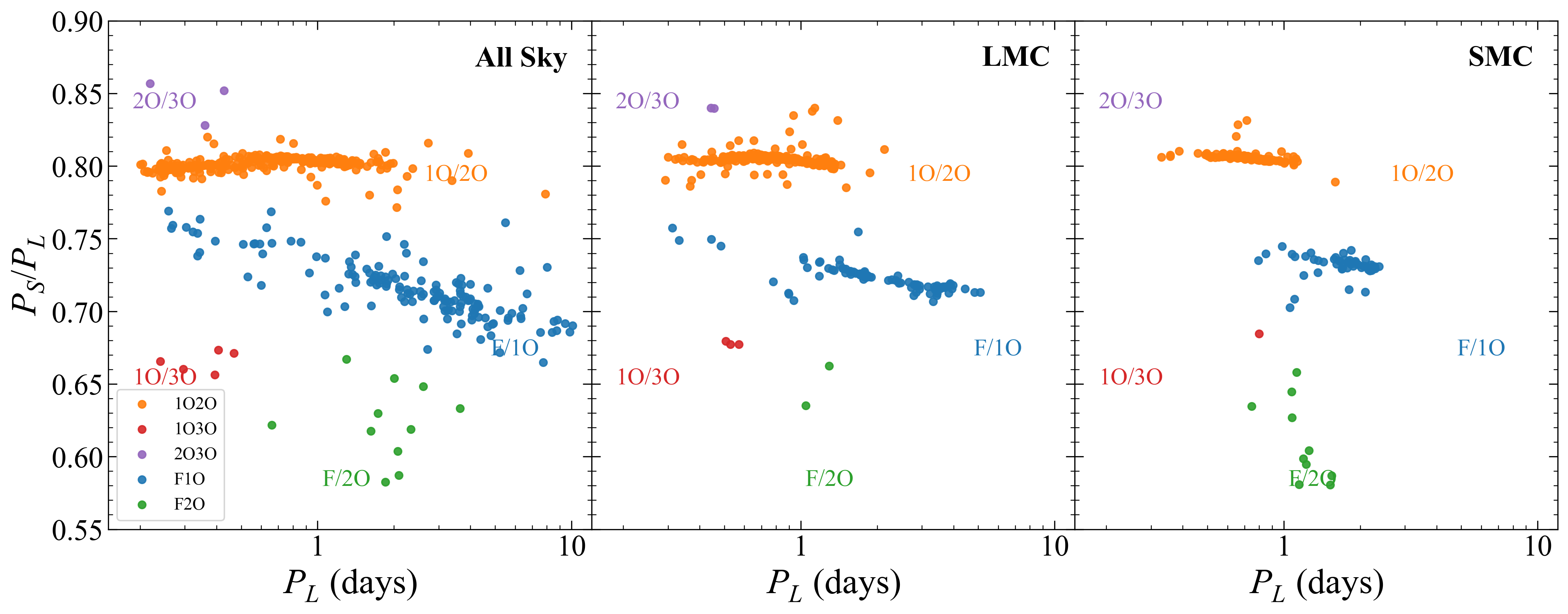}
\caption{Petersen diagram of the analysed double-mode Cepheids separated by galactic region.}
\label{fig:petersen}
\end{figure*}

Figure \ref{fig:petersen} displays the Petersen diagram ($P_S/P_L$ versus $P_L$, where the subscripts $L$ and $S$ stand for "Long" and "Short", respectively) for the complete sample, divided into three regional panels: All Sky, LMC, and SMC. The different multi-mode classes form distinct, well-separated horizontal sequences. While the LMC and SMC are heavily dominated by 1O2O pulsators, the All Sky panel reveals a broad distribution of F1O pulsators that extends to considerably longer periods ($P_L \approx 10$ days). Additionally, the F1O sequence in the SMC is distinctly truncated, concentrating almost entirely at shorter periods ($P_L < 3$ days), reflecting probably the lower metallicity environment.

\subsection{Metallicity distributions}
\label{sec:metallicity_dist}

\begin{figure}[htpb]
    \centering
    \includegraphics[width=8cm]{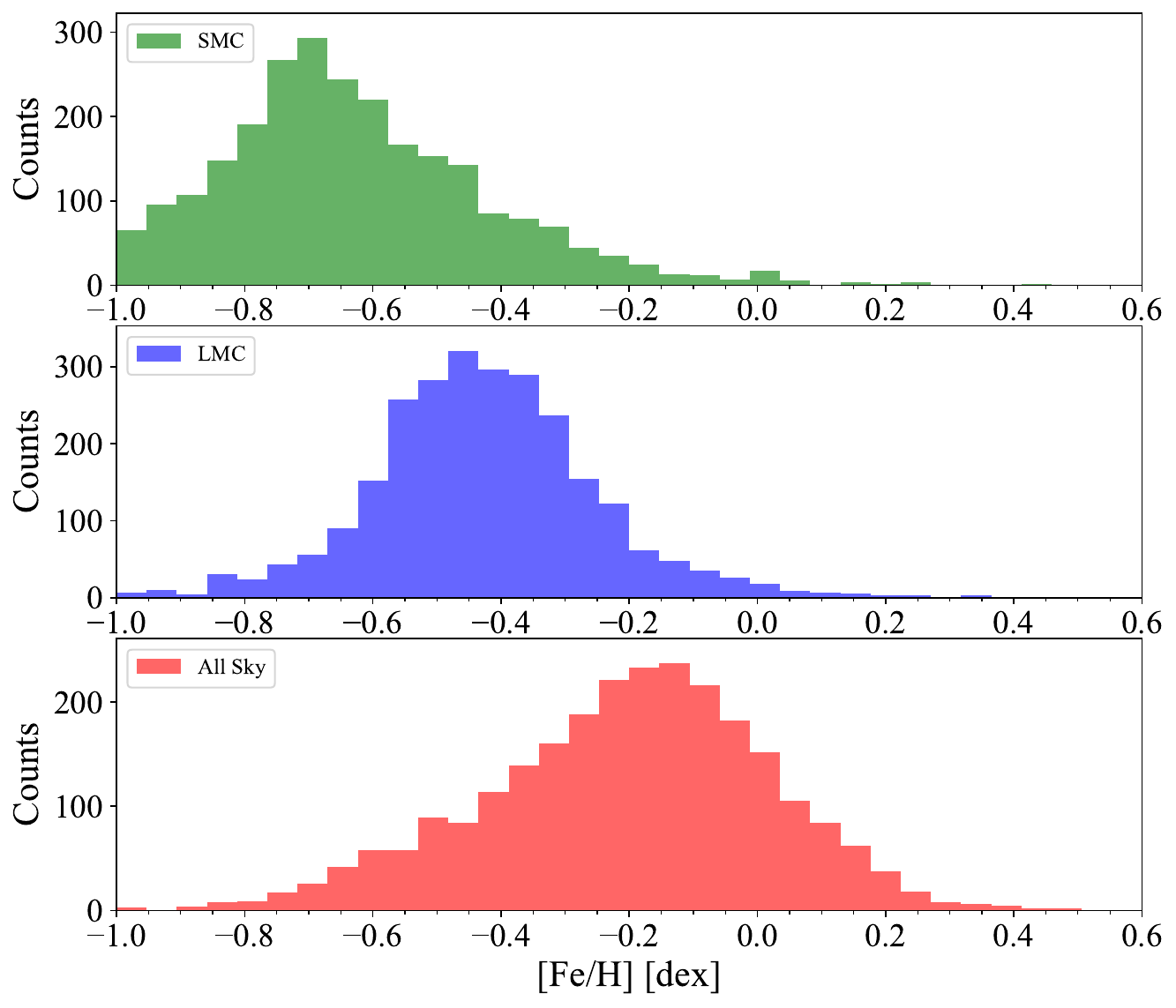}
    \caption{Distributions of the \textit{Gaia} \sos\ metallicities for DCEPs in the SMC (\textit{top}; green), LMC (\textit{middle}; blue), and the MW (\textit{bottom}; red).}
    \label{fig:histo_metallicity}
\end{figure}

The \textit{Gaia} \sos\ pipeline provides photometric metallicity estimates (\texttt{metallicity}) derived from light curve parameters and calibrated against spectroscopic abundances. Figure~\ref{fig:histo_metallicity} presents the distributions of these metallicities for the DCEPs, separated by their host galaxy environment. 

In total, the filtered dataset yields valid metallicity estimates for a substantial number of variables, comprising 2570 objects in the MW, 2606 objects in the LMC and 2493 objects in the SMC. The typical uncertainties on these individual metallicity measurements, as reported by the \texttt{metallicity\_error} column, are consistently of the order of $\sim 0.22$ to $0.23$ dex. 

The distributions exhibit clear morphological distinctions and systematic offsets that trace the known chemical enrichment histories of the three galaxies. The peaks of the MC distributions are in excellent agreement with high-resolution spectroscopic surveys in the literature. The SMC distribution peaks strongly at $\mathrm{[Fe/H]} \approx -0.75$ dex, while the LMC distribution peaks at $\mathrm{[Fe/H]} \approx -0.40$ dex. These empirical distribution maxima perfectly mirror the canonical mean metallicities of DCEPs established by \citet{Romaniello2008} and \citet{Romaniello2022}. In contrast, the MW sample exhibits a much broader, metal-rich distribution peaking near $\mathrm{[Fe/H]} \approx -0.15$ dex, reflecting the extended metallicity gradient of the Galactic disc. 

\begin{figure}[htpb]
    \centering
    \includegraphics[width=\columnwidth]{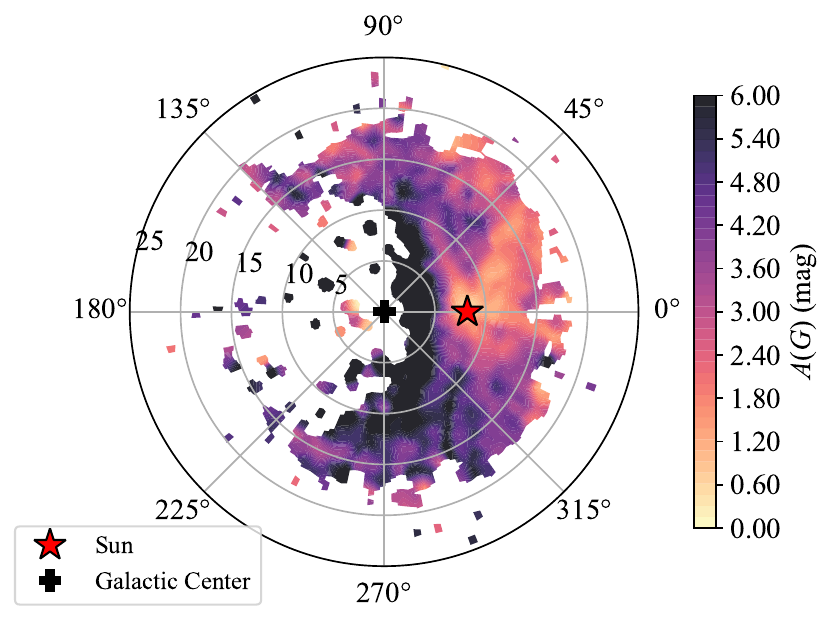}
    \caption{Smoothed Galactocentric polar map of the \textit{Gaia} $G$-band absorption, $A(G)$, derived from 1910 DCEPs with high-reliability distances. The Sun is marked by a red star at $R_{gc} = 8.18$ kpc, and the Galactic Centre is indicated by a black cross at the origin. Darker colours represent regions of higher interstellar extinction.}
    \label{fig:polar_absorption}
\end{figure}

\subsection{Extinction for Galactic DCEPs}
\label{sec:absorption_map}

The \sos\ catalogue includes 2726 measurements of absorption \texttt{g\_absorption} in the $G$ band for Galactic DCEPs (see Sect~\ref{sect:changes}). After our reclassification, this number shrinks to 2336 objects, among which 2251 are not UNCERTAIN. The values of the absorption range up to 12 mag, although about 70\% of the objects have \texttt{g\_absorption}$<$6 mag. The typical error is about 0.12 mag; however, we have to caution the reader that the errors can be underestimated for large values of absorption (e.g. $>$6 mag) due to uncertainties on the reddening law, which can be significantly different in the diverse regions of the Galactic disc.

To illustrate the spatial distribution of extinction along the disc from our data, we first restricted our mapping to a robust sample of 1910 MW DCEPs with both valid absorption estimates and ``High'' reliability distances from the Sun (see Gaia Collaboration, Clementini et al. in prep., for the determination of the distances).   
Then, the individual $A(G)$ measurements were projected onto a Galactocentric polar grid and spatially smoothed using a Gaussian kernel with a scale length of $\sigma = 0.5$ kpc. 
To this aim, we assumed a Galactocentric distance of the Sun of  $R_0 = 8.18$ kpc \citep{Gravity2019}, and adopted straightforward coordinate transformations to obtain Galactocentric distances $R_{GC}$ and azimuthal angles for our DCEPs.
Figure~\ref{fig:polar_absorption} displays the resulting spatial distribution of the extinction. 
The smoothed absorption map effectively traces the dense, dusty regions of the MW's thin disc. As expected, the most severe extinction ($A(G) \gtrsim 4.5$ mag) is heavily concentrated towards the inner Galaxy and the line of sight towards the Galactic Centre. Additionally, localised regions of elevated absorption can be seen tracing segments of the Galactic spiral arms, where cold gas and dust are concentrated. Conversely, the outer disc ($R_{GC} > 10$ kpc) and the regions extending away from the heavily obscured midplane exhibit significantly lower integrated line-of-sight extinction ($A(G) \lesssim 1.5$ mag).

\subsection{Cepheids in external systems}
\label{sec:CepheidsInExternalSystems}
In addition to the galaxies already considered by the \sos\ pipeline, the All Sky sample includes numerous Cepheids belonging to a variety of systems, from Galactic Globular Clusters (GGCs), Dwarf Spheroidal Galaxies (dSphs), (additional objects beyond our defined footprints) MCs and external Galaxies. 
Table~\ref{tab:extragalactic} lists these objects and the systems to which they belong. In more detail, 84 and 52 Cepheids (T2CEPs and ACEPs) belong to GGCs and dSphs; 48 and 85 to the LMC and SMC. The rest (DCEPs) are located in distant galaxies of the LG and even in the local volume, as shown in Fig.~\ref{fig:map_7_gal}. Notably, we detected one DCEP\_F in each of the external galaxies NGC\,2366 and NGC\,2976 belonging to the M81 group and distant 3.3 and 3.6 Mpc, respectively (NASA/IPAC Extragalactic Database)\footnote{https://ned.ipac.caltech.edu/}. As far as we know they have not been detected before in the literature. These discoveries confirm the excellent capabilities of the \gaia\ mission even at such a faint regime. 

\begin{table*} 
\caption{Cepheids located in external systems.}
\label{tab:extragalactic}
\centering
\tiny\setlength\tabcolsep{2pt}
\begin{tabular}{l c c c c c c c}
\hline\hline
source\_id & RA & Dec & Class & Period & $G$ & System & Source \\
 & (deg) & (deg) & & (days) & (mag) & & \\
\hline
 4703273275437711232 & 2.13345039795852 & -69.2963458493561 & ACEP\_1O & 1.03987 & 17.396 & SMC & OGLE\\
  4998159102845849856 & 3.49278261778072 & -39.1394706392335 & DCEP\_F & 63.11337 & 20.371 & NGC55 & P06b\\
  4998159446443350144 & 3.52744850238948 & -39.1363550546265 & DCEP\_F & 66.88466 & 20.287 & NGC55 & P06b\\
  4998158621809507200 & 3.55297066351636 & -39.1573633999999 & DCEP\_F & 57.16714 & 20.249 & NGC55 & P06b\\
  4998161095710586112 & 3.65231539812108 & -39.1856270612938 & DCEP\_F & 112.75385 & 19.939 & NGC55 & P06b\\
  \hline
\end{tabular}
\tablefoot{ The columns indicate the unique Gaia \texttt{source\_id}, the equatorial coordinates (ra, dec in degrees at J2017.5), the specific Cepheid classification (Class), the host galaxy or stellar system (System), and the literature origin of the classification (Source). In the Source column, CR25=\citet{CruzReyes2025}; G05=\citet{Gieren2005};  
MF22=\citet{MF2022}; OGLE= \citet{Udalski2018};  P06a=\citet{Piet2006a}; P06b=\citet{Piet2006b}; SC85=\citet{Sandage1985}; TW=This Work; U01=\citet{Udalski2001}.
Only the first five lines are shown
to guide the reader as regards the table content. The entire version of the
table will be published at CDS (Centre de Données astronomiques de
Strasbourg, https://cds.u-strasbg.fr/).
}
\end{table*}

\section{Validation}

\subsection{Classification validation: Comparison with the OGLE-IV Catalogue}
\label{sec:ogle_comparison}

To assess the completeness and reliability of our classification scheme, we compared our results against the high-quality OGLE-IV catalogue of Cepheid variables \citep[see][for details on the OGLE IV survey]{Udalski2018}. To study the completeness, we restricted our dataset to sources located within the OGLE footprint---specifically targeting the LMC, the SMC, and the Galactic bulge and disc. Before the comparison, we excluded objects classified in our sample as binaries, RR Lyrae, or those lacking a definitive classification. A positional cross-match was then performed using a maximum search radius of 1~arcsecond.

\subsubsection{General completeness}
The spatial cross-match allows us to estimate the relative completeness of our sample compared to the OGLE-IV catalogue. In total, we miss 854 stars present in the OGLE catalogue. Among these, 30 were not passed to the \sos\ pipeline by the general classifier. Among the remaining 824 objects, 353, 208, and 263 belong to the all-sky (MW only in this case), LMC and SMC regions, respectively. This means that the overall completeness in the three regions is 90.7\%, 96.0\%, and 94.9\%, respectively.

Among these 824 objects, 153 were discarded because we derived the wrong period. To explain the remaining 671, we note that the missing objects are clearly concentrated in the Galactic bulge and in the centres of both LMC and SMC (figure not provided to save space), where the heavy crowding and confusion make the \gbp\ and \grp\ photometry very difficult or even impossible, especially for faint stars. Indeed, 18 stars with $V>20.5$ mag are simply too faint for \gaia\ and 516 objects have $V>17$ mag. 

\subsubsection{Completeness of Galactic DCEPs}

Given their importance, it is useful to analyse in more detail the case of Galactic DCEPs. Indeed, the OGLE survey only covers the southern sky. 
In particular, considering the catalogue of Galactic DCEPs maintained by \citet{Piet2021}, excluding the OGLE catalogue, we detected 23 further  DCEPs missing in the \sos\ list. Among these, 7 objects, including the bright stars NSV\,24859, V890\,Ara, and V901\,Mon, were not passed to the \sos\ pipeline by the general classifier. Among the remaining 16 stars, for five we calculated the wrong period, while for the remaining 11, the period was correct. In all the cases, except for two stars, the \texttt{lc\_quality\_flag\_g} was lower than 2, meaning that the quality of the data was very poor or that the cross-match was wrong due to crowding or confusion.  Among the missing objects, we have Polaris and $\beta$ Dor, which are simply too bright for \gaia\ to obtain reliable parallaxes and were discarded by the pipeline. Additional "famous" missing stars are V348\,Cas; V458\,Sct. 

Overall, considering also the OGLE stars, 151 Galactic DCEPs from the \citet{Piet2021} are missing in our DR4 catalogue, meaning that its completeness is at least 96\%. Indeed, the \citet{Piet2021} catalogue is not completely pure. Among the 16 objects that we devised as clear binary stars in the revised classification presented here, eight \footnote{The stars OGLE-GD-CEP-0307, 
OGLE-GD-CEP-1406, 
OGLE-GD-CEP-0738, 
OGLE-GD-CEP-1770, 
OGLE-BLG-CEP-135, 
OGLE-GD-CEP-0144, 
OGLE-GD-CEP-1628, and
OGLE-GD-CEP-1194}
were classified as DCEP\_1O in the \citet{Piet2021} catalogue; therefore, considering that some of the missing objects were not considered or rejected by the general classification or by the \sos\ pipeline because they were binary stars, it is likely that our completeness is higher than 96\%. 
In addition, it is important to remark that, as shown in Table~\ref{tab:classificationSummary}, the present inventory of Galactic DCEPs exceeds 4200 units, and is therefore to be considered the most complete catalogue of Galactic DCEPs to date.

\subsubsection{Comparison with OGLE classification}
\label{sect:ogle_comparison}

To evaluate the classification accuracy of our assigned labels relative to the literature, we constructed confusion matrices for the 12\,574 cross-matched sources (Fig.~\ref{fig:confusion_matrices}). To ensure a consistent comparison across the different naming conventions of the two datasets, all multi-mode pulsators (e.g. F1O, 1O2O) were grouped into a single \texttt{DCEP\_MULTI} class.

The matrices in Fig.~\ref{fig:confusion_matrices} are row-normalised along the OGLE true classification axis to illustrate the recall (completeness) for each stellar class. We find excellent overall agreement along the diagonal across all three regions, with completeness exceeding 97\% for the dominant DCEP sub-types. Conversely, evaluating the column-normalised values yields an equally high classification purity (precision) for the major classes, confirming that misclassification rates into our candidate samples remain minimal.

\subsection{Validation of RV data}
\label{sect:rvValidation}

To assess the consistency of the \sos\ measurements, we performed a direct comparison between our RV mean values and the corresponding velocities derived from the main spectroscopic pipeline (catalogue \texttt{all\_source\_rvs}). It is worth noting that the latter are based on the same time series we used but adopted completely different outlier removal and averaging algorithms. 

Figure \ref{fig:rvValidation} illustrates this comparison. The top panel presents the full, unfiltered dataset, which exhibits a noticeable number of outliers that deviate significantly from the 1:1 relationship. To quantify the spread, we calculated the MAD, scaled to match the standard normal distribution ($\sigma \approx 1.4826 \times \text{MAD}$). For the complete sample of 3743 objects, we find a robust dispersion of $\sigma = 4.8 \text{ km s}^{-1}$, with 483 sources (13\%) falling beyond the $3\sigma$ threshold.

The bottom panel demonstrates the efficacy of our quality cuts. When filtering the sample to include only the "consolidated sources"—those that explicitly satisfy the radial-velocity quality constraints (\texttt{eligibility\_flag\_rv = True})—the dataset is reduced to 798 highly reliable objects\footnote{Note that in Sect.~\ref{sect:consolidated} we reported 838 Cepheids with consolidated RV. The present value of 798 reports the consolidated objects in common with the \texttt{all\_source\_rvs} table.}. The robust dispersion for this consolidated sample narrows to $\sigma = 3.1 \text{ km s}^{-1}$, and the number of $>3\sigma$ extreme outliers drops to just 16 objects (2\%). This tight correlation strongly validates the goodness of our quality flags in weeding out spurious and problematic RV measurements.

Furthermore, to test the epoch RV data, we compared the \gaia\ DR4 RV curves for a series of known DCEPs with recent accurate RV data from the VELOCE project \citep[VELOcities of CEpheids,][]{Anderson2024A&A...686A.177A}. 
Figure~\ref{fig:comparisonWithVeloce} shows such a comparison for a sample of nine well-known DCEPs. The agreement is excellent for almost all the stars (note that no shifts have been applied to the \gaia\ DR4 data to match the literature), demonstrating the excellent quality even of \gaia\ DR4 epoch data.

\subsection{Validation of DCEPs metallicities}
\label{sect:metallicityValidation}

To validate the \sos\ Cepheid metallicities, we selected a subsample of DCEPs having homogeneous abundances from high-resolution spectroscopy \citep[][]{Trentin2026}. Although part of these data, (about 40\%), have been used to calibrate the \sos\ photometric relation, this comparison is useful because the validating sample is homogeneous and spans a large metallicity range. 
Figure~\ref{fig:metallicityComparison} presents this comparison, with blue symbols denoting the aforementioned 40\% calibration targets and red symbols indicating the non-calibration sample.
A linear regression has been obtained by using a robust median-based reduced major axis (Robust RMA) approach, omitting the individual measurement errors to focus purely on the structural relation of the distributions.

The line was forced to intersect the bivariate median of the sample, while the slope was determined by the ratio of the robust spreads of the two samples, parameterised by their scale-normalised MAD \citep{Rousseeuw1993}. The parameters were calculated analytically as
\begin{equation}
    a = \mathrm{sign}(r) \times \frac{\mathrm{MAD}(y)}{\mathrm{MAD}(x)} \quad \mathrm{and} \quad b = \mathrm{Med}(y) - a \times \mathrm{Med}(x)
,\end{equation}
where $r$ is the Pearson correlation coefficient determining the sign of the slope.

To rigorously estimate the $1\sigma$ uncertainties on the transformation parameters, we performed a non-parametric bootstrap resampling of the data using $N=10,000$ iterations \citep{Efron1979}. The final calibrated relationship is
\begin{equation}
    \mathrm{[Fe/H]}_{T26} = (1.367 \pm 0.141) \times \mathrm{[Fe/H]}_{SOS} + (0.025 \pm 0.041)
\label{eq:metallicityCorrection}
.\end{equation}
This relation yields a root-mean-square (RMS) residual of $0.293$ dex while structurally preserving the exact spread of the reference literature sample.
Equation~\ref{eq:metallicityCorrection} gives the correction needed to the photometric metallicities to be able to reproduce the full abundance span shown by Galactic DCEPs. 

\subsection{Binarity analysis validation}
\label{sec:binarity_validation}
The \sos\ \texttt{Cep\&RRL} pipeline identified and processed a total sample of 73 sources exhibiting signatures of binarity. For 46 of these sources, the pipeline provides a preliminary indication of binarity based solely on the detection of a significant linear trend in the $RV$ residuals after subtracting the Fourier pulsational model. For the remaining 27 sources, the code was able to compute a full orbital fit, yielding estimates and associated uncertainties for the five fundamental orbital parameters: orbital period ($P_{\text{orb}}$), eccentricity ($e$), epoch of periastron passage ($T_0$), velocity semi-amplitude ($K$), and argument of periastron ($\omega$). Regarding the last parameter, we caution the reader about its interpretation and its related uncertainty for nearly circular orbits. As discussed in Sect.~\ref{subsec:veloce_comparison}, $\omega$ becomes mathematically undefined as the eccentricity approaches zero. However, the automated pipeline still processes these cases and may report a formal value for $\omega$ along with a small uncertainty, as can be seen for some sources in the \texttt{vari\_cepheid} table. Users of this catalogue are advised that whenever the derived eccentricity is very small and poorly determined, the quoted values for $\omega$ and its formal uncertainty lack physical significance and should not be used for any further scientific analysis.

\subsubsection{Comparison with the VELOCE survey}
\label{subsec:veloce_comparison}
\begin{figure}[!ht]
    \centering
    \includegraphics[width=\columnwidth]{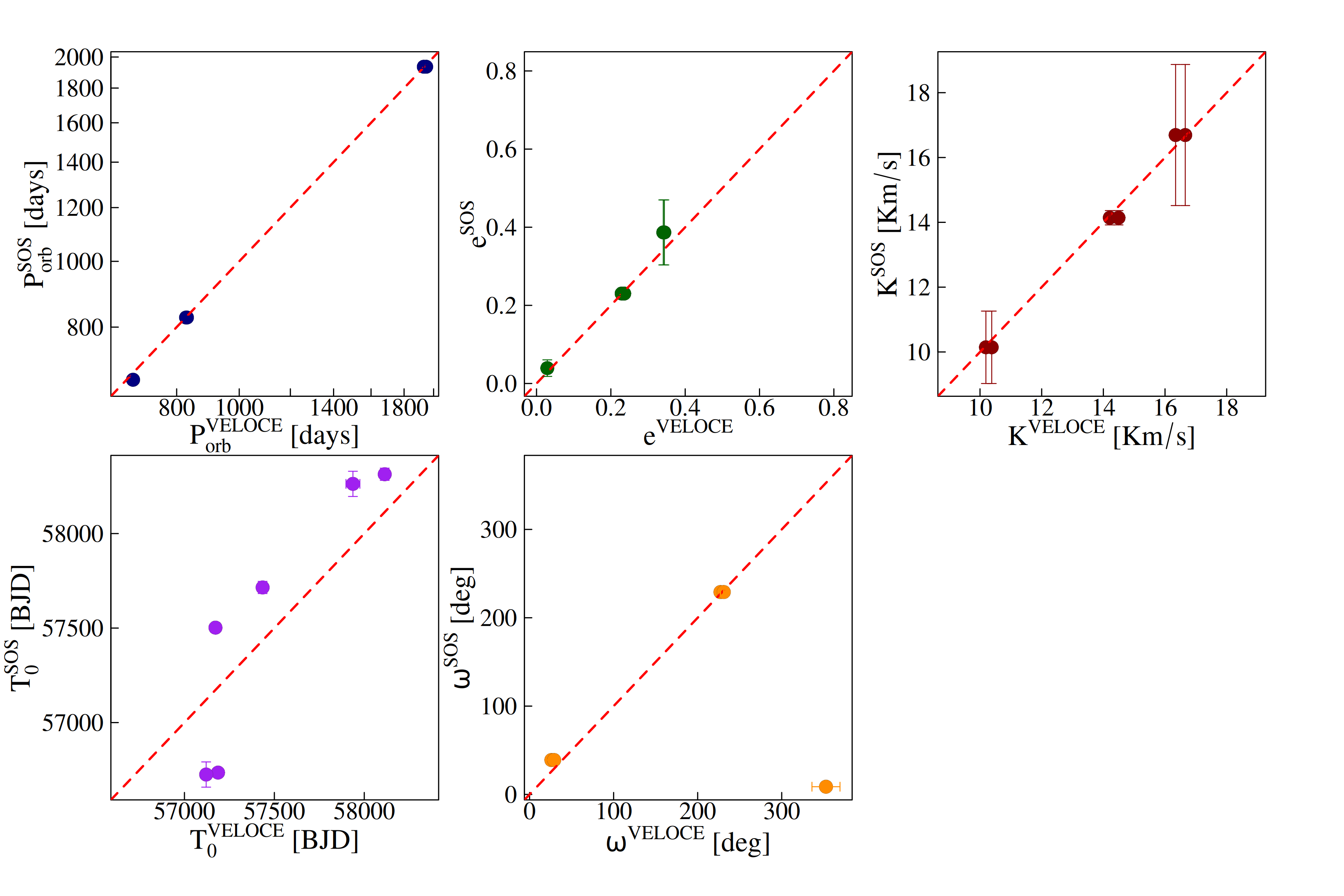}
    \caption{Comparison between the orbital parameters derived by the \texttt{SOS} pipeline ($y$-axis) and the corresponding values published by the VELOCE survey \citep{Anderson2024A&A...686A.177A} ($x$-axis) for the six DCEPs in common. The individual panels show: orbital period (\textit{top left}), orbital eccentricity (\textit{top centre}), RV semi-amplitude (\textit{top right}), epoch of periastron passage (\textit{bottom left}), and argument of periastron. The dashed red line in each panel indicates the 1:1 identity line.}
    \label{fig:sos_vs_veloce}
\end{figure}

To validate the binarity detection efficiency and the accuracy of the derived orbital parameters, we performed a cross-match of our results with the independent high-precision RV catalogue published by the VELOCE project \citep{Anderson2024A&A...686A.177A}. Among the 46 targets flagged by our pipeline as binary candidates based on residual trend analysis alone, only 3 stars overlap with the VELOCE survey dataset (DR4\,5506374096132016512, DR4\,5877460679352962048, and DR4\,459035766618689280). For the subset of 27 stars with full orbital solutions, the cross-match yielded 6 targets in common with complete orbital solutions available in both datasets. 
Figure~\ref{fig:sos_vs_veloce} illustrates the direct comparison between the orbital parameters derived by our pipeline ($y$-axis) and those published by the VELOCE survey ($x$-axis) for these 6 overlapping DCEPs.

\begin{itemize}
    \item Orbital period: The top-left panel shows near-perfect consistency along the $1:1$ identity line over the entire range of periods explored (from $\sim 200$ to $\sim 2000$ days).
    
    \item Eccentricity and semi-amplitude: As shown in the top-centre and top-right panels, both $e$ and $K$ agree well with the VELOCE reference values. The estimated velocity semi-amplitudes span the range between $10$ and $17~\text{km s}^{-1}$, with differences well within the associated $1\sigma$ error bars.
    
    \item Periastron passage epoch: Unlike $P_{\text{orb}}$, $e$, and $K$, the derived $T_0$ values (bottom-left panel) display noticeable scatter around the identity line. This scatter can be primarily attributed to the uncertainties in aligning the periastron passage epochs between the two datasets.
    
\item Argument of periastron: For most targets, $\omega$ shows tight agreement along the identity line. This single outlier ($\omega^{\text{SOS}} \approx 8.8^\circ$ vs. $\omega^{\text{VELOCE}} \approx 352.7^\circ$) corresponds precisely to the target with a nearly circular orbit ($e^{\text{SOS}} \approx 0.039$, $e^{\text{VELOCE}} \approx 0.029$). For such low-eccentricity systems ($e \to 0$), $\omega$ becomes ill-defined, and the small discrepancy simply reflects the inherent $360^\circ$ ($2\pi$) periodicity of the parameter.
\end{itemize}
Overall, this comparison confirms the robustness and accuracy of the \texttt{SOS} binarity pipeline in recovering the orbital properties of binary Cepheids from $RV$ time-series observations. The availability of an additional five years of data in the next \gaia\ data release will allow us to measure larger orbital periods and to reduce significantly the errors on the orbital parameters.

\begin{figure}
\centering
\includegraphics[width=\columnwidth]{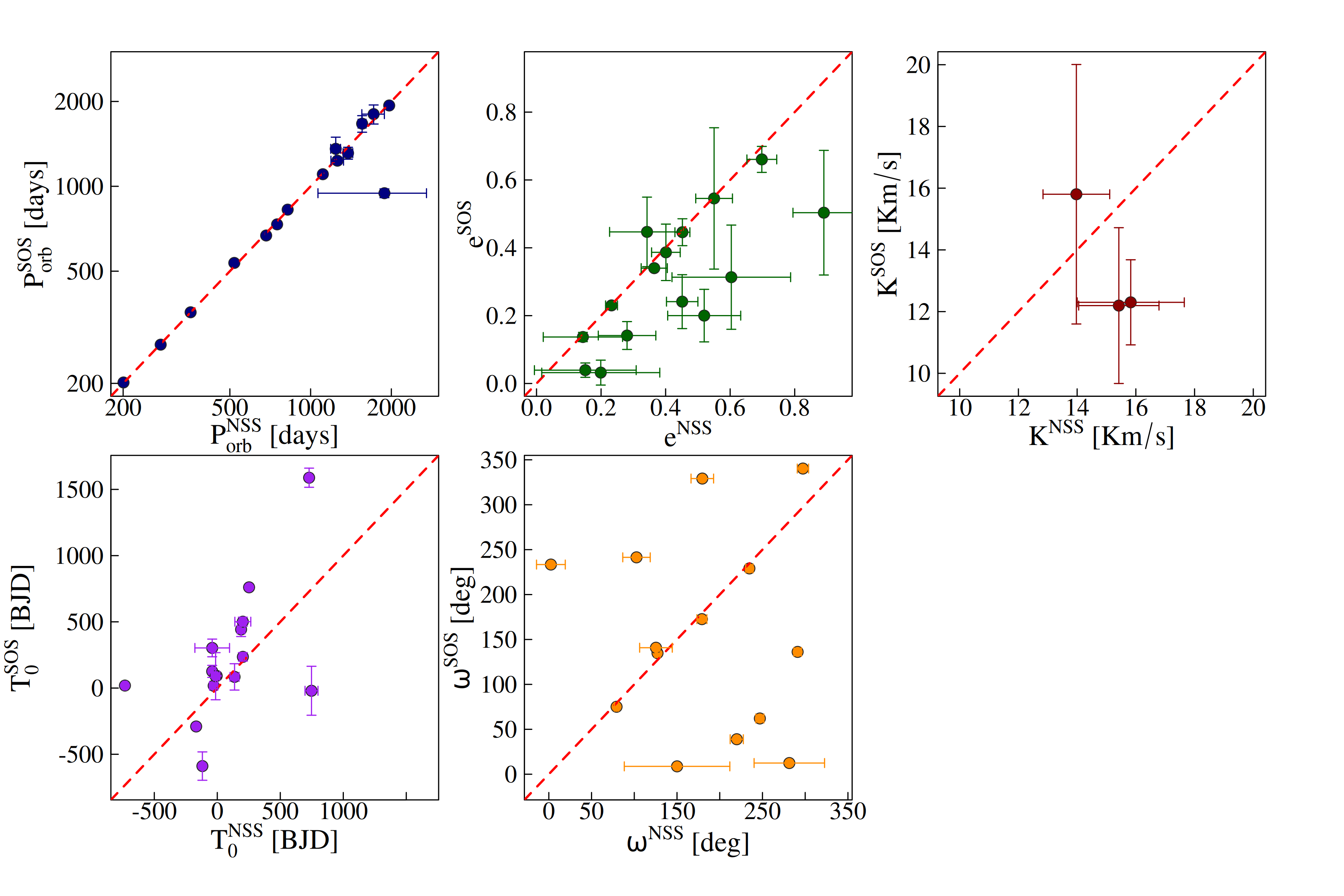}
\caption{Comparison of the orbital parameters derived by the SOS pipeline ($y$-axis) with those published in the Gaia DR4 Non-Single Stars (NSS) catalogue ($x$-axis) for the cross-matched sample of candidate binary Cepheids. \textit{From top left to bottom right}: Orbital period, eccentricity, semi-amplitude of RV, periastron passage time, and argument of periastron. Dashed red lines represent the 1:1 identity line.}
\label{fig:sos_vs_nss_comparison}
\end{figure}

\subsubsection{Comparison with Gaia DR4 NSS two-body orbital solutions}
\label{subsec:sos_vs_nss_two}
To evaluate the reliability and performance of our fitting pipeline, we cross-matched the binary Cepheid candidates identified by the SOS pipeline with the official Gaia DR4 Non-Single Stars (NSS) catalogue, specifically restricting our comparison to the two-body orbital solutions (see Arenou et al., in prep.). To ensure that intrinsic pulsational variability was not misidentified as orbital motion, we filtered out sources where the reported NSS orbital period matched the primary pulsational period within a 5\% threshold.

Figure~\ref{fig:sos_vs_nss_comparison} illustrates the direct comparison between the orbital parameters estimated by the SOS pipeline ($y$-axis) and those published in the Gaia DR4 NSS Two-Body catalogue ($x$-axis) for the cross-matched sample consisting of 19 sources, of which only 15 have mutual orbital parameters, since the SOS pipeline could not derive an orbital solution for the remaining 4.

Overall, the two independent orbital derivations show general agreement across the main parameters, supporting the validity of our joint pulsation-orbital modelling scheme, albeit with noticeable parameter-dependent scatter and systematics.
Specifically:
\begin{itemize}
    \item Orbital period: As shown in the top-left panel, the derived orbital periods show a clear alignment along the identity line over a broad range (spanning from $\sim 200$~days up to $\sim 2000$~days). Dispersions increase primarily at the longest periods, where the total time baseline of the Gaia RV observations becomes comparable to $P_{\rm orb}$.
    
    \item Eccentricity: While the orbital eccentricities (top-middle panel) roughly follow the overall diagonal trend, a systematic difference is apparent. The SOS pipeline tends to underestimate $e$ compared to the Gaia DR4 NSS values across several systems.
    
    \item RV semi-amplitude: The semi-amplitudes (top-right panel) cluster around the diagonal relation, although the limited number of common points displays substantial error bars.
    
    \item Periastron passage time: The periastron passage epoch (bottom-left panel), converted to BJD and aligned to the same orbital cycle, demonstrates moderate consistency between the two pipelines, with residual differences reflecting the intrinsic phase uncertainties of the fitted orbits.
    
\item Argument of periastron: the comparison displays a wide scatter across the entire $0^\circ$--$360^\circ$ domain, showing no clear clustering along the $1:1$ identity line. 
A detailed analysis of the underlying orbital solutions reveals two main drivers for this behaviour. First, we observe a strong correlation with the eccentricity: the vast majority of sources showing a large discrepancy in $\omega$ are those where the automated pipelines converged on notably different eccentricities. When the derived eccentricities are consistent, the agreement on $\omega$ is generally excellent. Second, the few highly scattered sources that do share similar eccentricities are affected by a 180° degeneracy, where the two algorithms converged on symmetric local minima for $\omega$, compensating for the shift through the time of periastron passage.

\end{itemize}

\subsubsection{New SOS binaries}
Remarkably, our cross-match analysis identified 30 candidate binary Cepheids that are uniquely characterised by the SOS pipeline and are absent from external compilations such as the VELOCE project \citep[][]{Anderson2024A&A...686A.177A} and the list by \citet{Szabados2003_XXX}. While these sources lack genuine orbital solutions in the Gaia DR4 \texttt{nss\_two\_body\_orbit} table, a subset of them (highlighted with a note in Table~\ref{tab:sos_exclusive_binaries}) is actually present in the NSS results. However, for these specific cases, the NSS pipeline provides a solution where the orbital period coincides with the pulsational period. In contrast, our SOS pipeline successfully disentangles the two effects, providing the true orbital parameters. Among these 30 exclusive SOS binaries, 12 systems yield full, converged Keplerian orbital solutions, whereas 18 sources are flagged based on significant long-term linear trends in their RV residuals. The main properties and derived orbital parameters of these newly identified binary candidates are listed in Table~\ref{tab:sos_exclusive_binaries}.

\section{Conclusions}
\label{sec:conclusions}

In this paper, we have presented the Gaia DR4 catalogue of Cepheid variables, processed and validated through the SOS \texttt{Cep\&RRL} pipeline. Building upon the groundwork of previous Gaia data releases, the DR4 processing benefits from an extended baseline of 66 months of observations. This has allowed for a significant increase in the number of observational epochs per source, averaging $\sim$84 in the $G$ band, and enabling more robust light and RV curve modelling across the MW and LG galaxies.

We introduced several key upgrades to the \sos\ pipeline for DR4. A new spatial subregion was defined for the NGC\,6822 dwarf galaxy. We derived updated empirical PW relations for the MCs, now specifically incorporating second-overtone DCEPs. For the Milky Way sample, we calibrated a new PC relation to independently estimate the interstellar absorption in the $G$ band. Furthermore, the DR4 pipeline features a dedicated binarity analysis module that leverages the RV time series to identify trends and solve for full Keplerian orbits, successfully identifying 73 binary candidates, including 30 newly discovered systems absent from external catalogues. Finally, we updated the empirical multivariate relations based on light-curve Fourier parameters to estimate photometric metallicities for fundamental and first-overtone DCEPs.

Following the automated pipeline processing, an extensive visual inspection and frequency re-analysis were conducted to refine the classification. After removing binary, RR Lyrae, and artefact contaminants, the final validated DR4 catalogue comprises 19\,309 Cepheids. This includes a robust sample of 1095 multi-mode pulsators characterised through dedicated frequency analysis. The distribution of the final sample reflects the known populations of the LG, with massive concentrations in the LMC and SMC, and a broad distribution of DCEPs, T2CEPs, and ACEPs across the MW's disc, bulge, and halo.

The quality of our catalogue was validated against the high-quality  OGLE-IV survey. Our spatial cross-match demonstrates high completeness, recovering $\sim$91\% and $\sim$96\% of the OGLE Cepheid populations in the MW and MCs, respectively. The resulting confusion matrices confirm an excellent classification purity, particularly for DCEPs. Furthermore, comparisons of our RVs and orbital parameters against the high-resolution VELOCE survey confirm the reliability of the Gaia RV time series and the accuracy of our binarity module. 

The Gaia DR4 Cepheid catalogue provides an unprecedented, homogeneous, all-sky dataset of photometric and RV properties. We expect these data to serve as a fundamental resource for calibrating the extragalactic distance scale, mapping the 3D structure of the MW, and constraining stellar pulsation and evolution models.

\section*{Data availability}
Tables~\ref{tab:multimode}, \ref{tab:reclassification}, \ref{tab:doubleMembership}, and \ref{tab:extragalactic} are only available in electronic form at the CDS via anonymous ftp to cdsarc.u-strasbg.fr (130.79.128.5) or via http://cdsweb.u-strasbg.fr/cgi-bin/qcat?J/A+A/.

\begin{acknowledgements}
We warmly thank our anonymous Referee for the prompt review of the manuscript and for the competent comments which helped us to improve our work.
This work presents results from the European Space Agency (ESA) space mission {\it Gaia}. {\it Gaia} data are being processed by the {\it Gaia} Data Processing and Analysis Consortium (DPAC). Funding for the DPAC is provided by national institutions, in particular the institutions participating in the {\it Gaia} Multilateral Agreement (MLA). The {\it Gaia} mission website is \url{https://www.cosmos.esa.int/gaia}. The {\it Gaia} archive website is \url{https://archives.esac.esa.int/gaia}. The detailed list of acknowledgements for the {\it Gaia} mission and data processing can be found in Gaia Collaboration, Brown et al., in prep. and at \url{https://gea.esac.esa.int/archive/documentation/GDR4/Miscellaneous/sec_acknowl}. Instructions for how to acknowledge the use of {\it Gaia} data are given at \url{https://www.cosmos.esa.int/web/gaia-users/credits}.
In particular, the Italian participation in DPAC has been supported by Istituto Nazionale di Astrofisica (INAF) and the Agenzia Spaziale Italiana (ASI) through grants 
I/037/08/0,  I/058/10/0,  2014-025-R.0, 2014-025-R.1.2015, 2018-24-HH.0 and 2025-10-HH.0 (PI M.G. Lattanzi), and grant 2025-10-HH.0 (PI M.G. Lattanzi to June 2026; PI R. Drimmel from June 2026 on) to INAF.
This research made use of TOPCAT \citep{2005ASPC..347...29T} for tabular data analysis and visualisation. We acknowledge the use of AI Gemini 3.1Pro to assist in writing introductory Python scripts for data visualisation. All resulting plots, underlying data, and code logic were manually reviewed, verified, and cross-checked by the authors to ensure scientific accuracy.
\end{acknowledgements}

\bibliographystyle{aa} 
\bibliography{myBib}

\begin{appendix}

\section{Supplementary figures and tables}
\label{sec:supp_figures_tables}
This appendix contains supplementary figures and tables that were not included in the main text because they were too large or to avoid interrupting the flow of the text with too many figures and tables.

\begin{figure}[ht!]
   \centering
   \includegraphics[angle=0,width=0.9\columnwidth]{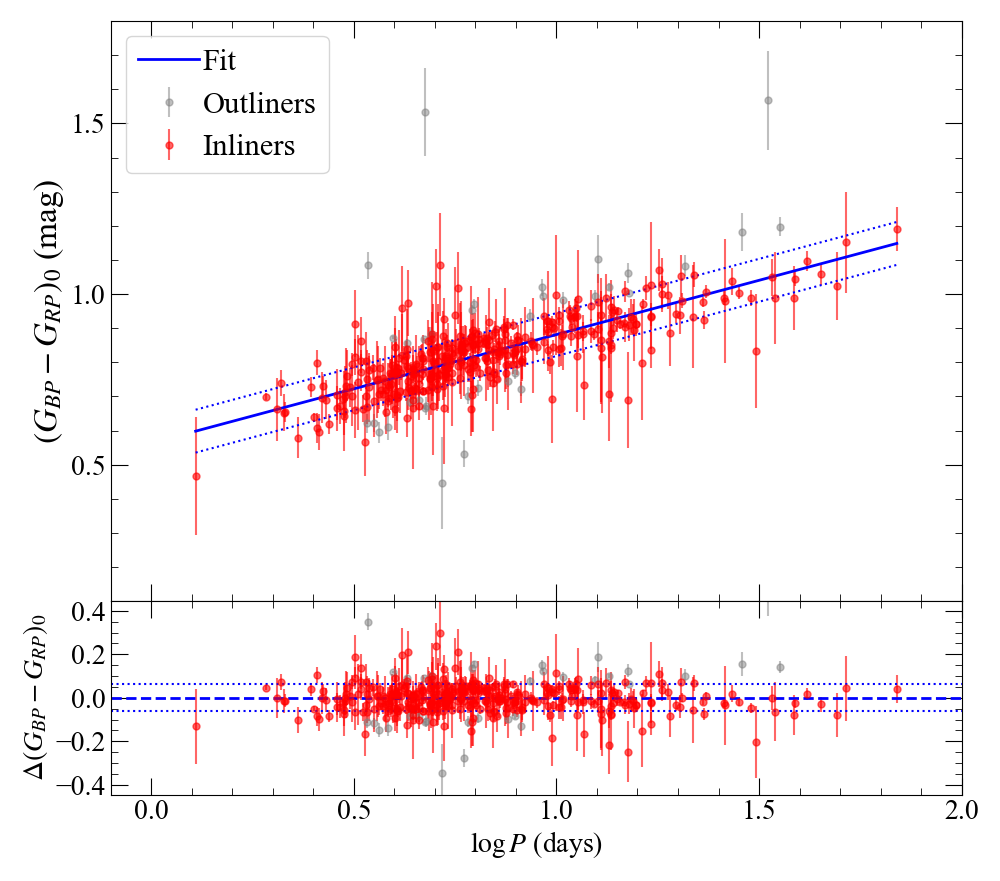}
      \caption{\textit{Top}: Period-colour relation calibration for the MW DCEPs. The red and grey dots show the objects adopted and rejected by the fitting procedure. The solid blue line is the fit to the data; the thin dotted blue lines represent $\pm 1 \sigma$. \textit{Bottom}: Same but for the residuals of the fit.  
        }
         \label{fig:reddening}
\end{figure}

\begin{figure}[ht!]
    \centering
    \includegraphics[width=\columnwidth]{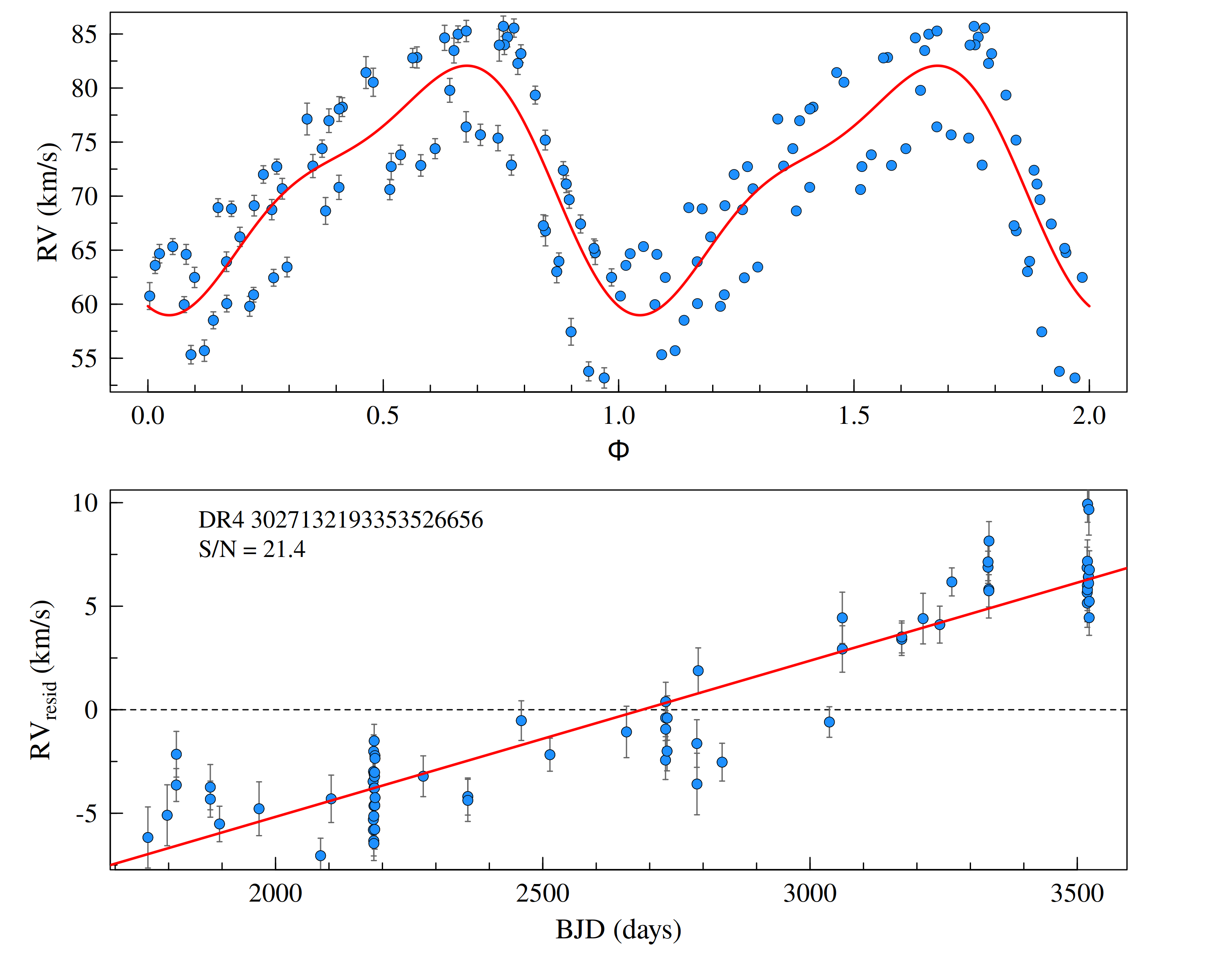}
    \caption{Linear trend analysis on the RV residuals for the \gaia\ source DR4\,3027132193353526656. \textit{Top}: Observed RV time series (blue points with error bars) folded on the pulsation phase $\Phi$ and plotted over two cycles, together with the best-fit truncated Fourier model (red line).  \textit{Bottom}: Residuals of the RV ($\text{RV}_{\text{resid}}$) around the Fourier model plotted against time in $\text{BJD} - 2455197.5\text{ d}$. The red solid line indicates the standard linear fit showing a clear long-term trend with an S/N = 21.4. }
    \label{fig:Trend_3027132193353526656}
\end{figure}

\begin{figure}[ht!]
   \centering
   \vbox{
   \hbox{
      \includegraphics[width=0.48\columnwidth]{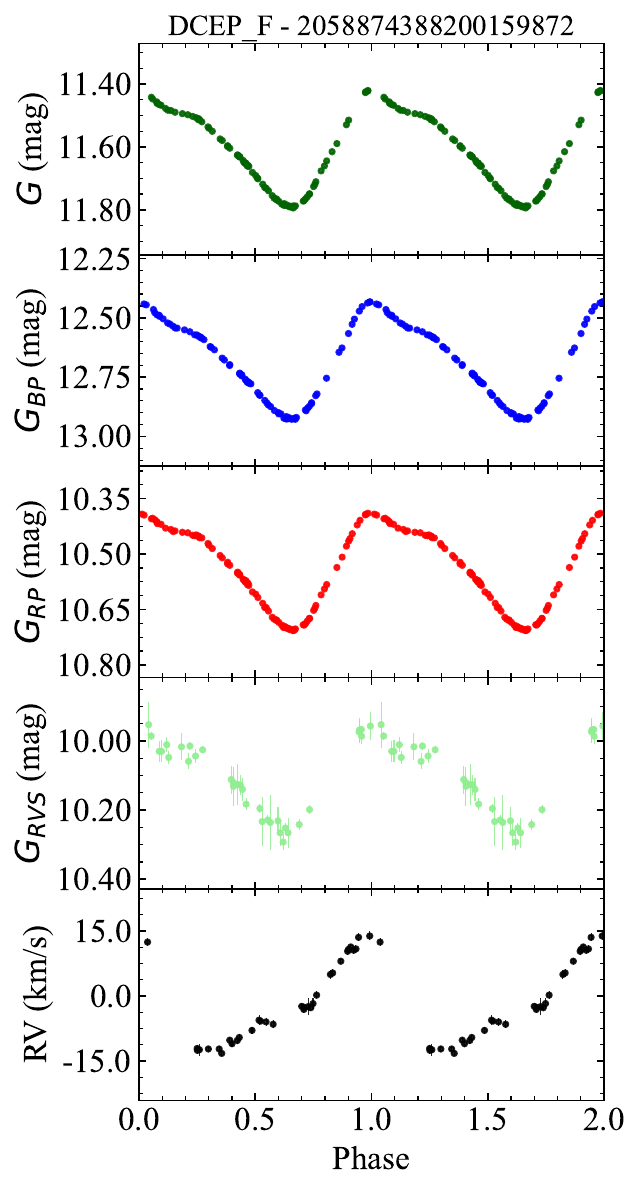}
      \includegraphics[width=0.48\columnwidth]{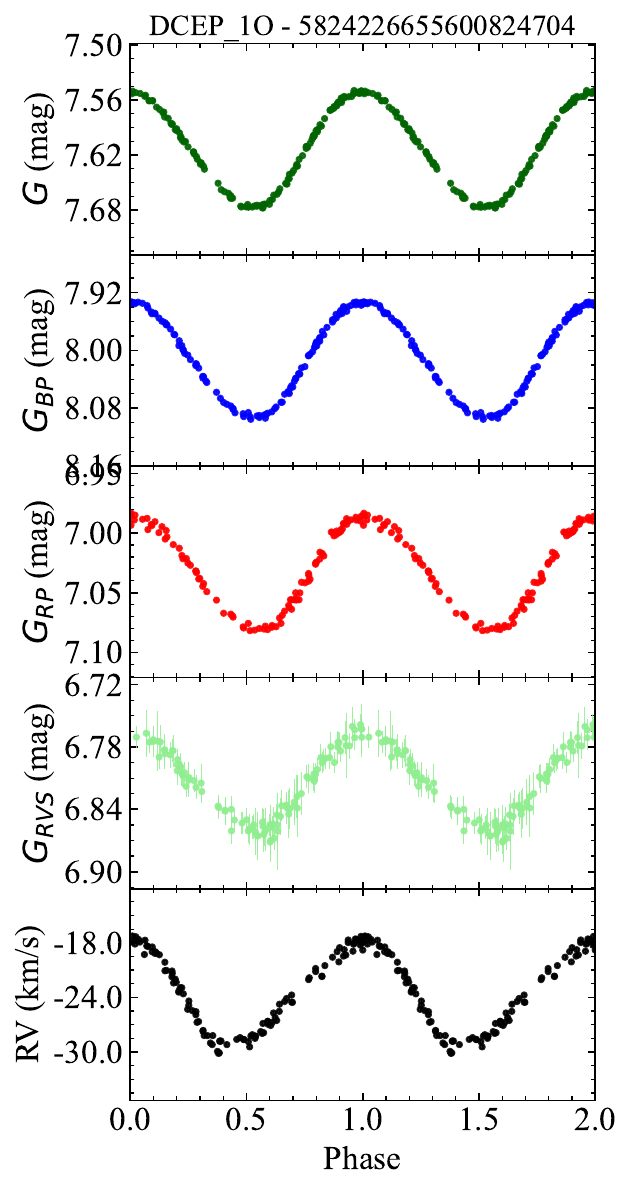}
      }
      \hbox{
      \includegraphics[width=0.48\columnwidth]{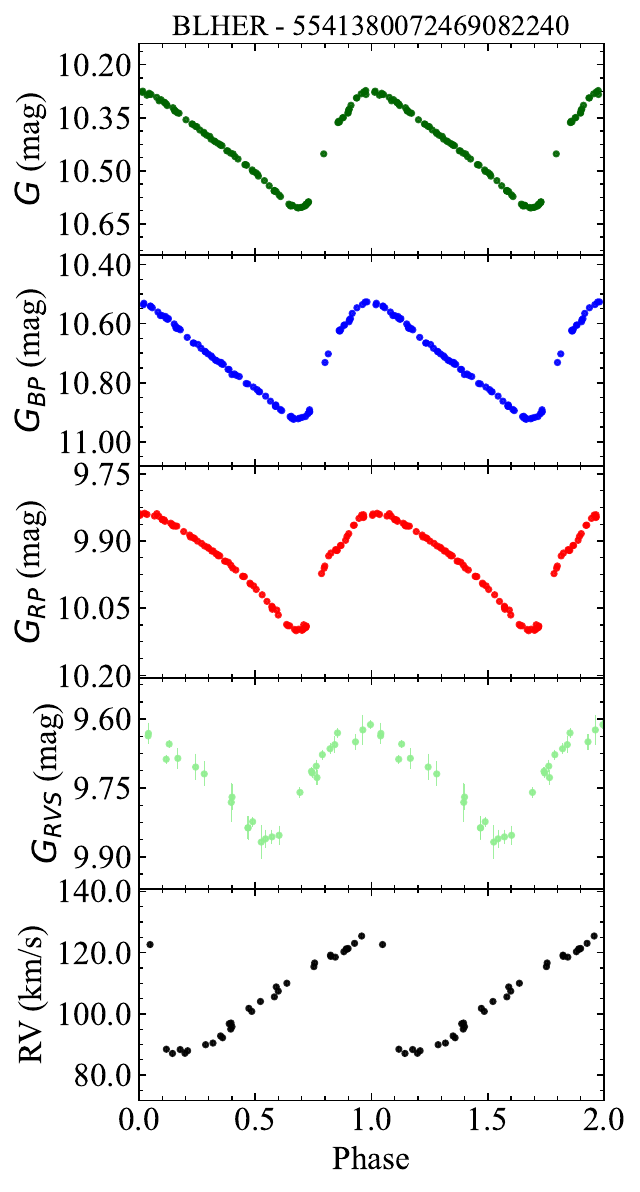}
      \includegraphics[width=0.48\columnwidth]{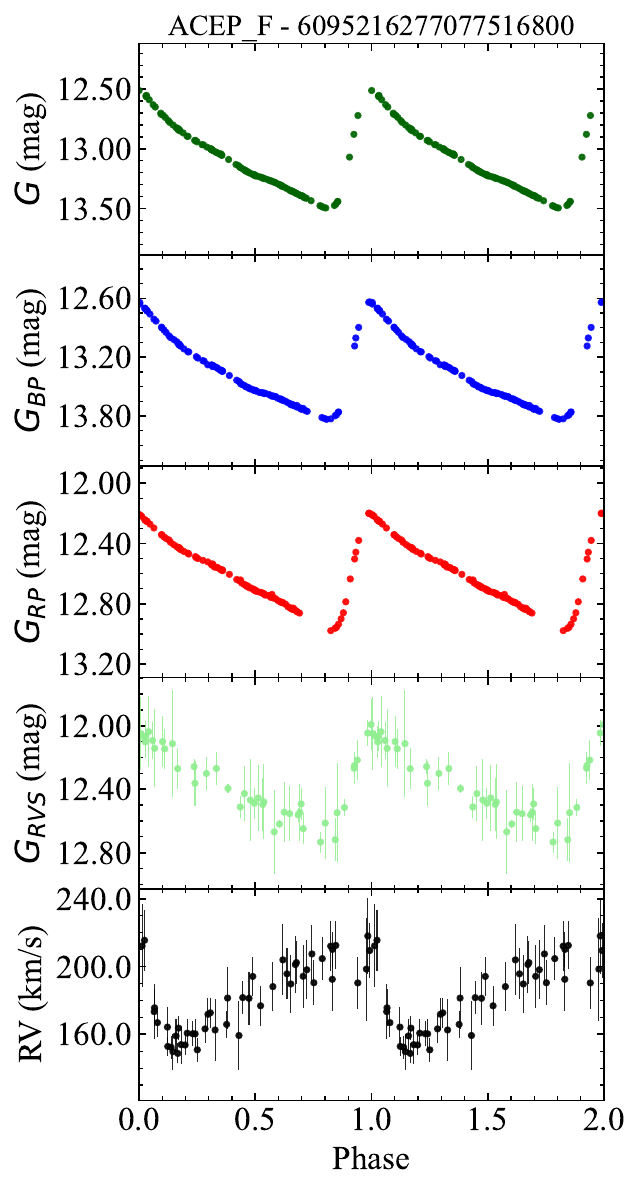}
            }
    }
    \caption{Examples of light curves in the \gaia\ four photometric bands and RV.}
    \label{fig:lightCurves}
\end{figure}

\begin{figure}[ht!]
   \centering
      \includegraphics[width=0.9\columnwidth]{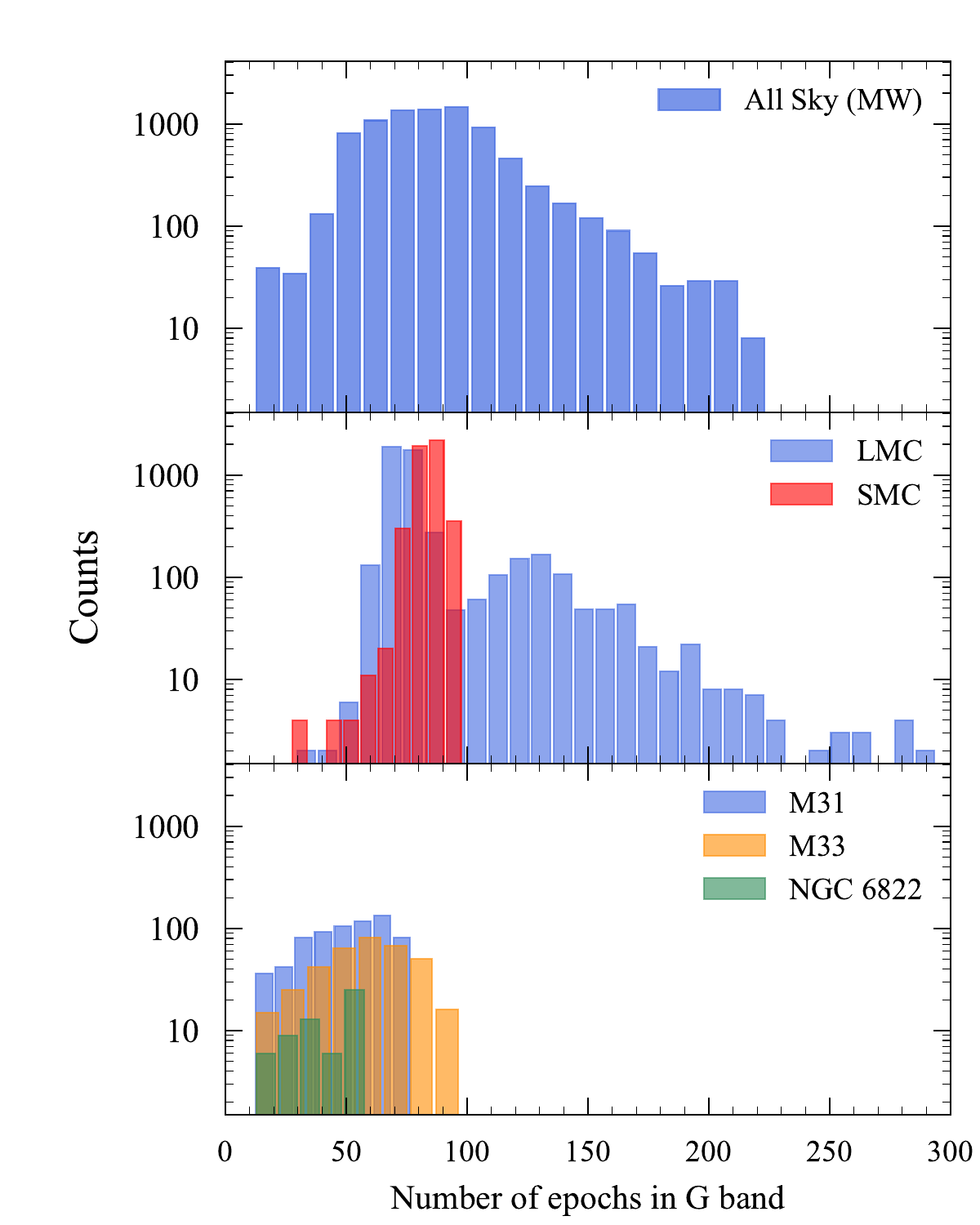}
            \caption{Number of epochs in the $G$-band time series. The different panels show the data for the different subsamples corresponding to the six regions of the sky defined in Sect.~\ref{sect:changes}. }
         \label{fig:nEpochs}
\end{figure}

\begin{figure}[ht!]
   \centering
   \includegraphics[width=\columnwidth]{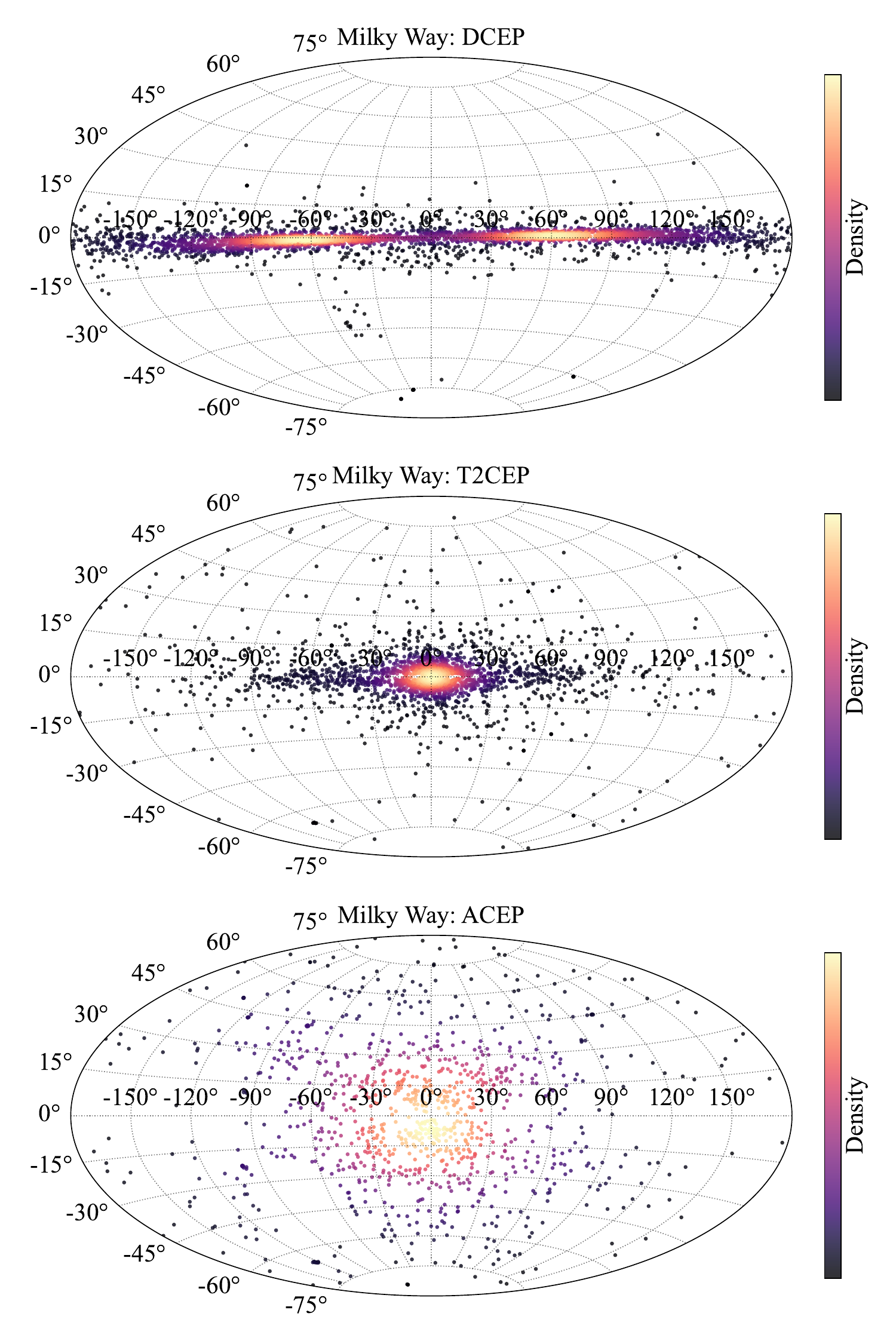}
      \caption{Map in Galactic coordinates of the different Cepheid types in the MW. The objects are colour-coded according to their density.}
         \label{fig:aitoffMapMW}
\end{figure}

\begin{figure}[ht!]
   \centering
   \includegraphics[width=\columnwidth]{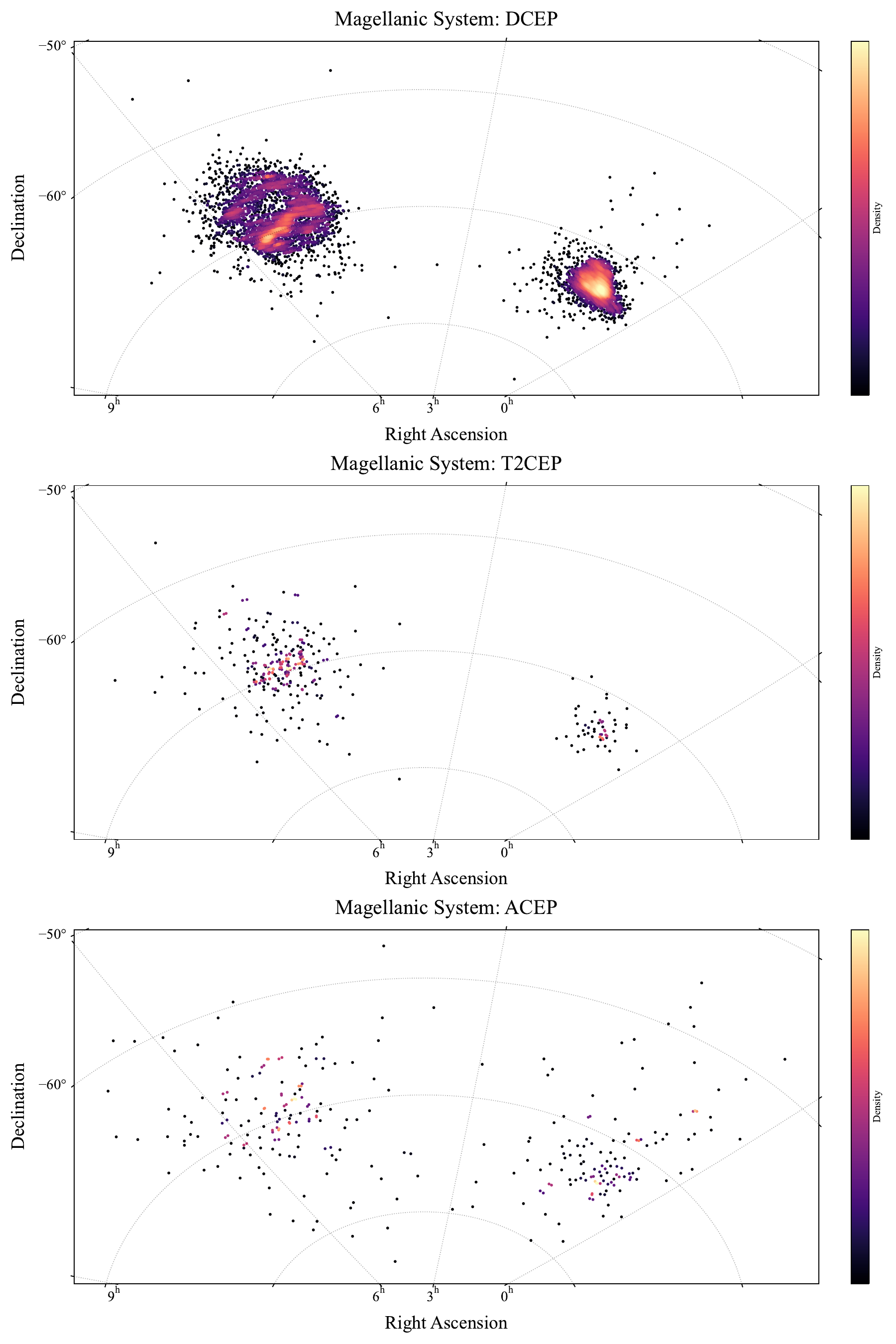}
      \caption{Map of the different Cepheid types in the MCs. The objects are colour-coded according to their density.}
         \label{fig:aitoffMapMCs}
\end{figure}

\begin{figure}[ht!]
   \centering
   \includegraphics[width=0.9\columnwidth]{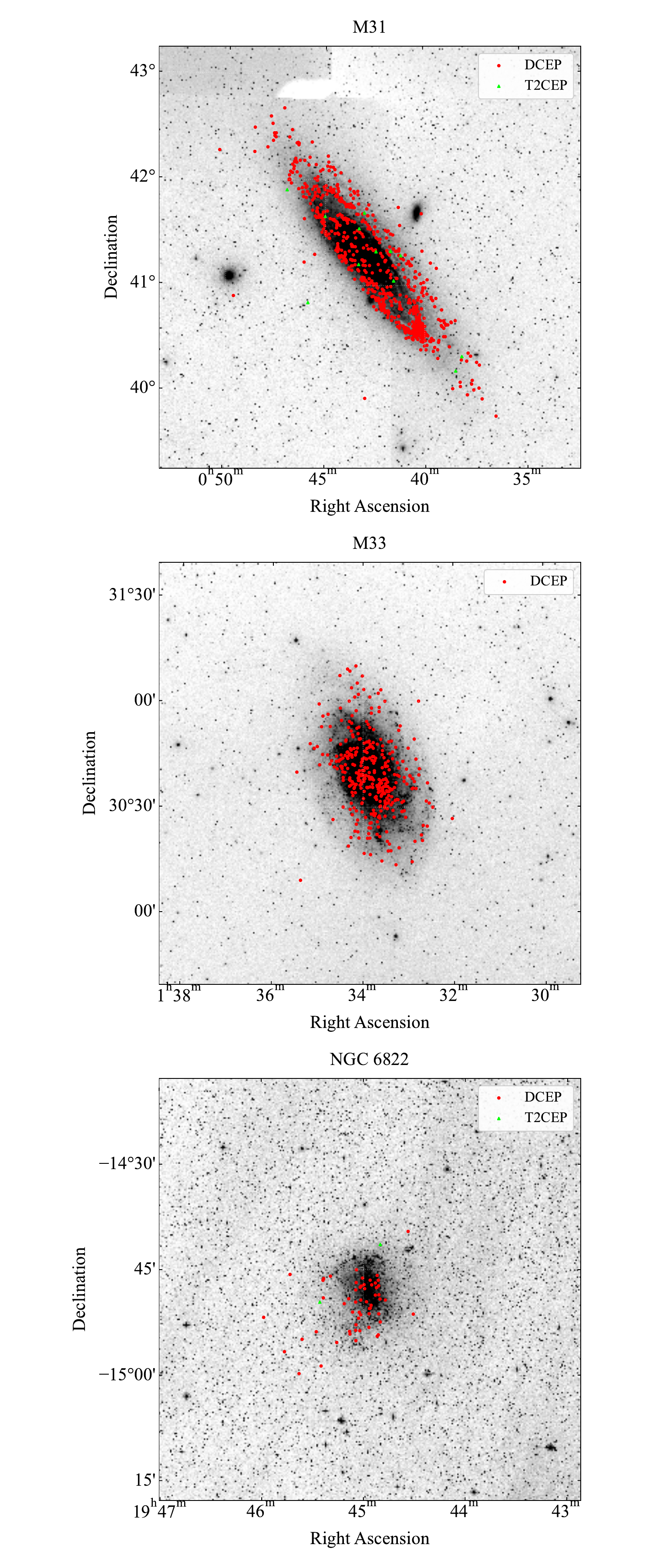}
      \caption{Map of the DCEPs and T2CEPs in M31 (\textit{top}), M33 (\textit{middle}), and NGC\,6822 (\textit{bottom}) overlaid on images of each galaxy as they appear on the sky. The DCEPs are in red, and T2CEPs (RVTAU class) in green.  
              }
         \label{fig:aitoffMapM31M33}
\end{figure}

\begin{figure}[ht!]
   \centering
         \includegraphics[width=0.9\columnwidth]{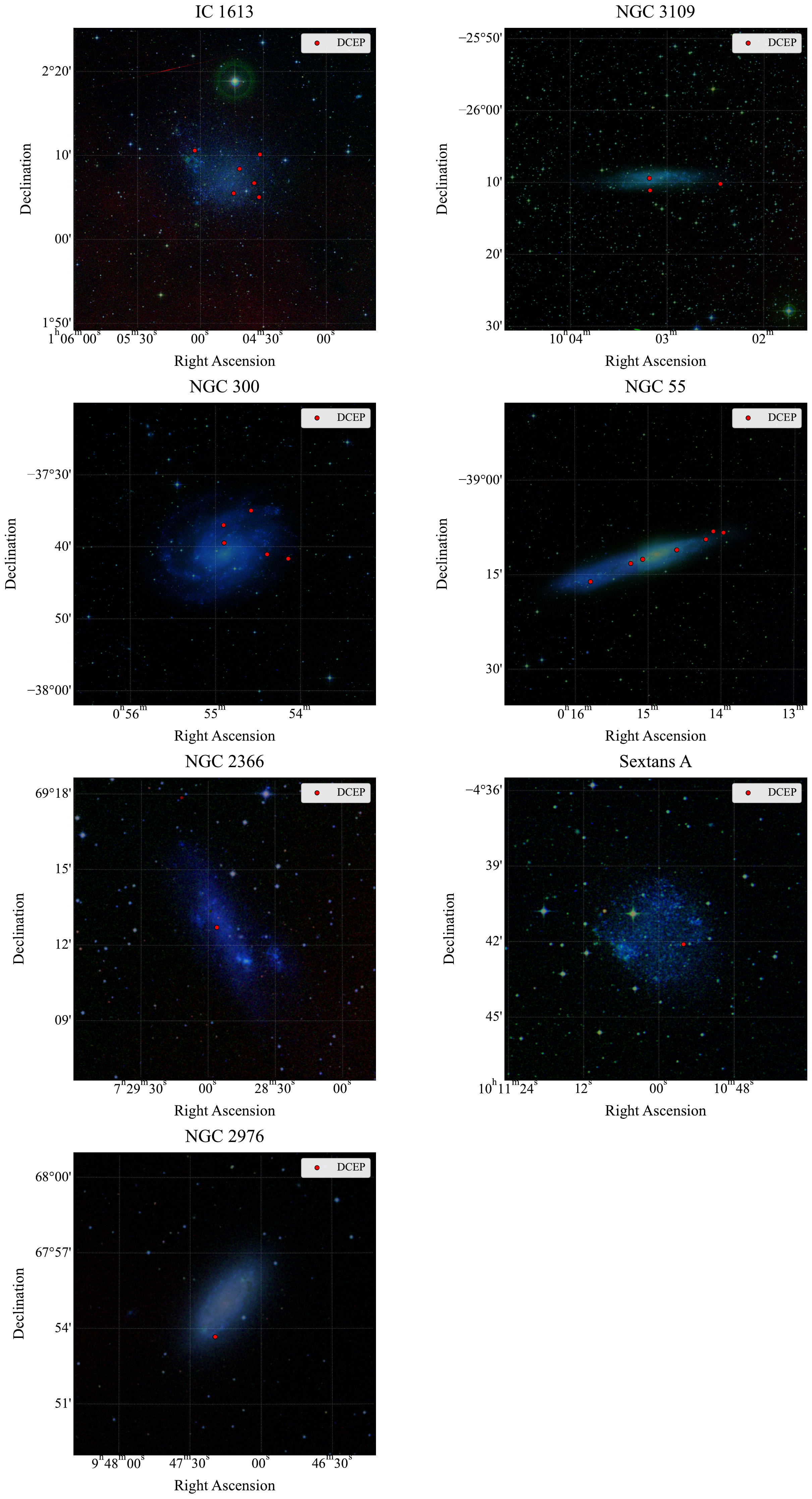}
      \caption{Spatial distribution of DCEPs in seven local volume galaxies.}
         \label{fig:map_7_gal}
\end{figure}

% --- Grouped Fourier Figures to save space ---
\begin{figure}[ht!]
    \centering
    \includegraphics[width=0.9\columnwidth]{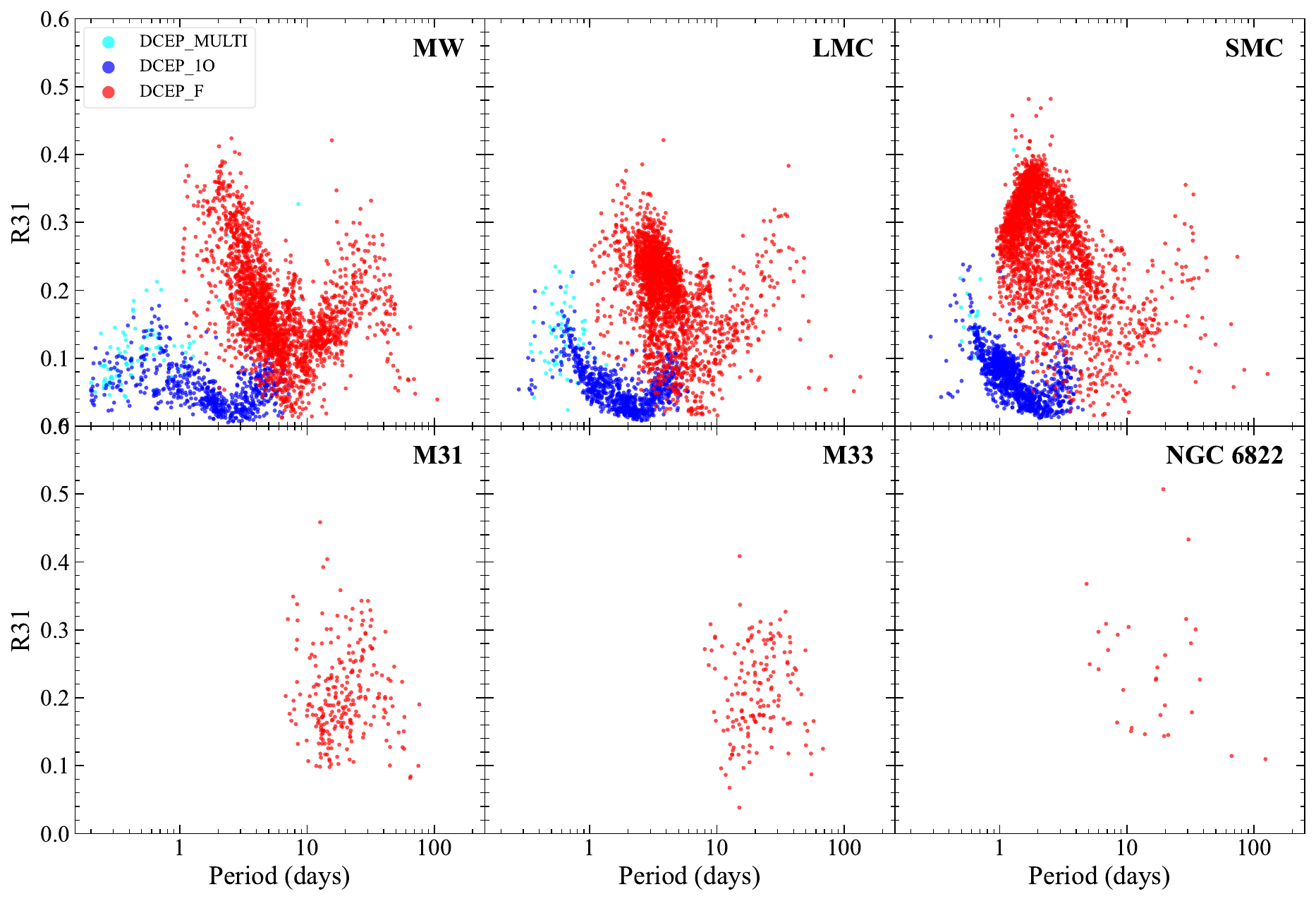}
    \caption{Same as Fig.~\ref{fig:pa_dcep} but for $R_{31}$.}
    \label{fig:fourier_dcep_R31}
    
    \vspace{0.4cm}
    \includegraphics[width=0.9\columnwidth]{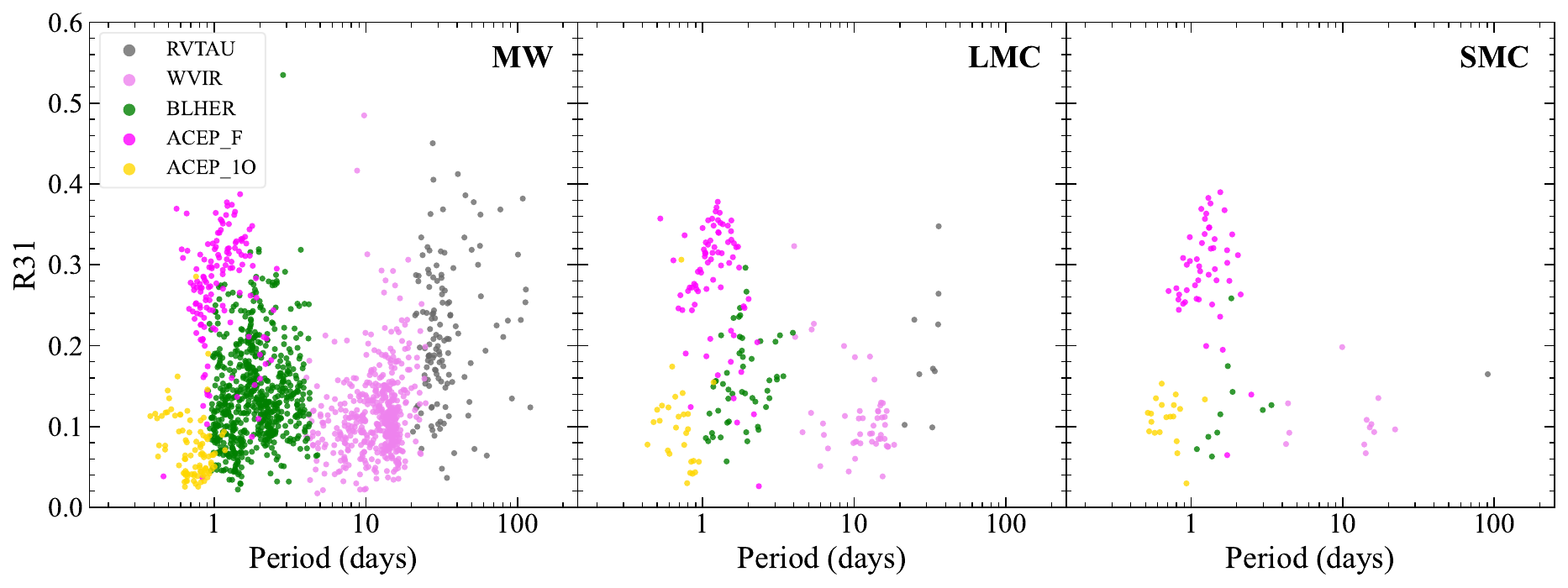}
    \caption{Same as Fig.~\ref{fig:pa_t2cep_acep} but for $R_{31}$.}
    \label{fig:fourier_t2cep_R31}
\end{figure}

\begin{figure}[ht!]
    \centering
    \includegraphics[width=0.9\columnwidth]{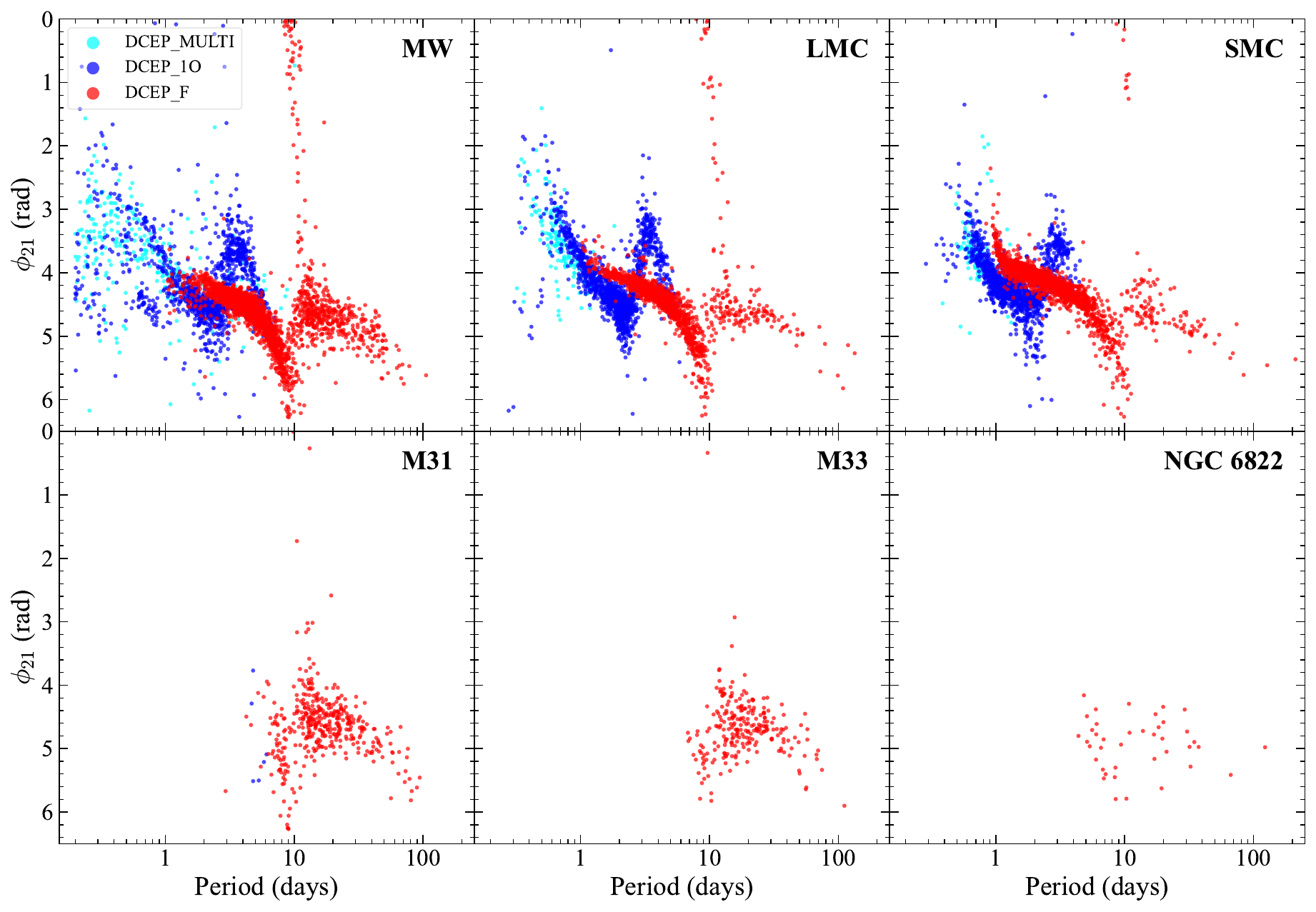}
    \caption{Same as Fig.~\ref{fig:pa_dcep} but for $\phi_{21}$. }
    \label{fig:fourier_dcep_phi21}

    \vspace{0.4cm}
    \includegraphics[width=0.9\columnwidth]{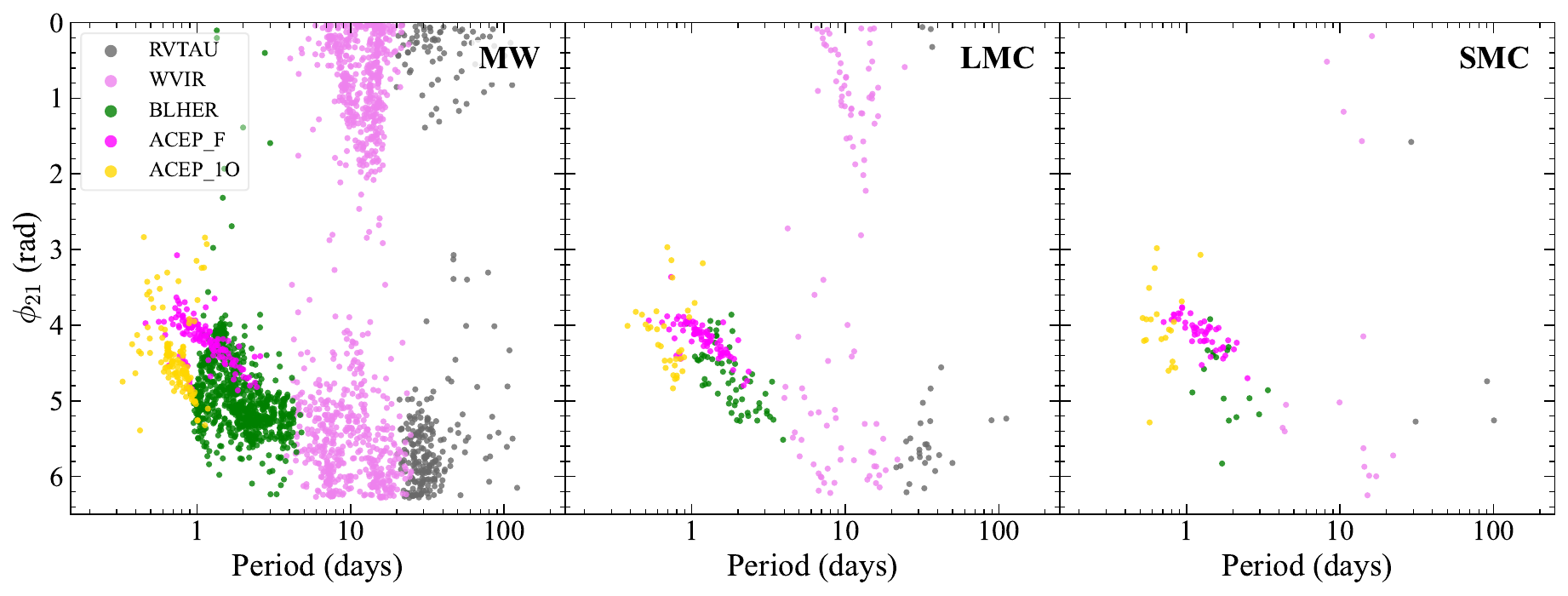}
    \caption{Same as Fig.~\ref{fig:pa_t2cep_acep} but for $\phi_{21}$.}
    \label{fig:fourier_t2cep_phi21}
\end{figure}

\begin{figure}[ht!]
    \centering
    \includegraphics[width=0.9\columnwidth]{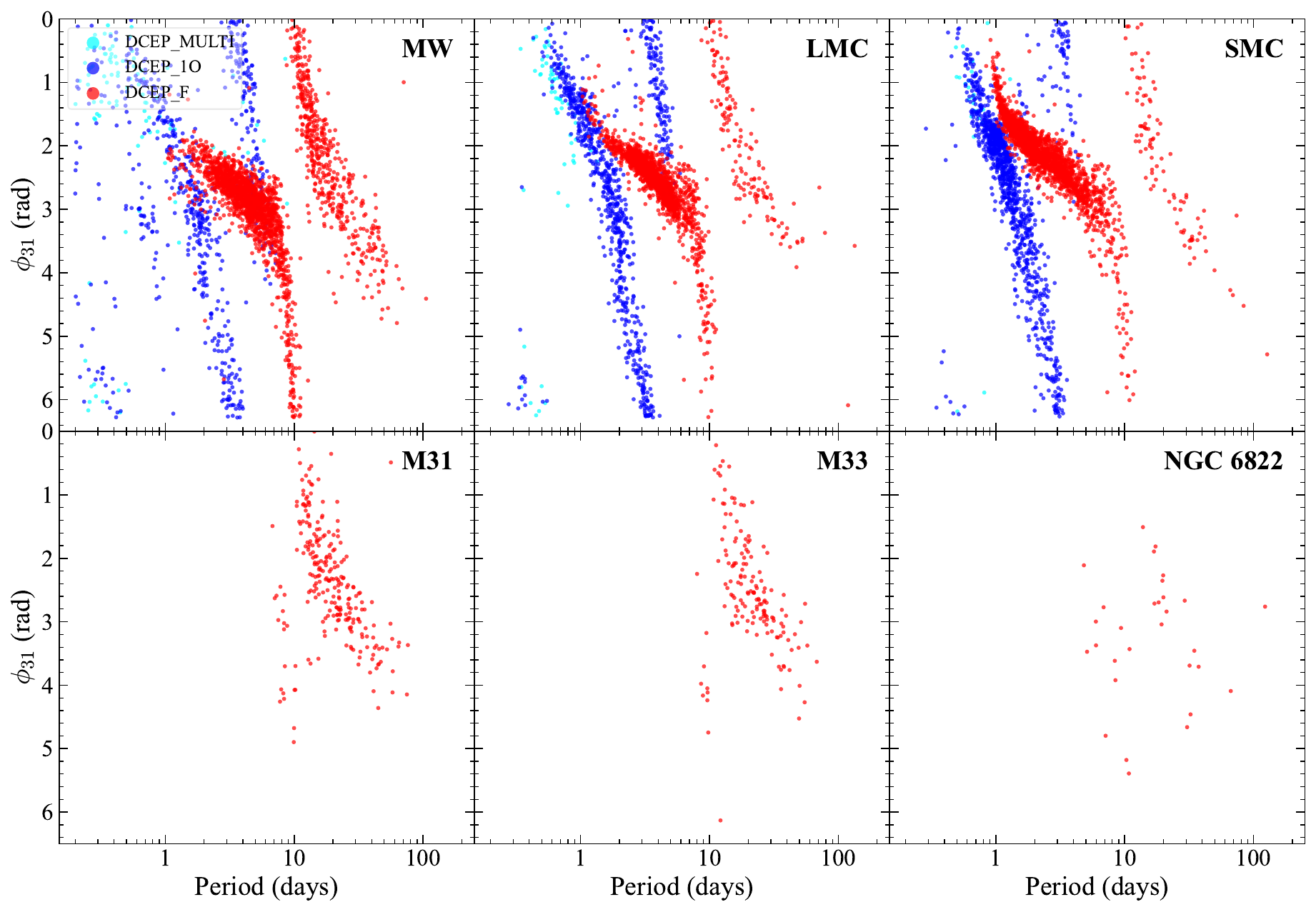}
    \caption{Same as Fig.~\ref{fig:pa_dcep} but for $\phi_{31}$.}
    \label{fig:fourier_dcep_phi31}

    \vspace{0.4cm}
    \includegraphics[width=0.9\columnwidth]{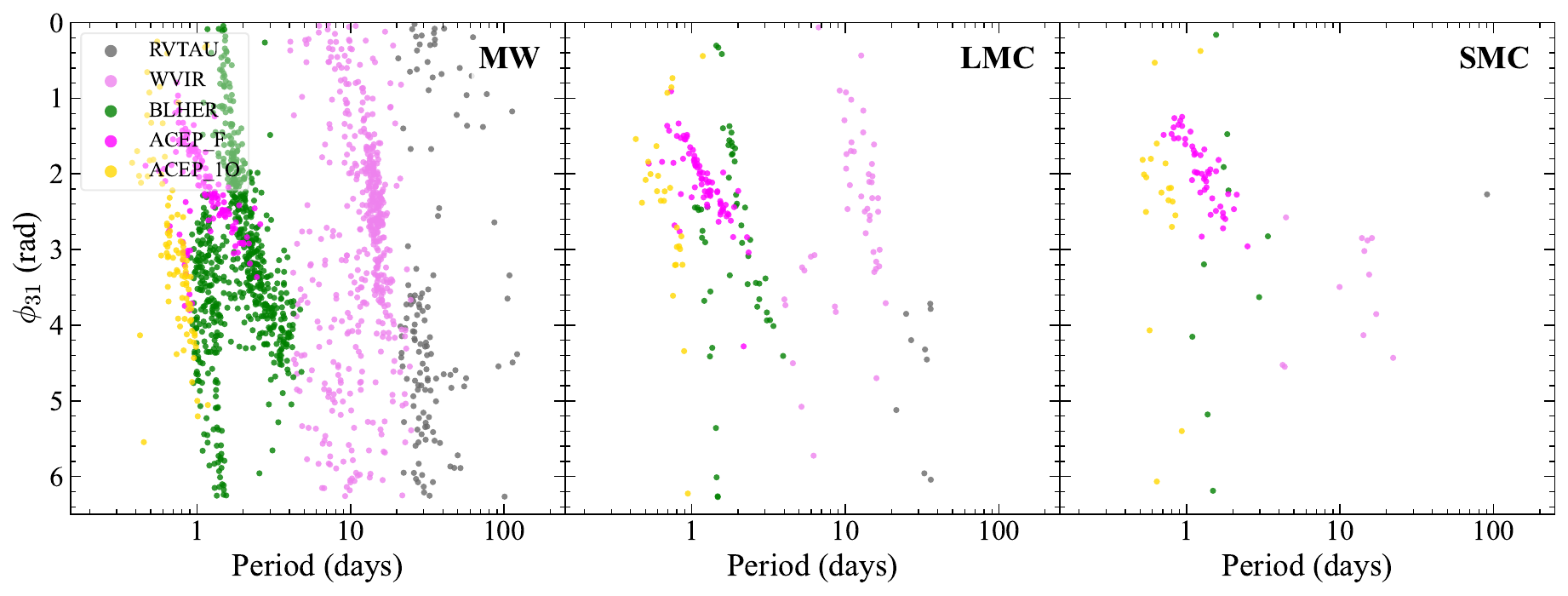}
    \caption{Same as Fig.~\ref{fig:pa_t2cep_acep} but for $\phi_{31}$.}
    \label{fig:fourier_t2cep_phi31}
\end{figure}
% ---------------------------------------------

\begin{figure}[ht!]
    \centering
    \includegraphics[width=\columnwidth]{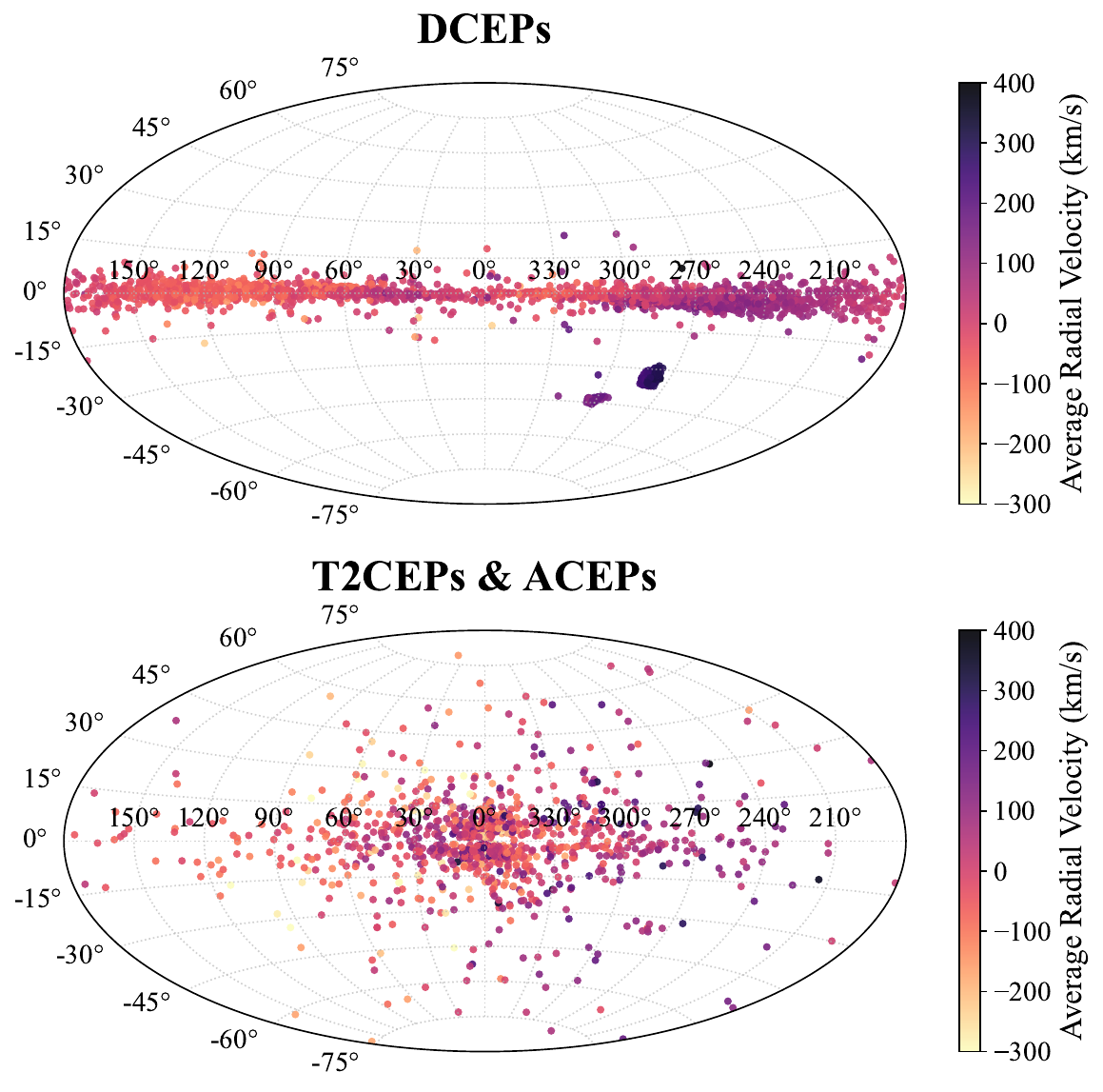}
    \caption{Aitoff projections in Galactic coordinates for DCEPs (\textit{top}) and T2CEPs and ACEPs (\textit{bottom}), colour-coded by average RV.}
    \label{fig:aitoff_rv}
\end{figure}

\begin{figure}[ht!]
    \centering
    \includegraphics[width=0.9\columnwidth]{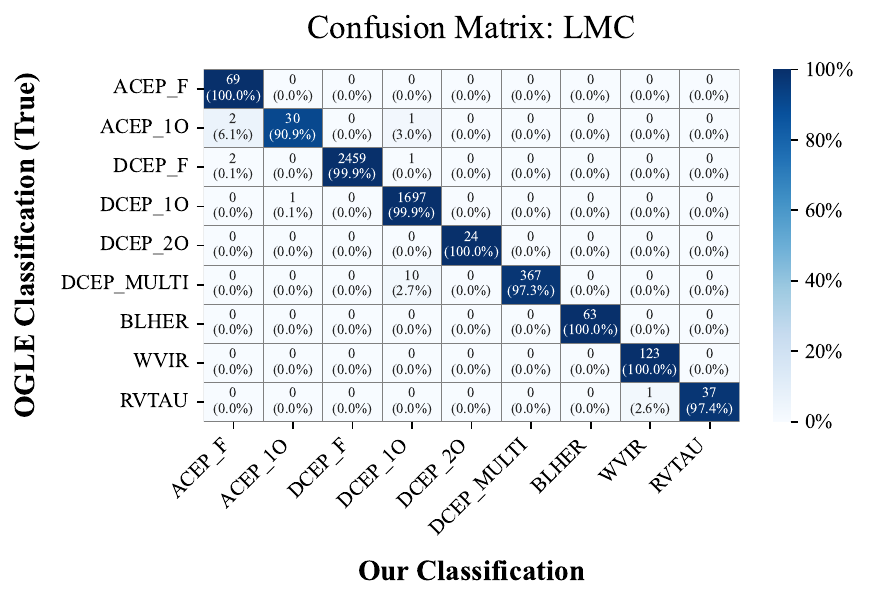}
    \vspace{0.1cm}
    
    \includegraphics[width=0.9\columnwidth]{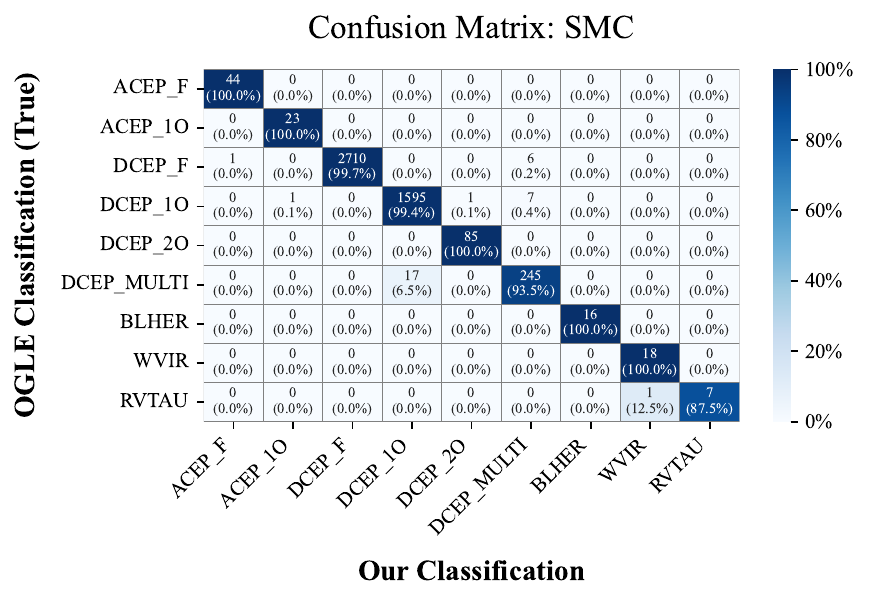}
    \vspace{0.1cm}
    
    \includegraphics[width=0.9\columnwidth]{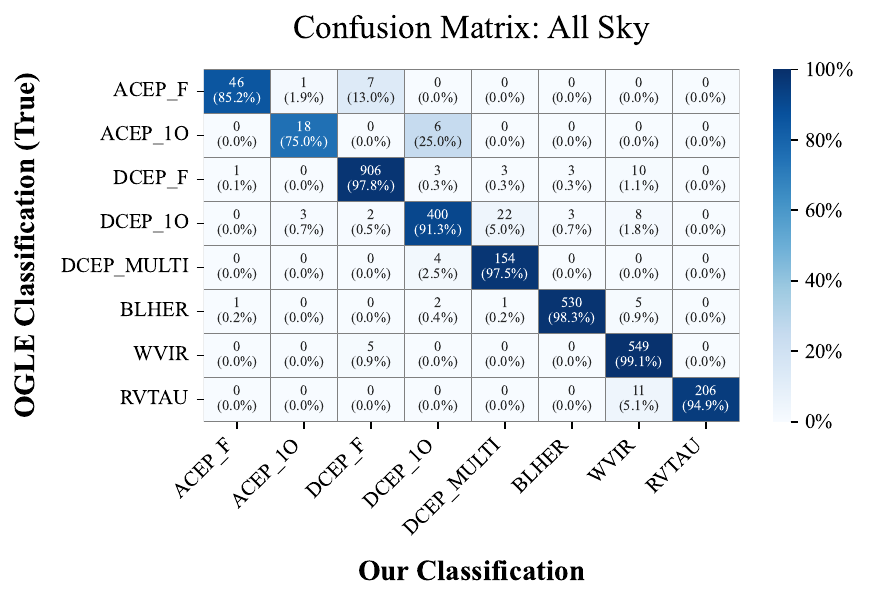}
    \caption{Confusion matrices comparing our classification (x-axis) against the OGLE-IV catalogue (y-axis) for the LMC (\textit{top}), SMC (\textit{middle}), and the Galactic disc and bulge (\textit{bottom}). To maintain consistency, multi-mode Cepheids have been grouped into a single class. The cells are coloured according to the row-normalised recall percentages, with absolute counts and row percentages explicitly annotated to highlight classification purity.}
    \label{fig:confusion_matrices}
\end{figure}

\begin{figure}[ht!]
   \centering
   \includegraphics[angle=0,width=0.9\columnwidth]{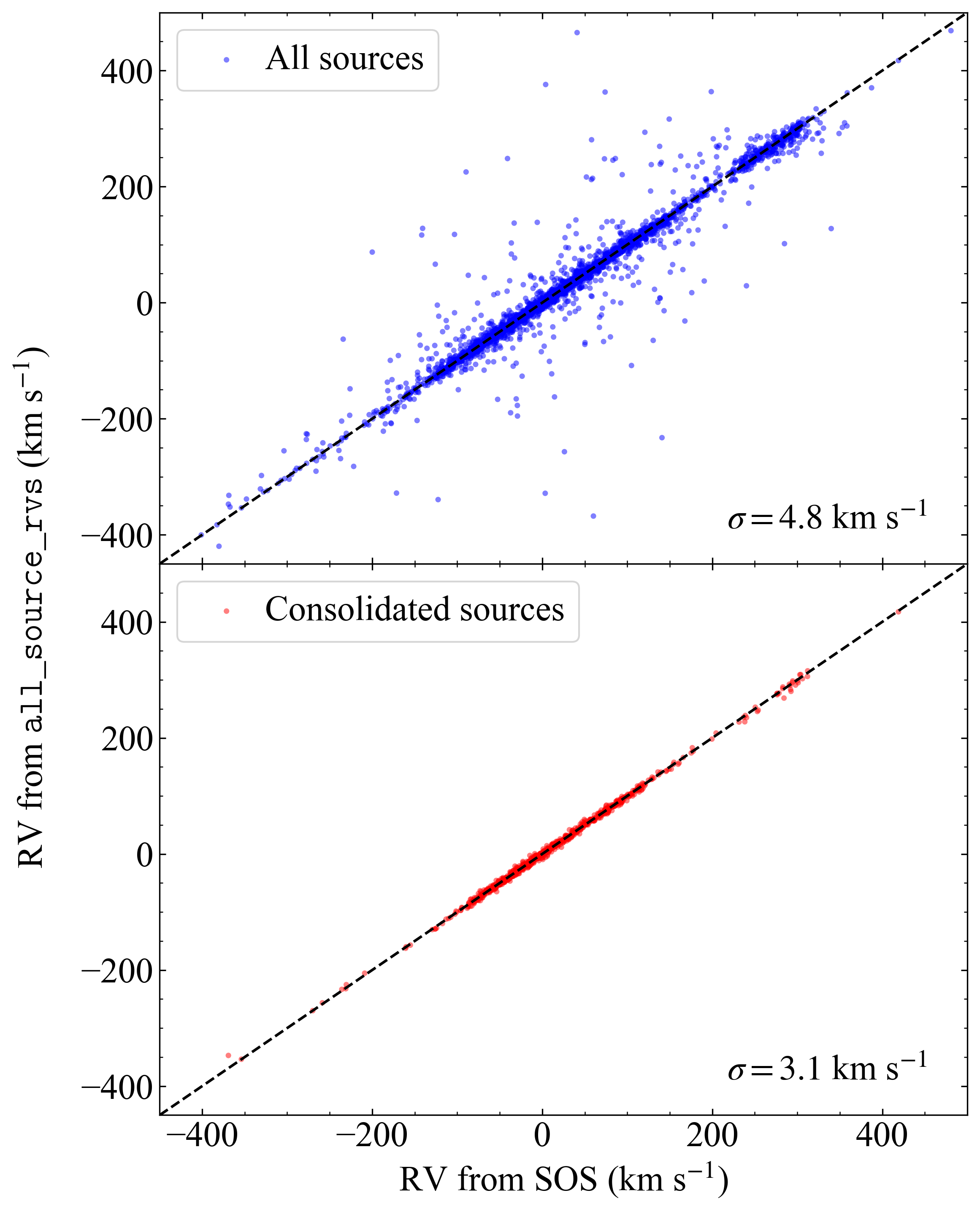}
      \caption{Comparison between the RV from \sos\ pipeline versus the RV from the \texttt{all\_source\_rvs} catalogue.  \textit{Top}: Distribution for the complete, unfiltered sample (blue points). \textit{Bottom}: Distribution restricted to the consolidated sources (red points). The dashed black line indicates the 1:1 relation. The robust standard deviation, $\sigma$, computed via the scaled MAD, is provided in the lower right corner of each panel.
        }
         \label{fig:rvValidation}
\end{figure}

\begin{figure}[ht!]
   \centering
   \includegraphics[angle=0,width=\columnwidth]{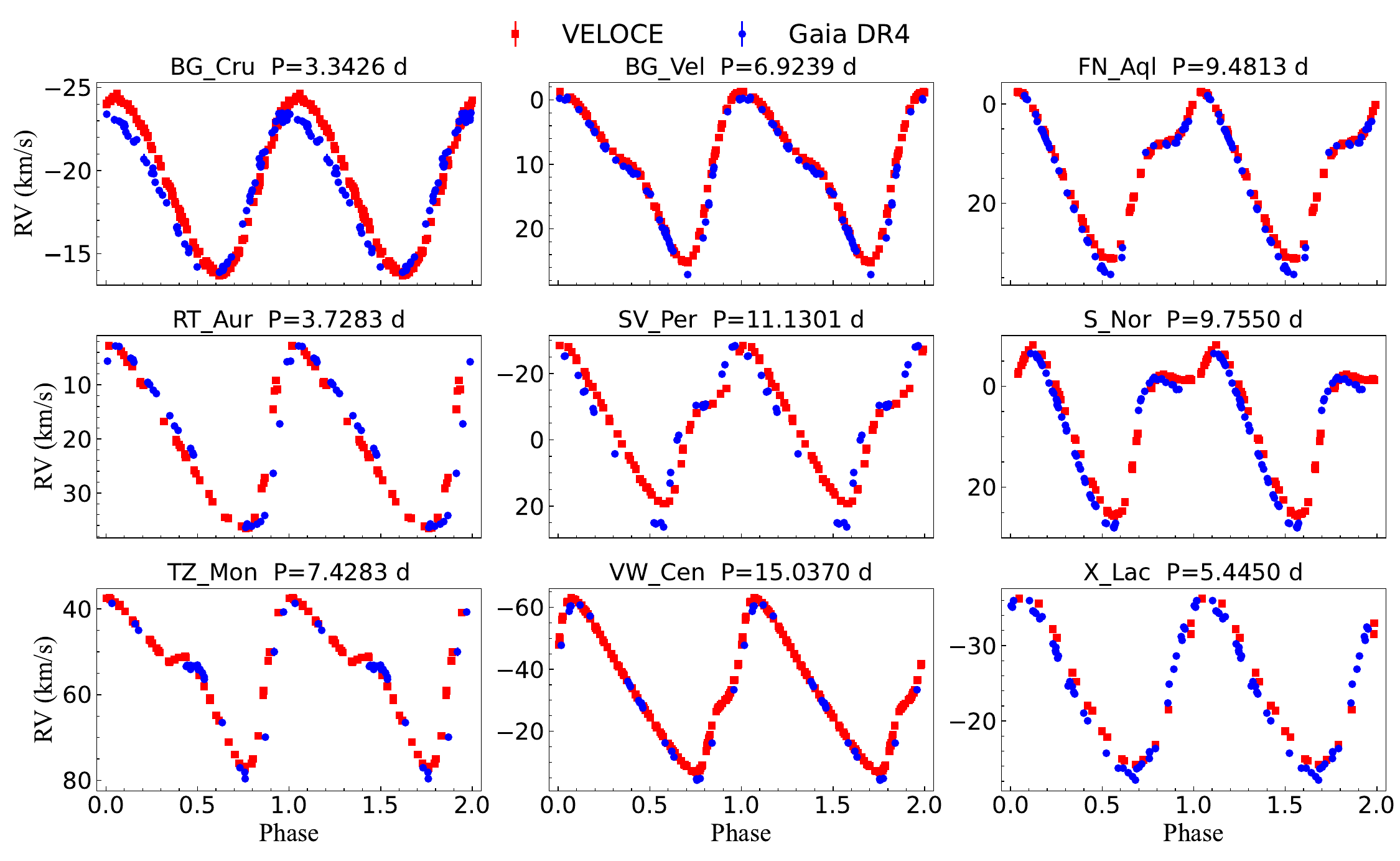}
      \caption{Comparison between the \gaia\ DR4 RV curves (blue) and the VELOCE data (red) for a sample of nine well-known DCEPs whose names are labelled in the figure.
        }
         \label{fig:comparisonWithVeloce}
\end{figure}

\begin{figure}[ht!]
   \centering
   \includegraphics[angle=0,width=0.9\columnwidth]{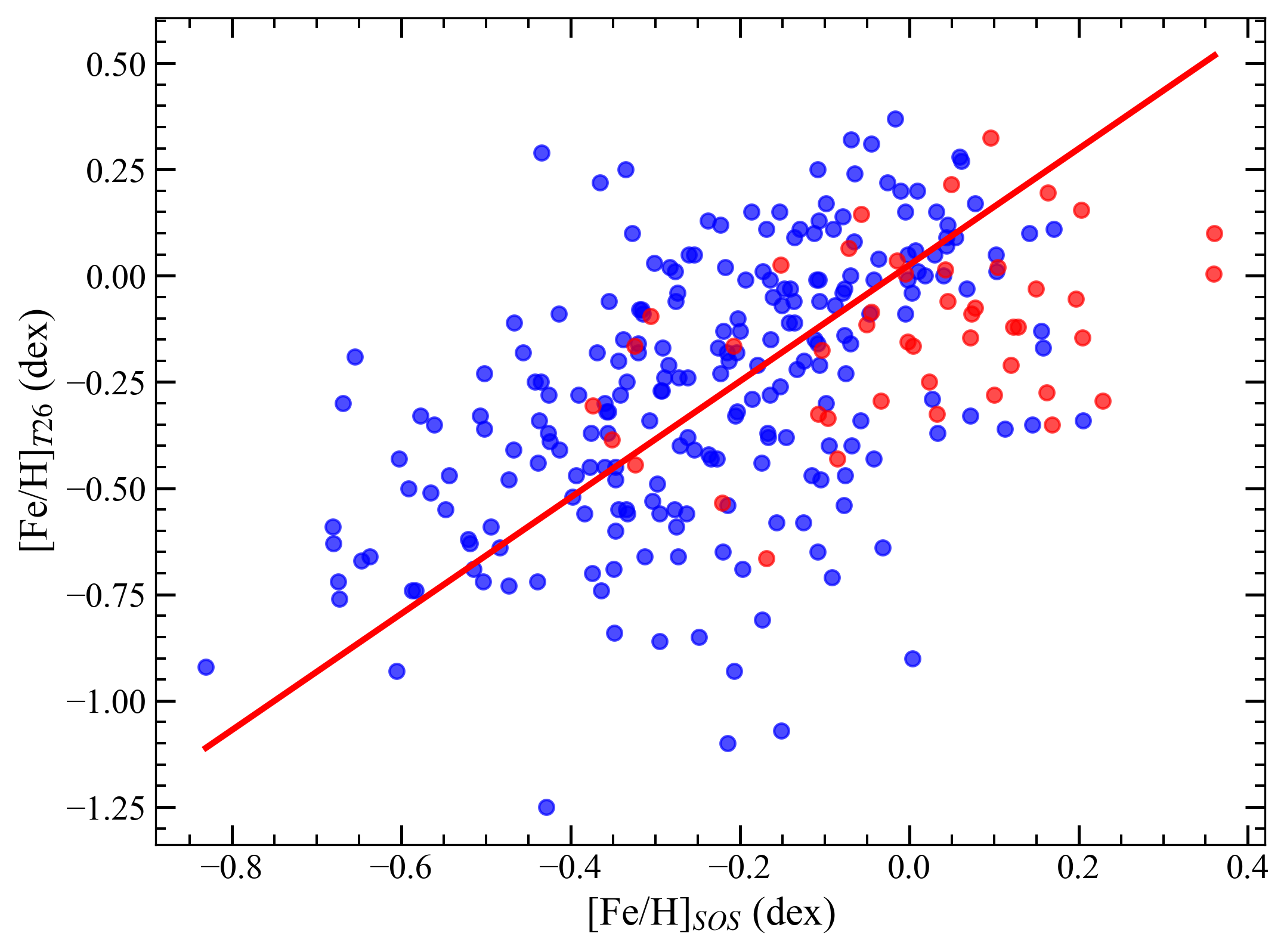}
      \caption{Comparison between the [Fe/H] values from the \sos\ pipeline and \citet{Trentin2026} (T26 in the label). Blue and red filled circles show the objects used or not used in the calibration (see text). The red line shows the linear regression fit. 
        }
         \label{fig:metallicityComparison}
\end{figure}

\begin{table*}[ht!]
\caption{Best-fit coefficients for the \gaia\ DR4 photometric [Fe/H] relations.}
\label{tab:coefficients}
\centering
\footnotesize\setlength{\tabcolsep}{3pt}
\begin{tabular}{lcccclccc}
\hline\hline
\noalign{\smallskip}
\multicolumn{3}{c}{DCEP\_F} & & \multicolumn{3}{c}{DCEP\_1O} \\
\cline{1-4} \cline{6-9}
\noalign{\smallskip}
Parameter & Coefficient & Value & $\rm \sigma_{value}$ & & Parameter & Coefficient & Value & $\rm \sigma_{value}$ \\
\noalign{\smallskip}
\hline
\noalign{\smallskip}
Intercept & $\beta_0$ & $-1.408$ & 0.450 & & Intercept & $\gamma_0$ & $-0.555$ & 0.191\\
$(R_{31}^{G})^4$ & $\beta_1$ & $+21.987$ &3.194 & & $amp^{G}$ & $\gamma_1$ & $-3.970$ & 1.464\\
$(R_{31}^{G})^2$ & $\beta_2$ & $-7.957$ & 1.482& & $A_{1}^{G}$ & $\gamma_2$ & $+3.358$ & 1.191\\
$(A_{1}^{G})^4$ & $\beta_3$ & $+127.142$ & 56.060& & $\phi_{21}^{G}$ & $\gamma_3$ & $+0.610$ & 0.285 \\
$(A_{1}^{G})^2$ & $\beta_4$ & $-99.674$ & 30.487& & $\phi_{21}^{RP}$ & $\gamma_4$ & $-0.463$ & 0.263\\
$A_{1}^{RP}$ & $\beta_5$ & $-3.321$ & 1.000 & & $\phi_{\text{rise}}$ & $\gamma_5$ & $+0.896$ & 0.308\\
$(A_{1}^{RP})^2$ & $\beta_6$ & $+13.486$ & 3.115 & & & & \\
$(A_{1}^{RP})^4$ & $\beta_7$ & $+4.056$ & 0.914& & & & \\
$R_{21}^{RP}$ & $\beta_8$ & $-3.753$ &1.397 && & & \\
$(R_{21}^{RP})^2$ & $\beta_9$ & $+3.082$ &0.844& & & & \\
$A_{2}^{RP}$ & $\beta_{10}$ & $+21.776$ & 7.673& & & & \\
$(A_{2}^{RP})^2$ & $\beta_{11}$ & $-84.073$  &28.878& & & & \\
$A_{3}^{RP}$ & $\beta_{12}$ & $-4.600$ &0.605& & & & \\
$(A_{3}^{RP})^2$ & $\beta_{13}$ & $+120.732$ &87.855& & & & \\
$(A_{3}^{RP})^4$ & $\beta_{14}$ & $-8937.973$ &3928.011& & & & \\
$amp^{G}$ & $\beta_{15}$ & $-10.623$ &3.064& & & & \\
$(amp^{G})^2$ & $\beta_{16}$ & $+7.904$ &2.628& & & & \\
$(amp^{G})^4$ & $\beta_{17}$ & $-1.129$ &0.527& & & & \\
\noalign{\smallskip}
\hline
\end{tabular}
\tablefoot{The coefficients and their errors are reported with extended numerical precision to prevent truncation errors during numerical execution in processing pipelines.}
\end{table*}

\begin{table}[ht!]
\centering
\caption{Validation constraints for consolidated sources, detailing the permissible ranges and Boolean limits applied to the different datasets.}
\label{tab:consolidation_constraints}
\renewcommand{\arraystretch}{1.2}
\tiny\setlength{\tabcolsep}{3pt}
\begin{tabular}{@{}llc@{}}
\toprule
Quantity & Condition Type & Constraint Limits \\ \midrule

\multicolumn{3}{c}{Photometry: $G$} \\ \midrule
\texttt{int\_average\_g} & Range & $[0.00, 21.50]$ \\
\texttt{int\_average\_g\_error} & Range & $[0.00, 0.02]$ \\
\texttt{peak\_to\_peak\_g} & Range & $[0.00, 2.00]$ \\
\texttt{peak\_to\_peak\_g\_error} & Range & $[0.00, 0.10]$ \\
\texttt{lc\_quality\_flag\_g} & Range & $[3.00, 1000.00]$ \\
\texttt{uniformity\_index\_g} & Range & $[0.975, 1.00]$ \\
\texttt{r21\_g} & Range & $[0.00, 0.70]$ \\
\texttt{r21\_g\_error} & Range & $[0.00, 0.20]$ \\
\texttt{phi21\_g\_error} & Range & $[0.00, 0.60]$ \\
\texttt{r31\_g} & Range & $[0.00, 0.50]$ \\
\texttt{r31\_g\_error} & Range & $[0.00, 0.15]$ \\
\texttt{phi31\_g\_error} & Range & $[0.00, 0.60]$ \\ \midrule

\multicolumn{3}{c}{Photometry: $G_{\rm BP}$} \\ \midrule
\texttt{int\_average\_bp} & Range & $[0.00, 22.00]$ \\
\texttt{int\_average\_bp\_error} & Range & $[0.00, 0.05]$ \\
\texttt{peak\_to\_peak\_bp} & Range & $[0.00, 2.00]$ \\
\texttt{peak\_to\_peak\_bp\_error} & Range & $[0.00, 0.20]$ \\
\texttt{lc\_quality\_flag\_bp} & Range & $[1.50, 1000.00]$ \\
\texttt{uniformity\_index\_bp} & Range & $[0.975, 1.00]$ \\ \midrule

\multicolumn{3}{c}{Photometry: $G_{\rm RP}$} \\ \midrule
\texttt{int\_average\_rp} & Range & $[0.00, 21.00]$ \\
\texttt{int\_average\_rp\_error} & Range & $[0.00, 0.05]$ \\
\texttt{peak\_to\_peak\_rp} & Range & $[0.00, 1.50]$ \\
\texttt{peak\_to\_peak\_rp\_error} & Range & $[0.00, 0.20]$ \\
\texttt{lc\_quality\_flag\_rp} & Range & $[1.50, 1000.00]$ \\
\texttt{uniformity\_index\_rp} & Range & $[0.975, 1.00]$ \\ \midrule

\multicolumn{3}{c}{RV} \\ \midrule
\texttt{average\_rv\_error} & Range & $[0.00, 2.00]$ \\
\texttt{peak\_to\_peak\_rv} & Range & $[0.00, 100.00]$ \\
\texttt{peak\_to\_peak\_rv\_error} & Range & $[0.00, 10.00]$ \\
\texttt{rv\_quality\_flag} & Range & $[2.00, 1000.00]$ \\
\texttt{uniformity\_index\_rvs} & Range & $[0.95, 1.00]$ \\
\texttt{\#binarity\_flag} & Boolean & $\neq \text{True}$ \\ \bottomrule

\end{tabular}
\end{table}

\begin{table*}[ht!]
\tiny
\caption{Link to {\it Gaia} archive table to retrieve the \sos\ pipeline product listed in the table.}
\label{tab:vari-cep}     
\centering                         
\begin{tabular}{ll}       
\hline\hline                 
\noalign{\smallskip}
Table URL & \texttt{http://archives.esac.esa.int/gaia/}\\
\noalign{\smallskip}
\hline
\noalign{\smallskip}
\multicolumn{2}{c}{Cepheids 
main parameters computed by the \sos\ \texttt{Cep\&RRL} pipeline}\\
\hline
\noalign{\smallskip}
Table Name&  \texttt{gaiadr4.vari\_cepheid}\\
Source ID & \texttt{source\_id}\\
Type& \texttt{type\_best\_classification} (one of \texttt{T2CEP}, \texttt{DCEP} or \texttt{ACEP})\\
Type2& \texttt{type2\_best\_classification} (for type-II Cepheids, one of \texttt{BL\_HER}, \texttt{W\_WVIR} or \texttt{RV\_TAU})\\
Mode& \texttt{mode\_best\_classification} (one of \texttt{FUNDAMENTAL}, \texttt{FIRST\_OVERTONE}, \texttt{SECOND\_OVERTONE}\\
{}      & \texttt{MULTI}, \texttt{UNDEFINED}, or \texttt{NOT\_APPLICABLE})\\
Multi-mode& \texttt{multi\_mode\_best\_classification} (for multi-mode $\delta$ Cepheids, one of \texttt{F/1O}, \texttt{F/2O}, \texttt{1O/2O}, \\
{}      & \texttt{1O/3O}, \texttt{2O/3O}, \texttt{F/1O/2O}, or \texttt{1O/2O/3O})\\
$Pf, P1O, P2O, P3O$
&\texttt{p\_f, p1\_o, p2\_o, p3\_o} \\
$\sigma (Pf, P1O, P2O, P3O)$
&\texttt{pf\_error, p1\_o\_error, p2\_o\_error, p3\_o\_error}
\\
E\tablefootmark{\rm (a)}($G$,  $G_{\rm BP}$, $G_{\rm RP}$, $G_{\rm RVS}$,  RV)&\texttt{epoch\_g, epoch\_bp, epoch\_rp, epoch\_grvs, epoch\_rv}\\
$\sigma {\rm E}(G, G_{\rm BP}, G_{\rm RP}, G_{\rm RVS}, {\rm RV})$
& \texttt{epoch\_g\_error, epoch\_bp\_error, epoch\_rp\_error,} \\
   & \texttt{epoch\_grvs\_error, epoch\_rv\_error}\\
$\langle G \rangle, \langle G_{\rm BP} \rangle, \langle G_{\rm RP} \rangle, \langle G_{\rm RVS} \rangle, \langle {\rm RV} \rangle$ &\texttt{int\_average\_g, int\_average\_bp, int\_average\_rp, int\_average\_grvs, average\_rv}\\
$\sigma \langle G \rangle , \sigma \langle G_{\rm BP} \rangle , \sigma \langle G_{\rm RP} \rangle, \sigma \langle G_{\rm RVS} \rangle, \sigma \langle {\rm RV} \rangle$ & 
\texttt{int\_average\_g\_error, int\_average\_bp\_error, int\_average\_rp\_error,} \\
{} & \texttt{int\_average\_grvs\_error, average\_rv\_error}\\
Amp$(G, G_{\rm BP}, G_{\rm RP}, G_{RVS}, RV)$ & \texttt{peak\_to\_peak\_g, peak\_to\_peak\_bp, peak\_to\_peak\_rp,} \\ 
    &   \texttt{peak\_to\_peak\_grvs, peak\_to\_peak\_rv}\\
$\sigma [{\rm Amp}(G), {\rm Amp}(G_{\rm BP}), {\rm Amp}(G_{\rm RP}), {\rm Amp}({G_{\rm RVS}}), {\rm Amp}({\rm RV})$ &\texttt{peak\_to\_peak\_g\_error, peak\_to\_peak\_bp\_error, peak\_to\_peak\_rp\_error,}\\
{} & \texttt{peak\_to\_peak\_grvs\_error, }\texttt{peak\_to\_peak\_rv\_error}\\
$\phi_{21}(G)$ &\texttt{phi21\_g}\\
$\sigma [\phi_{21}(G)]$ &\texttt{phi21\_\linebreak g\_error} \\
$R_{21}(G)$ &\texttt{r21\_g}\\
$\sigma [R_{21}(G)]$&\texttt{r21\_g\_error}\\ 
$\phi_{31}(G)$ &\texttt{phi31\_g}\\
$\sigma [\phi_{31}(G)]$ &\texttt{phi31\_\linebreak g\_error} \\
$R_{31}$ &\texttt{r31\_g}\\
$\sigma [R_{31}(G)]$&\texttt{r31\_g\_error} \\ 
${\rm [Fe/H]}$&\texttt{metallicity}\\
$\sigma$ ([Fe/H]) &\texttt{metallicity\_error}\\
$\phi_{\text{rise}}$ & \texttt{phi\_rise} \\
$N_{\rm obs}$($G$ band) & \texttt{num\_clean\_epochs\_g}\\
$N_{\rm obs}$($G_{\rm BP}$ band) & \texttt{num\_clean\_epochs\_bp}\\
$N_{\rm obs}$($G_{\rm RP}$ band) & \texttt{num\_clean\_epochs\_rp}\\
$N_{\rm obs}$(RV)  & \texttt{num\_clean\_epochs\_rv}\\
lcq(G)  & \texttt{lc\_quality\_flag\_g}\\
lcq(RP)  & \texttt{lc\_quality\_flag\_rp}\\
lcq(BP)  & \texttt{lc\_quality\_flag\_bp}\\
lcq(GRVS)  & \texttt{lc\_quality\_flag\_grvs}\\
rcq(RV)  & \texttt{rv\_quality\_flag}\\
uidx(G)  & \texttt{uniformity\_index\_g}\\
uidx(BP)  & \texttt{uniformity\_index\_bp}\\
uidx(RP)  & \texttt{uniformity\_index\_rp}\\
uidx(RV)  & \texttt{uniformity\_index\_rvs}\\
uidx(GRVS)  & \texttt{uniformity\_index\_grvs}\\
$\rm P_{orb}$  & \texttt{orbital\_period}\\
$\rm \sigma[P_{orb}]$  & \texttt{orbital\_period\_error}\\
$\rm e_{orb}$  & \texttt{orbital\_eccentricity}\\
$\rm \sigma[e_{orb}]$  & \texttt{orbital\_eccentricity\_error}\\
$\rm K_{orb}$  & \texttt{orbit\_k}\\
$\rm \sigma[ K_{orb}]$  & \texttt{orbit\_k\_error}\\
$\rm \omega_{orb}$  & \texttt{orbit\_omega}\\
$\rm \sigma[ \omega_{orb}]$  & \texttt{orbit\_omega\_error}\\
$\rm T^p_{orb}$  & \texttt{orbit\_tp}\\
$\rm \sigma[ T^p_{orb}]$  & \texttt{orbit\_tp\_error}\\
binarityflag & \texttt{binarity\_flag}\\
\noalign{\smallskip}
\hline                                 
\end{tabular}
\tablefoot{To ease table access, we also provide the correspondence between parameter [period(s), E, etc.] and the parameter name in the \textit{Gaia}  archive table. 
$^{\rm (a)}$E corresponds to the time of maximum in the light curve and the time of minimum in the RV curve. The BJD of all epochs 
is offset by JD 2455197.5 d (= J2010.0).}  
\end{table*}

\begin{table*}[ht!]
\centering
\caption{Linear regression fits for photometric amplitude ratios (Ratio = $a \log_{10}(P) + b$).}
\label{tab:amp_fits}
\tiny
\resizebox{\textwidth}{!}{
\begin{tabular}{l l c | ccc | ccc | ccc}
\toprule
Type & Galaxy & N & \multicolumn{3}{c|}{$AmpG_{\rm BP}/AmpG_{\rm RP}$} & \multicolumn{3}{c|}{$AmpG/AmpG_{\rm RP}$} & \multicolumn{3}{c}{$AmpG/AmpG_{\rm BP}$} \\
\cmidrule(lr){4-6} \cmidrule(lr){7-9} \cmidrule(lr){10-12}
 & & & $a \pm \sigma_a$ & $b \pm \sigma_b$ & $\sigma_{res}$ & $a \pm \sigma_a$ & $b \pm \sigma_b$ & $\sigma_{res}$ & $a \pm \sigma_a$ & $b \pm \sigma_b$ & $\sigma_{res}$ \\
\midrule
DCEP\_F & MW & 983 & $-$0.055 $\pm$ 0.008 & 1.590 $\pm$ 0.007 & 0.077 & $-$0.093 $\pm$ 0.007 & 1.250 $\pm$ 0.006 & 0.070 & $-$0.029 $\pm$ 0.003 & 0.783 $\pm$ 0.003 & 0.028 \\
DCEP\_F & LMC & 758 &  0.066 $\pm$ 0.010 & 1.620 $\pm$ 0.008 & 0.082 &  0.010 $\pm$ 0.007 & 1.331 $\pm$ 0.006 & 0.059 & $-$0.025 $\pm$ 0.003 & 0.821 $\pm$ 0.003 & 0.028 \\
DCEP\_F & SMC & 336 &  0.075 $\pm$ 0.012 & 1.579 $\pm$ 0.010 & 0.085 & $-$0.002 $\pm$ 0.008 & 1.332 $\pm$ 0.007 & 0.058 & $-$0.041 $\pm$ 0.004 & 0.844 $\pm$ 0.004 & 0.030 \\
\midrule
DCEP\_1O & MW & 384 & $-$0.064 $\pm$ 0.014 & 1.617 $\pm$ 0.007 & 0.071 & $-$0.129 $\pm$ 0.014 & 1.265 $\pm$ 0.006 & 0.068 & $-$0.047 $\pm$ 0.005 & 0.781 $\pm$ 0.002 & 0.026 \\
DCEP\_1O & LMC & 179 &  0.120 $\pm$ 0.036 & 1.649 $\pm$ 0.015 & 0.073 &  0.048 $\pm$ 0.024 & 1.348 $\pm$ 0.010 & 0.049 & $-$0.025 $\pm$ 0.012 & 0.816 $\pm$ 0.005 & 0.024 \\
DCEP\_1O & SMC & 57 &  0.087 $\pm$ 0.049 & 1.625 $\pm$ 0.015 & 0.061 &  0.115 $\pm$ 0.034 & 1.320 $\pm$ 0.011 & 0.043 &  0.021 $\pm$ 0.022 & 0.814 $\pm$ 0.007 & 0.028 \\
\midrule
WVIR & MW & 195 & $-$0.222 $\pm$ 0.058 & 1.582 $\pm$ 0.065 & 0.113 & $-$0.095 $\pm$ 0.034 & 1.222 $\pm$ 0.038 & 0.065 &  0.086 $\pm$ 0.021 & 0.744 $\pm$ 0.023 & 0.040 \\
WVIR & LMC & 7 & $-$1.669 $\pm$ 1.609 & 3.319 $\pm$ 1.920 & 0.099 & $-$0.627 $\pm$ 0.442 & 1.905 $\pm$ 0.542 & 0.062 &  0.531 $\pm$ 0.394 & 0.226 $\pm$ 0.467 & 0.020 \\
BLHER & MW & 146 & $-$0.266 $\pm$ 0.053 & 1.613 $\pm$ 0.017 & 0.108 & $-$0.254 $\pm$ 0.040 & 1.312 $\pm$ 0.013 & 0.081 & $-$0.043 $\pm$ 0.018 & 0.819 $\pm$ 0.006 & 0.037 \\
ACEP\_F & MW & 49 & $-$0.050 $\pm$ 0.067 & 1.533 $\pm$ 0.010 & 0.066 & $-$0.061 $\pm$ 0.057 & 1.276 $\pm$ 0.008 & 0.054 & $-$0.000 $\pm$ 0.038 & 0.831 $\pm$ 0.005 & 0.036 \\
ACEP\_1O & MW & 25 &  0.047 $\pm$ 0.097 & 1.573 $\pm$ 0.020 & 0.063 & $-$0.005 $\pm$ 0.067 & 1.279 $\pm$ 0.014 & 0.043 & $-$0.029 $\pm$ 0.048 & 0.814 $\pm$ 0.009 & 0.031 \\
RVTAU & MW & 16 & $-$0.087 $\pm$ 0.156 & 1.463 $\pm$ 0.230 & 0.102 & $-$0.060 $\pm$ 0.130 & 1.227 $\pm$ 0.193 & 0.084 &  0.039 $\pm$ 0.070 & 0.801 $\pm$ 0.104 & 0.046 \\
\bottomrule
\end{tabular}
}
\tablefoot{Fits were performed using standard ordinary least squares regression after clipping the top and bottom $0.5\%$ of outliers. $\sigma_{res}$ is the standard error of the residuals.}
\end{table*}

\begin{table*}[ht!]
\centering
\caption{Complete parameters for the 30 candidate binary Cepheids detected only by the \texttt{Cep\&RRL} \sos\ pipeline.}
\label{tab:sos_exclusive_binaries}
\resizebox{\textwidth}{!}{
\begin{tabular}{lcccccccccccccccc}
\hline
\hline
GaiaID & RA & Dec & $P_{\rm puls}$ & Class & $G$ & $\sigma_G$ & $P_{\rm orb}$ & $\sigma_{P_{\rm orb}}$ & $e$ & $\sigma_e$ & $K$ & $\sigma_K$ & $\omega$ & $\sigma_\omega$ & $T_p$ & $\sigma_{T_p}$ \\
 & (deg) & (deg) & (d) & & (mag) & (mag) & (d) & (d) & & & (km/s) & (km/s) & (deg) & (deg) & (d) & (d) \\
\hline
5903486806695928192 & 225.70145 & -47.86199 & 37.616 & RVTAU & 11.661 & 0.021 & 225.0 & 0.1 & 0.848 & 0.038 & 16.09 & 3.1 & 266.16 & 0.19 & 1846.4 & 1.12 \\
272137893907447168 & 66.98436 & 52.88445 & 3.5426 & DCEP\_F & 13.259 & 0.001 & 258.3 & 2.1 & 0.07 & 0.1 & 12.1 & 2.8 & 7.84 & 0.6 & 1721.28 & 27.28 \\
447183340501268352 & 48.12025 & 54.44485 & 9.715 & DCEP\_F & 10.742 & 0.001 & 306.8 & 1.8 & 0.069 & 0.054 & 10.25 & 2.06 & 281.6 & 0.6 & 2063.75 & 35.73 \\
3102472306328682240 & 104.34674 & -4.236 & 2.701 & DCEP\_1O & 12.543 & 0.001 & 455.98 & 4.2 & 0.312 & 0.079 & 14.25 & 1.67 & 13.75 & 0.18 & 1943.97 & 10.76 \\
5335749609693672448 & 173.94833 & -61.07941 & 8.915 & DCEP\_F & 12.372 & 0.001 & 1089.9 & 13.0 & 0.257 & 0.054 & 11.91 & 1.33 & 324.88 & 0.12 & 2147.68 & 25.29 \\
5530071831587999232 & 129.78343 & -37.37551 & 4.0659 & DCEP\_F & 12.272 & 0.002 & 1845.0 & 216.0 & 0.39 & 0.1 & 14.7 & 2.42 & 16.12 & 0.4 & 1969.61 & 50.56 \\
2117150840907657216$^\dagger$ & 280.09732 & 43.93908 & 51.5609 & RVTAU & 12.614 & 0.014 & 261.3 & 0.8 & 0.8357 & 0.0006 & 14.77 & 3.414 & 90.18 & 0.48 & 1751.43 & 3.31 \\
5533064637825575552$^\dagger$ & 119.78798 & $-$43.17517 & 2.9292 & DCEP\_F & 13.492 & 0.001 & 276.2 & 1.6 & 0.8412 & 0.0003 & 12.16 & 3.82 & 335.06 & 0.39 & 1812.79 & 3.58 \\
5901341693879664512$^\dagger$ & 222.81172 & $-$50.60775 & 20.503 & WVIR & 13.146 & 0.009 & 341.9 & 2.5 & 0.38 & 0.15 & 13.56 & 2.45 & 180.87 & 0.56 & 1886.5 & 19.03 \\
4352629469629411840$^\dagger$ & 247.70598 & $-$5.50547 & 1.1159 & ACEP\_F & 11.834 & 0.004 & 668.0 & 16.5 & 0.8368 & 0.0006 & 19.44 & 1.74 & 175.71 & 0.17 & 2056.49 & 13.9 \\
3128293447849074048$^\dagger$ & 104.21285 & 4.51619 & 3.014 & DCEP\_F & 10.936 & 0.001 & 1081.8 & 36.1 & 0.85 & 0.04 & 13.29 & 3.65 & 178.45 & 0.17 & 1320.01 & 88.89 \\
5612495762995320576$^\dagger$ & 113.72248 & $-$26.85579 & 3.5525 & DCEP\_F & 13.539 & 0.001 & 1160.1 & 67.2 & 0.46 & 0.17 & 14.33 & 4.76 & 228.07 & 0.35 & 1654.41 & 98.09 \\
189739251272296192 & 85.62191 & 37.64633 & 3.4128 & DCEP\_F & 11.99 & 0.004 & - & - & - & - & - & - & - & - & - & - \\
430766016998901376 & 8.31747 & 62.90726 & 6.8467 & DCEP\_F & 10.989 & 0.001 & - & - & - & - & - & - & - & - & - & - \\
465975849654923008 & 39.17216 & 62.49399 & 2.7617 & DCEP\_1O & 11.098 & 0.001 & - & - & - & - & - & - & - & - & - & - \\
466691219404381312 & 47.1817 & 62.13753 & 1.6537 & DCEP\_1O & 11.466 & 0.001 & - & - & - & - & - & - & - & - & - & - \\
473516128597272960 & 59.59366 & 59.46877 & 3.9327 & DCEP\_F & 12.818 & 0.001 & - & - & - & - & - & - & - & - & - & - \\
510584788742165760 & 19.00502 & 61.62071 & 4.2784 & DCEP\_F & 11.371 & 0.002 & - & - & - & - & - & - & - & - & - & - \\
1825190337236422016 & 293.93648 & 18.94515 & 32.0781 & DCEP\_F & 10.722 & 0.002 & - & - & - & - & - & - & - & - & - & - \\
1834213582473654144 & 299.72293 & 24.39508 & 5.631 & DCEP\_F & 10.686 & 0.001 & - & - & - & - & - & - & - & - & - & - \\
2016648022068515840 & 353.16241 & 63.06921 & 4.7429 & DCEP\_F & 12.263 & 0.001 & - & - & - & - & - & - & - & - & - & - \\
2020938380858128896 & 296.22163 & 25.18916 & 7.3786 & DCEP\_F & 11.939 & 0.001 & - & - & - & - & - & - & - & - & - & - \\
2171143630713575424 & 320.82019 & 50.12529 & 3.435 & DCEP\_F & 15.382 & 0.001 & - & - & - & - & - & - & - & - & - & - \\
3027132193353526656 & 114.83954 & -17.34696 & 2.5988 & DCEP\_1O & 10.771 & 0.001 & - & - & - & - & - & - & - & - & - & - \\
4309726422840967552 & 289.27231 & 10.89236 & 3.4453 & DCEP\_1O & 14.825 & 0.001 & - & - & - & - & - & - & - & - & - & - \\
4319057393914803584 & 289.2995 & 12.89976 & 4.0942 & DCEP\_1O & 15.248 & 0.001 & - & - & - & - & - & - & - & - & - & - \\
5338132182671764736 & 164.80886 & -60.22528 & 25.1159 & DCEP\_F & 12.381 & 0.001 & - & - & - & - & - & - & - & - & - & - \\
5614701001056464384 & 116.11513 & -24.28858 & 3.2731 & DCEP\_1O & 12.514 & 0.001 & - & - & - & - & - & - & - & - & - & - \\
5615166064423704704 & 113.10165 & -24.90711 & 7.7326 & DCEP\_F & 11.185 & 0.001 & - & - & - & - & - & - & - & - & - & - \\
5877359077593192704 & 221.31341 & -62.29118 & 22.7773 & WVIR & 13.056 & 0.007 & - & - & - & - & - & - & - & - & - & - \\
\hline
\multicolumn{17}{l}{$^\dagger$ Source present in the NSS results but with an erroneous orbital period equal to the pulsational period.} \\
\end{tabular}
}
\end{table*}

\onecolumn
\section{Impact of extinction on peak-to-peak amplitudes and amplitude ratios}
\label{sect:impact_extinction_on_amplitudes}

The phase-dependent attenuation of peak-to-peak amplitudes in broad passbands stems from the shift in effective wavelength $\lambda_{\text{eff}}$ as a star pulsates. Across a cycle, a typical DCEP (similarly for other Cepheid types) exhibits an intrinsic colour variation $\Delta(G_{\text{BP}} - G_{\text{RP}})_0 \approx 0.30\,\text{mag}$ between maximum (hotter, bluer) and minimum (cooler, redder) light. Following the empirical and synthetic \textit{Gaia} extinction law parameterisations \citep[see sect. 4 and table 1 in][ respectively]{Danielski2018,Gaia2018_Babu}, the extinction in a passband $\lambda \in \{G, G_{\text{BP}}, G_{\text{RP}}\}$ is expressed as $A_\lambda(\phi) = A_0 \cdot k_\lambda\big((G_{\text{BP}} - G_{\text{RP}})_0(\phi), A_0\big)$, where $k_\lambda$ is a polynomial function of intrinsic colour and extinction parameter $A_0 \approx A_V$. Expanding $k_\lambda$ to first order around the cycle-averaged colour $\langle{(G_{\text{BP}} - G_{\text{RP}})_0}\rangle \approx 0.8\,\text{mag}$ yields the absolute amplitude compression $\Delta A_\lambda$:
\begin{equation}
\Delta A_\lambda = A_\lambda(\phi_{\text{faint}}) - A_\lambda(\phi_{\text{bright}}) \approx A_0 \cdot \left. \frac{\partial k_\lambda}{\partial (G_{\text{BP}} - G_{\text{RP}})_0} \right|_{\langle c \rangle} \cdot \Delta(G_{\text{BP}} - G_{\text{RP}})_0.
\end{equation}
Where $\langle c \rangle$ means at fixed average colour. At $\langle{(G_{\text{BP}} - G_{\text{RP}})_0}\rangle \approx 0.8\,\text{mag}$, the partial derivatives evaluated from the \textit{Gaia} extinction polynomials are $\partial k_{\text{BP}} / \partial (G_{\text{BP}} - G_{\text{RP}})_0 \approx -0.066$, $\partial k_G / \partial (G_{\text{BP}} - G_{\text{RP}})_0 \approx -0.046$, and $\partial k_{\text{RP}} / \partial (G_{\text{BP}} - G_{\text{RP}})_0 \approx -0.017$. For a unit of visual extinction ($A_V = 1.0\,\text{mag}$) and $\Delta(G_{\text{BP}} - G_{\text{RP}})_0 = 0.30\,\text{mag}$, the absolute amplitude suppressions are $\Delta Amp{G_\text{BP}} \approx -0.020\,\text{mag}$, $\Delta AmpG \approx -0.014\,\text{mag}$, and $\Delta Amp{G_\text{RP}} \approx -0.005\,\text{mag}$. 
Regarding the amplitude ratios $R_{X/Y} = AmpX / AmpY$ per unit $A_V$, we have that the ratios $AmpG_{\text{BP}}/AmpG_{\text{RP}}$, $AmpG/AmpG_{\text{RP}}$, and $AmpG/AmpG_{\text{BP}}$ decreases by $\sim -0.019, -0.012,$ and $-0.002$ per $A_V$, respectively.

\end{appendix}

\end{document}